\documentclass[twocolumn]{aastex701}

\received{TBD}
\accepted{TBD}

\submitjournal{ApJ}

\shorttitle{Resolved ${\rm H}\alpha$ emission at $z=12.34$}
\shortauthors{Mitsuhashi et al.}

\graphicspath{{./}}
\renewcommand\baselinestretch{0.92}
\usepackage{amsmath}
\usepackage{multirow}

\usepackage{ulem} 
\def\blue#1 {{\textcolor{blue}{#1}}\ }

\def\oiii{[O\,{\sc iii}]}
\def\hb{H$\beta$}
\def\ha{H$\alpha$}
\def\oiiifir{[O\,{\sc iii}]\,88$\mu$m}
\def\oiiis{[O\,{\sc iii}]$\lambda4959$}
\def\niid{[N\,{\sc ii}]$\lambda\lambda6549,6583$}

\def\kms{\,km\,s$^{-1}$}

\def\red#1 {{\textcolor{red}{#1}}\ }

\defcitealias{2020MNRAS.495.1577I}{I20}
\begin{document}

\title{Ultra Deep MIRI/MRS observations of GHZ2 at $z=12.34$:\\ Insights into its starburst-dominated nature with limited AGN contribution}

\correspondingauthor{Ikki Mitsuhashi}
\email{ikki0913astr@gmail.com}

\author[0000-0001-7300-9450]{Ikki Mitsuhashi}
\affiliation{Department for Astrophysical \& Planetary Science, University of Colorado, Boulder, CO 80309, USA}
\email{ikki0913astr@gmail.com}

\author[0000-0002-7051-1100]{Jorge A. Zavala}
\affiliation{University of Massachusetts Amherst, 710 North Pleasant Street, Amherst, MA 01003-9305, USA}
\email{jorgea.zavalas@gmail.com}

\author[0000-0002-7093-1877]{Javier {{\'A}lvarez-M{\'a}rquez}}
\affiliation{Centro de Astrobiolog{\'i}a, CSIC-INTA, Ctra. de Ajalvir km 4, Torrej{\'o}n de Ardoz, E-28850, Madrid, Spain}
\email{jalvarez@cab.inta-csic.es}

\author[0000-0002-6047-430X]{Yuichi Harikane}
\affiliation{Department of Astronomy, Graduate School of Science, Kyoto University, Kitashirakawa-Oiwake-cho, Sakyo-ku, Kyoto 606-8502, Japan}
\email{hari@kusastro.kyoto-u.ac.jp}

\author[0000-0002-5268-2221]{Tom J.L.C. Bakx}
\affiliation{Department of Space, Earth and Environment, Chalmers University of Technology, Gothenburg, Sweden}
\email{tjlcbakx@gmail.com}

\author[0000-0003-2517-0121]{Marco Castellano}
\affiliation{INAF - Osservatorio Astronomico di Roma, via di Frascati 33, 00078 Monte Porzio Catone, Italy}
\email{marco.castellano@inaf.it}

\author[0000-0001-5502-303X]{Antonello Calabro}
\affiliation{INAF - Osservatorio Astronomico di Roma, via di Frascati 33, 00078 Monte Porzio Catone, Italy}
\email{nillo2412@gmail.com}

\author[0000-0001-5414-5131]{Mark Dickinson}
\affiliation{NSF’s National Optical-Infrared Astronomy Research Laboratory, 950 N. Cherry Ave., Tucson, AZ 85719, USA}
\email{mark.dickinson@noirlab.edu}

\author[0000-0001-8519-1130]{Steven L. Finkelstein}
\affiliation{Department of Astronomy, The University of Texas at Austin, Austin, TX, USA}
\affiliation{Cosmic Frontier Center, The University of Texas at Austin, Austin, TX, USA}
\email{stevenf@astro.as.utexas.edu}

\author[0000-0002-3560-8599]{Maximilien Franco}
\affiliation{Institut d’Astrophysique de Paris, UMR 7095, CNRS, and Sorbonne Université, 98 bis boulevard Arago, F-75014 Paris, France}
\email{francomaximilien@gmail.com}

\author[0000-0001-6145-5090]{Nimish P. Hathi}
\affiliation{Astronomical Sciences Section, U.S. National Science Foundation (NSF), Alexandria, VA 22314, USA}
\email{nphathi@gmail.com}

\author[0000-0002-3301-3321]{Michaela Hirschmann}
\affiliation{Institute for Physics, Laboratory for Galaxy Evolution and Spectral Modelling, Ecole Polytechnique Federale de Lausanne, Observatoire de Sauverny, Chemin Pegasi 51, CH-1290 Versoix, Switzerland}
\affiliation{INAF, Osservatorio Astronomico di Trieste, Via Tiepolo 11, I-34131 Trieste, Italy}
\email{michaela.hirschmann@epfl.ch}

\author[0000-0002-2634-9169]{Ryota Ikeda}
\affiliation{Leiden Observatory, Leiden University, P.O. Box 9513, 2300 RA Leiden, The Netherlands}
\email{ryota195ikeda@gmail.com}

\author[0000-0003-1187-4240]{Intae Jung}
\affiliation{Department of Astronomy and Space Science, Chungbuk National University, Cheongju, 28644, Republic of Korea}
\email{ijung@cbnu.ac.kr}

\author[0000-0002-6610-2048]{Anton M. Koekemoer}
\affiliation{Space Telescope Science Institute, 3700 San Martin Drive, Baltimore, MD 21218, USA}
\email{koekemoer@stsci.edu}

\author[0000-0003-3987-0858]{Ruqiu, Lin}
\affiliation{University of Massachusetts Amherst, 710 North Pleasant Street, Amherst, MA 01003-9305, USA}
\email{ruqiulin@umass.edu}

\author[0000-0003-4528-5639]{Pablo G. P\'erez-Gonz\'alez}
\affiliation{Centro de Astrobiolog{\'i}a, CSIC-INTA, Ctra. de Ajalvir km 4, Torrej{\'o}n de Ardoz, E-28850, Madrid, Spain}
\email{pgperez@cab.inta.csic.es}

\author[0000-0002-9334-8705]{Paola Santini}
\affiliation{INAF - Osservatorio Astronomico di Roma, via di Frascati 33, 00078 Monte Porzio Catone, Italy}
\email{paola.santini@inaf.it}

\author[0000-0002-1714-1905]{Katherine A. Suess}
\affiliation{Department for Astrophysical \& Planetary Science, University of Colorado, Boulder, CO 80309, USA}
\email{Wren.Suess@colorado.edu}

\author[0000-0001-8539-0439]{Elena Terlevich}
\affiliation{Instituto Nacional de Astrof\'\i sica, \'Optica y Electr\'onica,Tonantzintla, Puebla, M\'exico}
\affiliation{Institute of Astronomy, University of Cambridge, Cambridge, CB3 0HA, UK}
\affiliation{Facultad de Astronomía y Geofísica, Universidad de La Plata, La Plata, Argentina}
\email{eterlevich@gmail.com}

\author[0000-0001-6774-3499]{Roberto Terlevich}
\affiliation{Instituto Nacional de Astrof\'\i sica, \'Optica y Electr\'onica,Tonantzintla, Puebla, M\'exico}
\affiliation{Institute of Astronomy, University of Cambridge, Cambridge, CB3 0HA, UK}
\affiliation{Facultad de Astronomía y Geofísica, Universidad de La Plata, La Plata, Argentina}
\email{rjt@ast.cam.ac.uk}

\author[0000-0003-3466-035X]{{L. Y. Aaron} {Yung}}
\affiliation{Institute of Astronomy and Department of Physics, National Tsing Hua University, Hsinchu 30013, Taiwan}
\email{yung@phys.nthu.edu.tw}


%
%
%
\begin{abstract}
We present JWST/MIRI Medium Resolution Spectrometer (MRS) observations of the UV-bright galaxy GHZ2/GLASS-z12 at $z=12.34$.
The deep MRS spectrum shows clear detections of both \ha\ and \oiiis\ at $\sim13\sigma$ and $\sim7\sigma$, respectively, while neither \hb\ nor \niid\ are robustly detected.
The clear detection of a narrow \ha\ component and the absence of a significant broad component place an upper limit on the broad line luminosity of $\log L_{\rm H\alpha,broad}\,[{\rm erg}\,{\rm s}^{-1}]<42.47$ and the broad-to-narrow line ratio of $L_{\rm H\alpha, broad}/L_{\rm H\alpha, narrow}<0.81$.
The observed \ha\ and UV luminosities are more consistent with star formation than with typical Type-1 AGN, suggesting the narrow \ha\ line is predominantly powered by star formation.
Assuming local Type-1 AGN scaling relations, even under extreme star-forming conditions with a high stellar ionizing photon production efficiency of $\log \xi_{\rm ion}=25.7\,{\rm Hz}\,{\rm erg}^{-1}$, we infer that the AGN accretion disk and narrow-line region contribute $\sim20\%$ and $\sim3\%$ of the observed UV continuum and narrow H$\alpha$ emission, respectively.
The lack of significant variability in multi-epoch JWST photometry further supports a limited AGN contribution to the rest-frame UV continuum.
Although an obscured AGN cannot be ruled out, our results favor a stellar-dominated rest-frame UV continuum, suggesting that the remarkable UV brightness of GHZ2, together with its compact morphology, elevated H$\alpha$-to-UV ratio, and nitrogen enrichment, may be coherently explained by an intense, potentially feedback-free starburst involving very massive stars.

\color{black}

\end{abstract}

\keywords{galaxies: evolution - galaxies: formation - galaxies: high-redshift}

%
%
%
%
%
%
\section{Introduction}
Understanding galaxy formation and evolution from primordial galaxies to present-day systems is one of the main goals of astronomy.
Specifically, constraints on the ultraviolet luminosity function (UV LF) play an important role in revealing the evolution of the cosmic star formation rate (SFR) density \citep[e.g.,][]{1996MNRAS.283.1388M,1999ApJ...519....1S,2007ApJ...670..928B,2015ApJ...810...71F,2015ApJ...803...34B,2022ApJS..259...20H}.
James Webb Space Telescope ({\it JWST}, \citealt{2006SSRv..123..485G,2023PASP..135f8001G}) has identified a large number of bright galaxies in the rest-frame ultra-violet (UV) at $z\gtrsim10$ \citep[e.g.,][]{2022ApJ...938L..15C,2022ApJ...940L..55F,2022ApJ...940L..14N,2023MNRAS.518.6011D,2023Natur.616..266L,2023MNRAS.519.1201A,2023ApJS..265....5H,2023ApJ...957L..34W,2023ApJ...951L...1P,2024ApJ...977..250F,2024ApJ...960...56H,2024Natur.633..318C,2024ApJ...972..143C,2025NatAs...9..155Z,2025ApJ...991..179P,2025A&A...693A..50N,2026OJAp....956033N,2026ApJ..1002..134D} relative to the predictions of the majority of pre-JWST galaxy-formation models \citep[e.g.,][]{2014MNRAS.445.2545D,2020MNRAS.499.5702B}.
Several physical explanations have been proposed and explored to account for the unexpectedly high abundance of UV-bright galaxies: a high star formation efficiency \citep[][]{2023MNRAS.523.3201D,2024A&A...690A.108L,2024ApJ...965...98C,2024ApJ...973...23F,2025MNRAS.544.3774S}, top-heavy initial mass function \citep[IMF,][]{2024MNRAS.527.5929Y,2025A&A...694A.254H}, bursty star formation history \citep[][]{2023ApJ...955L..35S,2024ApJ...975..192G,2025MNRAS.543.3802Y,2026arXiv261040633L,2026MNRAS.547ag415M,2026arXiv260116284M}, low dust extinction due to the radiation-pressure-driven dusty outflows \citep[][]{2023MNRAS.522.3986F,2025A&A...694A.215F} or dust grain property \citep{2026OJAp....959986N,2026arXiv260509829B,2026arXiv261022766N}, and active galactic nuclei (AGN) activity \citep[][]{2024Natur.627...59M}.

Among these possibilities, the contribution of AGN activity in $z\gtrsim10$ galaxies remains unclear despite several efforts.
Specifically, the AGN type is critical when considering its contribution to the UV continuum.
In Type-1 AGNs, the accretion disk and broad-line region (BLR), consisting of dense, rapidly moving gas in the vicinity of the central black hole, are directly visible, allowing the accretion disk to contribute substantially to, or even dominate, the observed UV continuum \citep[e.g.,][]{1993ARA&A..31..473A,2015ARA&A..53..365N}.
In contrast, the direct emission from the accretion disk and BLR is largely obscured by circumnuclear dust in Type-2 AGNs, while emission from the more extended narrow-line region (NLR), predominantly photoionized by the AGN, remains observable \citep[e.g.,][]{1985ApJ...297..621A,2018ARA&A..56..625H}.
The accretion disk in Type-1 AGNs may significantly contribute to UV luminosity, potentially explaining the overabundance of UV-bright galaxies at $z>10$.

Several AGN candidates have been identified at $z\gtrsim10$ through multiwavelength observations.
For example, X-ray emission associated with GHZ9 at $z=10.145$ \citep{2024ApJ...965L..21K,2025ApJ...989...75N} and UHZ1 at $z=10.054$ \citep{2024ApJ...960L...1N} has been interpreted as evidence for accreting black holes, although the nature of the X-ray emission, particularly in UHZ1, remains debated \citep{2026ApJ..1010..164Z,2026arXiv260202323A}.
Furthermore, the discovery of CW-LRD-z10 at $z=10.36$, exhibiting a compact morphology and a characteristic V-shaped spectral energy distribution, suggests that the Little Red Dot (LRD) population may extend into the epoch of the earliest galaxies \citep{2025ApJ...995...21T,2026arXiv261100195T}.
Beyond identifying AGN activity at $z\gtrsim10$, quantifying the AGN contribution to the observed UV continuum is essential for understanding the nature of UV-bright galaxies ($M_{\rm UV}\lesssim-20$\,mag).

In this context, GN-z11 at $z=10.60$ and GHZ2 at $z=12.33$ have been extensively investigated to assess the possible AGN contribution to their UV luminosities, motivated in part by their compact morphologies \citep{2023ApJ...952...74T,2023ApJ...951...72O}.
For instance, \citet{2024Natur.627...59M} reported evidence for an NLSy1 AGN in GN-z11 based on high gas density and broader semi-forbidden lines.
\citet{2026A&A...706A..46C} suggested that the rest-frame optical continuum excess could arise from hot dust associated with a Type-2 AGN, although alternative explanations involving compact star formation remain possible.
Based on the similarities of the excess and the blue Little Red Dot (bLRD, a.k.a. Little Blue Dot, LBD), \citet{2026arXiv260220247P} argued that the excess may have been originated from the dense gas surrounding the SMBH.
\citet{2025A&A...695A.250A}, however, found no evidence for a dominant broad \ha\ component in the MIRI/MRS spectrum of GN-z11, favoring a compact, low-metallicity starburst over a UV-dominant Type-1 AGN. 
\citet{2026arXiv260812699C} also favored the starburst nature of GN-z11 from significant evidence of the very massive stars (VMSs) in its rest-frame UV spectrum.

In the case of GHZ2,   
\citet{2025arXiv251103035C} explored the obscured AGN contribution using the \texttt{BEAGLE}-AGN tool \citep{2024MNRAS.527.7217V}, and suggested that AGN-powered NLR emission contributes significantly to high-ionization UV emission lines, particularly C\,{\sc iv}$\lambda1548$, although this does not directly establish the AGN contribution to the UV continuum.
\citet{2024ApJ...975..245C} conducted a comprehensive analysis of rest-frame UV and optical emission-line ratios, revealing highly ionized gas that could be explained by either AGN activity or compact, low-metallicity star-forming regions.
Using multi-zone ISM modeling, \citet{2026OJAp....960281C} also suggested that the rest-frame UV and optical emission lines are dominated by photoionization from either an AGN narrow-line region (NLR) or high-density star-forming regions.
\citet{2024ApJ...977L...9Z} argued that GHZ2 is likely dominated by star formation activity based on the [O\,{\sc iii}]88$\mu{\rm m}$ line width and H$\beta$ line luminosity.

In this paper, we investigate the AGN activity and its potential contribution to the UV continuum in GHZ2 by using ultra-deep MIRI/MRS spectra and supplemental NIRCam multi-epoch observations. 
The high spectral resolution ($R\sim3500$) in MIRI/MRS enables us to spectrally resolve \ha\ and \oiii\ in the rest-frame optical wavelength, and search for a broad \ha\ component originating from the BLR of a Type-1 AGN.
In addition, we examine the rest-frame UV continuum variability using multi-epoch NIRCam observations, as emission from AGN accretion disks is expected to exhibit stochastic variability over time \citep[e.g.,][]{2010ApJ...721.1014M}.
We further discuss the ISM structure in GHZ2 from a comparison with ALMA observations.

The paper is organized as follows: Section \ref{sec:obs} provides an overview of the target, observations, and data reduction. Section \ref{sec:analysis} describes the method of emission line measurements. In Section \ref{sec:results}, we present the results and discussions about AGN activity and ISM structure in GHZ2. The summary is given in Section \ref{sec:summary}. 
Throughout this paper, we assume a flat universe with the cosmological parameters of $\Omega_{\rm M}=0.3$, $\Omega_{\Lambda}=0.7$, $\sigma_{8}=0.8$, and $H_0=70$ \kms ${\rm Mpc}^{-1}$.
All magnitudes are in the AB system \citep{1983ApJ...266..713O}.
%
%
%
%
%
%
\section{Observation and data reduction}\label{sec:obs}

%
%
%
%
%
%
\begin{figure*}[htbp]
\begin{center}
\includegraphics[width=18cm,bb=0 0 1000 650, trim=0 1 0 0cm]{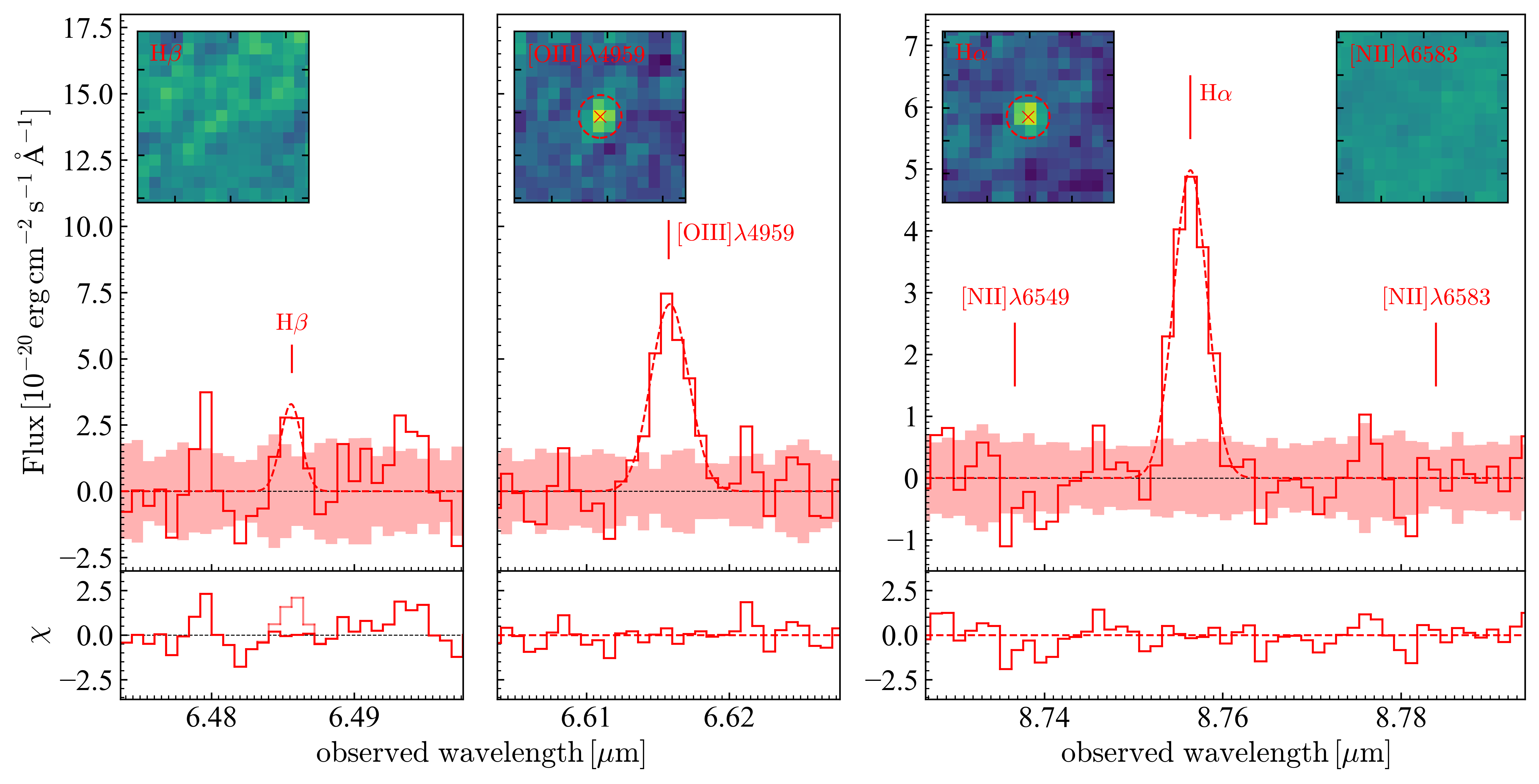}
\caption{Aperture-integrated spectra of GHZ2 (solid lines) and their $1\sigma$ uncertainties (shaded regions) for \hb\ (left), \oiiis\ (middle), and \ha\ and \niid\ (right).
Inset panels show line maps generated by integrating emission lines in a range of $\pm75\,{\rm km}\,{\rm s}^{-1}$ from the peaks of the emission lines.
For \oiiis\ and \ha\ maps, we illustrate circular apertures that were used to extract integrated spectra.
Best-fit Gaussian profiles for \ha, \oiiis, and \hb\ are shown in the dashed lines. 
The $\chi$ values, $(F_{\rm data}-F_{\rm model})/\sigma$ in the residual spectra are shown in the bottom panels. For \hb, we show both residual and original spectra in the bottom panel, since the detection is tentative.}
\label{fig:spectra}
\end{center}
\end{figure*}
%
%
%
%
%
%


GHZ2/GLASS-z12 was identified in the GLASS field \citep{2022ApJ...935..110T} as a robust candidate to be one of the brightest galaxies ($M_{\rm UV}=-20.53\pm0.01\,{\rm mag}$) at $z>11$ based on photometric evidence for a signficant Lyman-$\alpha$ break \citep{2022ApJ...938L..15C,2022ApJ...940L..14N,2023ApJS..265....5H,2023MNRAS.523.1009B}.
It was confirmed to be $z_{\rm spec}=12.3$ from the detection of rest-frame UV/optical emission lines with NIRSpec/PRISM and MIRI/LRS \citep{2024ApJ...972..143C,2025NatAs...9..155Z}.
The gas-phase metallicity and stellar mass are estimated to be $\sim0.1\,Z_{\odot}$ and $\log M_{\ast}[M_{\odot}]=8.3$--8.9 \citep{2024ApJ...972..143C,2024ApJ...975..245C,2025NatAs...9..155Z,2025ApJ...980..138H} after lens magnification correction of $\mu=1.3$ \citep{2023ApJ...952...84B}.
Follow-up ALMA observations confirm a detection of [O\,{\sc iii}]88$\mu{\rm m}$ at $\sim5\sigma$ level, suggesting an accurate redshift of $z=12.3327\pm0.0005$ \citep[][]{2024ApJ...977L...9Z}, whereas no dust continuum is detected \citep{2026ApJ..1000..159M}.

\subsection{MIRI/MRS}

The medium-resolution spectrograph \citep[MRS,][]{2015PASP..127..646W,2023A&A...675A.111A} observations were carried out on 24-26 November 2025 as part of JWST Cycle 4 program 7078 (PI: I. Mitsuhashi).
The observations used the MEDIUM grating that covers 5.66–6.63\,$\mu$m and 8.67–10.13\,$\mu$m in channels 1 and 2, respectively.
At $z=12.33$, these wavelength ranges cover \oiiis\ and \hb, and \ha\ and \niid\, respectively.
Note that [O\,{\sc iii}]$\lambda5007$ is just outside the edge of channel 1 ($\sim6.63\,\mu$m) and, therefore, is not covered in this observation.
The total on-source integration time is 144\,ks, split across six visits. 
In each visit, observations were obtained at four point-source optimized dither positions. 
At each dither position, one exposure consisting of 12 integrations with 20 groups each was acquired using the SLOWR1 readout pattern.

The MRS data are processed with version 1.20.2 of the JWST data calibration pipeline, and context 1464 (\texttt{jwst\_1464.pmap}) of the Calibration Reference Data System (CRDS).
We basically follow the standard pipeline procedure \citep{2025zndo..17515973B} with additional manual steps optimized for the high-$z$ faint objects \citep{2025A&A...695A.250A}.
Briefly, these steps account for (i) generation of a new bad and hot pixel mask; (ii) subtraction of the residual flux computed in the interchannel region to ensure consistent flux among integrations; (iii) subtraction of 1/f noise column by column using a median of the flux in the full column; (iv) generation and subtraction of a pixel-by-pixel master detector background generated by a combination of the on-source observation to correct the noise associted to the reference files, detector acrtifacts, and any fringes/flat-field residual; and (v) sigma clipping to mask the residuals of bright cosmic-ray showers.
Further details of these custom procedures are described in \citet{2023A&A...671A.105A,2024A&A...686A..85A}.
The final cubes are constructed to have spatial and spectral sampling of $0.13''\times0.13''\times0.8\,{\rm nm}$ and  $0.17''\times0.17''\times1.3\,{\rm nm}$ in channels 1 and 2, respectively \citep{2023AJ....166...45L}.

\subsection{NIRCam multi-epoch observations}\label{subsec:nircam}

We analyze archival JWST/NIRCam imaging of GHZ2 obtained in three epochs (June 2022, November 2022, and July 2023) as part of the GLASS survey (GO1324; PI: T. Treu, \citealt{2022ApJ...935..110T}) with the F277W, F356W, and F444W filters, covering rest-frame $\sim2000$--$3000\mathrm{\AA}$. 
We start from the Level-2b calibrated exposures retrieved from MAST, largely following the procedures described in \citet{2025ApJ...995...24K}, with several minor modifications as follows.

We first perform astrometric alignment using the \texttt{tweakreg} step of the JWST calibration pipeline, adopting the UNCOVER DR3 catalog \citep{2024ApJ...976..101S}, which is aligned to the GAIA DR3 catalog \citep{2023A&A...674A...1G}, as an astrometric reference. 
We then apply background matching with the \texttt{skymatch} step, outlier rejection with the \texttt{outlier\_detection} step, and 1/f noise correction using Chris Willott's \texttt{image1overf.py}\footnote{https://github.com/chriswillott/jwst}. 
The calibrated exposures are drizzled into mosaics for each epoch and filter, adopting a common WCS across the three epochs within each filter, with a pixel scale of $0.063''$/pixel. 
We subtract the residual two-dimensional background using a spatial scale of $\sim1''$ with the \texttt{JWSTBackground} class, and scale the mosaics to a zero point of 28\,mag.
To minimize systematic differences between epochs, we further refine their relative flux calibration using non-variable sources detected in all three epochs around $\sim30''$ from GHZ2.
The resulting correction factors are only $\sim1\%$.

We measure the flux of GHZ2 in a fixed circular aperture of radius $0.2''$, a slightly larger aperture than \citet{2025ApJ...995...24K}. 
We do not apply PSF homogenization between epochs, but instead use aperture photometry on the individual mosaics. 
We also do not apply aperture corrections, as our variability analysis only relies on relative photometry measured with identical apertures across epochs at the given filter.
We estimate the photometric uncertainties empirically from the dispersion of fluxes measured in randomly placed blank-sky apertures, thereby accounting for correlated noise introduced during image resampling. 
The measured aperture magnitudes of GHZ2 in the first epoch are $m_{\rm F277W}=27.41\pm0.05$, $m_{\rm F356W}=27.57\pm0.06$, and $m_{\rm F444W}=27.49\pm0.04$. 
Given the nearly point-source-like morphology of GHZ2, the aperture corrections can be approximately estimated from the NIRCam PSF encircled-energy profiles ($\sim0.3$--0.4\,mag).
Accounting for these corrections, our photometry is consistent with the previous measurements \citep{2022ApJ...938L..15C,2022ApJ...940L..14N}.

\tabcolsep = 0.03cm

\begin{deluxetable}{cc}
\tablecaption{Emission line properties of GHZ2 \label{tab:tab1}}
\tablehead{\colhead{Parameter} & \colhead{Value}}
\startdata
$z_{{\rm H}\alpha}$ & $12.33876\pm0.00027$ \\
$z_{\rm [OIII]\lambda4959}$ & $12.33760\pm0.00037$ \\
$F_{{\rm H}\alpha}\,[\times10^{-18}\,{\rm erg}\,{\rm s}^{-1}\,{\rm cm}^{-2}]$ & $2.32_{-0.18}^{+0.17}$ \\
$F_{\rm [OIII]\lambda4959}\,[\times10^{-18}\,{\rm erg}\,{\rm s}^{-1}\,{\rm cm}^{-2}]$ & $2.33_{-0.32}^{+0.32}$ \\
$F_{{\rm H}\beta}\,[\times10^{-18}\,{\rm erg}\,{\rm s}^{-1}\,{\rm cm}^{-2}]$ & $<0.87{}^{\dagger}$ \\
$F_{\rm [NII]\lambda6583}\,[\times10^{-18}\,{\rm erg}\,{\rm s}^{-1}\,{\rm cm}^{-2}]$ & $<0.46$ \\
$F_{\rm [SII]\lambda6733}\,[\times10^{-18}\,{\rm erg}\,{\rm s}^{-1}\,{\rm cm}^{-2}]$ & $<0.35$ \\
$F_{\rm [OIII]\lambda4363}\,[\times10^{-18}\,{\rm erg}\,{\rm s}^{-1}\,{\rm cm}^{-2}]$ & $<1.37$ \\
$F_{\rm HeII\lambda4686}\,[\times10^{-18}\,{\rm erg}\,{\rm s}^{-1}\,{\rm cm}^{-2}]$ & $<0.80$ \\
${\rm R3}=\text{[O\,{\sc iii}]}\lambda5007/{\rm H\beta}$ & $8.62_{-1.27}^{+1.34}{}^{\ddagger}$ \\
${\rm O2}=\text{[O\,{\sc ii}]}\lambda\lambda3727,3729/{\rm H\beta}$ & $0.22_{-0.04}^{+0.04}{}^{\ddagger}$ \\
${\rm O32}=\text{[O\,{\sc iii}]}\lambda5007/\text{[O\,{\sc ii}]}\lambda\lambda3727,3729$ & $38.5_{-6.4}^{+9.4}{}^{\ddagger}$ \\
${\rm He2}=\text{He\,{\sc ii}}\lambda4686/{\rm H\beta}$ & $<0.98{}^{\ddagger}$ \\
${\rm O3Hg}=\text{[O\,{\sc iii}]}\lambda4363/{\rm H\gamma}$ & $<3.60{}^{\ddagger}$ \\
${\rm N2}=\text{[N\,{\sc ii}]}\lambda6583/{\rm H\alpha}$ & $<0.20$ \\
${\rm S2}=\text{[S\,{\sc ii}]}\lambda6733/{\rm H\alpha}$ & $<0.15$ \\
$12+\log ({\rm O/H})$ & $7.55_{-0.05}^{+0.05}{}^{\ast}$ \\
$\log ({\rm N/O})_{\rm opt}$ & $<0.42{}^{\ast}$\\
${\rm FWHM}_{{\rm H}\alpha}\,[{\rm km}\,{\rm s}^{-1}]$ & $112_{-20}^{+18}$\\
${\rm FWHM}_{\rm [OIII]\lambda4959}\,[{\rm km}\,{\rm s}^{-1}]$ & $121_{-24}^{+21}$
\enddata
\tablecomments{Fluxes are uncorrected for the magnification factor of $\mu=1.3$.
Errors are $1\sigma$ and upper limits are $2\sigma$.
\vspace{-6pt}\tablenotetext{\small \dagger}{\hb\ flux based on the tentative ($\sim\!2\sigma$) detection is $0.59_{-0.27}^{+0.26}\times10^{-18}\,{\rm erg}\,{\rm s}\,{\rm cm}^{-2}$. Based on the only marginal H$\beta$ detection and consistency with the upper limit, we adopt the H$\beta$ flux inferred from H$\alpha$ assuming Case-B recombination ($0.81_{-0.06}^{+0.06}\times10^{-18}\,{\rm erg}\,{\rm s}\,{\rm cm}^{-2}$) in the line ratio calculations.}
\vspace{-6pt}\tablenotetext{\small \ddagger}{\hb\ and ${\rm H}\gamma$ fluxes are estimated from \ha\ assuming ${\rm H}\alpha/{\rm H}\beta=2.85$ and ${\rm H}\gamma/{\rm H}\beta=0.47$ (Case-B, $n_e=10^4\,{\rm cm}^{-3}$ and $T_e=10000\,{\rm K}$, \citealt{2006agna.book.....O}).
$\text{[O\,{\sc iii}]}\lambda5007$ is computed by $2.98\times\text{[O\,{\sc iii}]}\lambda4959$ \citep{2000MNRAS.312..813S}.
[O\,{\sc ii}]$\lambda\lambda3727,3729$ fluxes are adopted from \citet{2026OJAp....960281C}.}
\vspace{-6pt}\tablenotetext{\small \ast}{The O/H and N/O are derived from the strong-line calibration in \citet{2026ApJ..1003..228S} and \niid/[O\,{\sc ii}]$\lambda\lambda3727,3729$ \citep{2024MNRAS.535..881J}, respectively.}
}
\end{deluxetable}

%
%
%
%
%
%
\section{Analysis}\label{sec:analysis}
From the 3D data cube created in Section \ref{sec:obs}, we extract aperture-integrated spectra to measure emission line fluxes.
First, we obtain 1D spectra within circular apertures with radii of $0.25''$ and $0.3''$ from a centroid in NIRCam images \citep{2022ApJ...938L..15C} for channels 1 and 2, respectively.
Then we fit a Gaussian function to \oiiis\ and \ha, to compute emission line peaks and line width, and create emission line maps by integrating across the full width at half maximum (FWHM).
To maximize signal-to-noise ratios (S/Ns) for \oiiis\ and \ha, we perform 2D Gaussian fitting to these line maps and determine spatial peak positions (see inset panels of Figure \ref{fig:spectra}).
The resulting peak positions are consistent within one spaxel with those derived in the NIRCam images on both channels ($\lesssim0.07''$ for channel 1 and $\lesssim0.17''$ for channel 2).
Finally, we again extract the spectra within the radii of $0.25''$ and $0.3''$ from the centroids of the \oiiis\ and \ha\ maps in channels 1 and 2, respectively.
We also calculated the associated $1\sigma$ noise spectrum by placing apertures of the same size at random positions in the off-source region of the MRS field of view and calculating the root-mean-square (RMS) of the extracted aperture fluxes at each wavelength channel.
Before measuring actual line properties, we apply aperture correction factors for both the source and noise spectra to obtain total fluxes.
Because GHZ2 is almost spatially unresolved, we apply correction factors from the point spread function (PSF) model \citep{2023A&A...675A.111A}, which are 1.61 and 1.67 for the aperture sizes adopted in channels 1 and 2, respectively.
Figure \ref{fig:spectra} shows the aperture-integrated 1D spectra after aperture correction.

We then independently fit Gaussian profiles to \ha, \oiiis, and \hb\ in the final 1D spectra, letting all parameters, line centers, amplitudes, and widths, vary freely for each line.
The total flux of the emission lines is computed by integrating the Gaussian function.
For emission lines that are not clearly detected (\hb\ and \niid), we compute the upper limit from the RMS value in the emission line maps, which are created by integrating channels in a range of $\pm75\,{\rm km}\,{\rm s}^{-1}$ from the expected emission line peaks.
The emission line peaks for \hb\ and \niid\ are estimated from the peak positions of \oiiis\ and \ha, respectively.
The emission-line widths are converted to intrinsic velocity dispersions ($\sigma_v$) after accounting for the spectral resolution of MRS ($R\equiv\lambda/\Delta\lambda\sim3900$ and $\sim3100$, corresponding to $\Delta v\sim80$ and $\sim100\,{\rm km\,s^{-1}}$ at the wavelengths of \oiiis\ and \ha, respectively), as calculated by \citet{2021A&A...656A..57L} and as measured in \citet{2023A&A...675A.111A}.
Table \ref{tab:tab1} presents the measured line properties as well as the basic properties derived from previous studies.

%
%
%
%
%
%
\begin{figure*}[htbp]
\begin{center}
\includegraphics[width=18cm,bb=0 0 1000 650, trim=0 1 0 0cm]{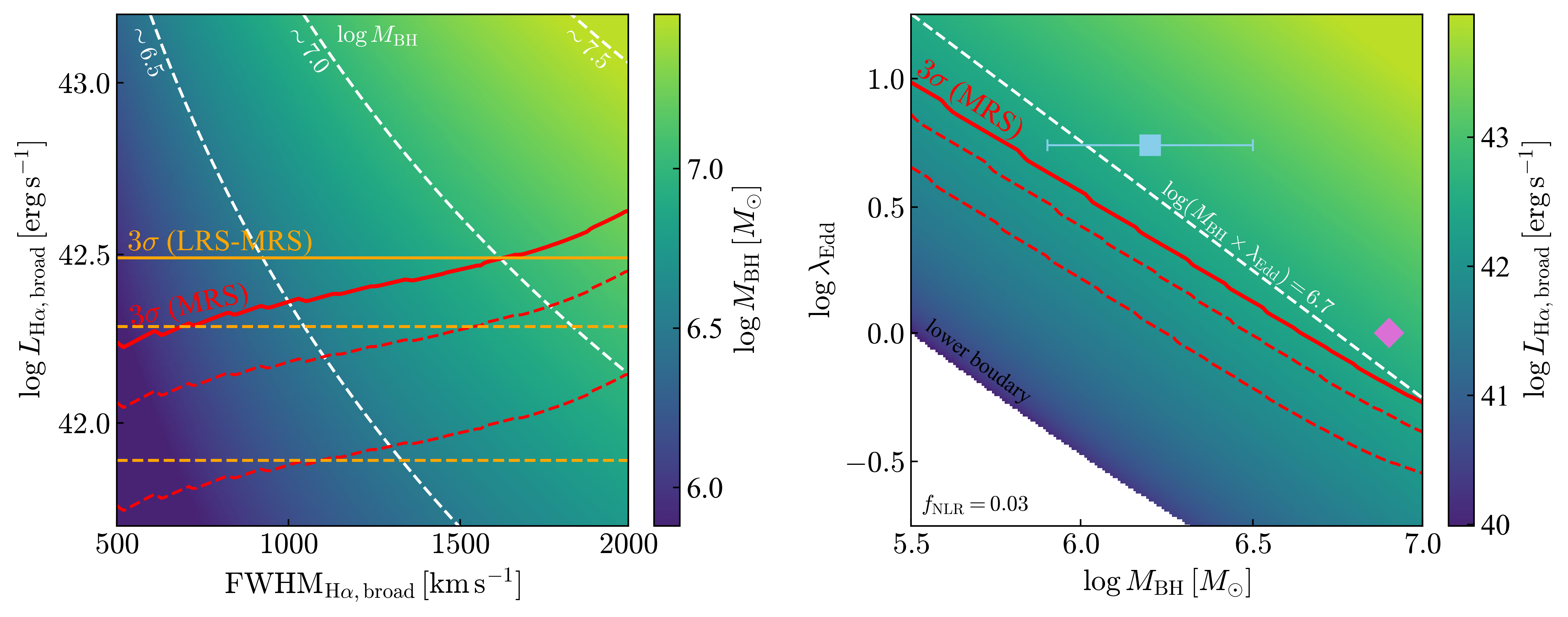}
\caption{Constraints on the $M_{\rm BH}$--$L_{\rm H\alpha, broad}$--${\rm FWHM}_{\rm H\alpha, broad}$ from equation (\ref{eq:eq1}) (left) and $M_{\rm BH}$--$L_{\rm H\alpha, broad}$--$\lambda_{\rm Edd}$ from equation (\ref{eq:eq3}) (right). 
The $1, 2, $ and $3\sigma$ upper limits from the MRS and LRS spectra and line-injection test in the MRS spectrum are shown as orange and red lines, respectively; any broad \ha\ line above these lines is excluded by our observational constraints. 
The contour levels of $M_{\rm BH}$ and $M_{\rm BH}\times\lambda_{\rm Edd}$ are shown in the white dashed lines in the left and right panels, respectively. 
In the right panel, we conservatively assume the fraction of the \ha\ emission from the NLR ($f_{\rm NLR}$) is 0.03, where the AGN contribution is most significant (see Figure \ref{fig:NLfraction}).
The lower boundary is determined from the lower limits on $L_{\rm bol}$, assuming $f_{\rm NLR}=0.03$ in equation (\ref{eq:eq3}).
The $\lambda_{\rm Edd}$ and $M_{\rm BH}$ in GN-z11 estimated in \citet{2024Natur.627...59M} and the accretion disk model presented in \citet{2026MNRAS.547ag379F} are compared in blue and purple markers, respectively, for comparison.
Our observations preferentially rule out massive black holes accreting at high Eddington ratios, whereas less massive and/or weakly accreting black holes remain consistent with the observational constraints.}
\label{fig:constraint}
\end{center}
\end{figure*}

If we assume that H$\beta$ is detected and estimate the dust extinction from the Balmer decrement (H$\alpha$/H$\beta$), we obtain $E(B-V)=0.32_{-0.32}^{+0.58}$ and $A_V=1.0_{-1.0}^{+1.8}$ mag using the \citet{1989ApJ...345..245C} extinction curve, and $E(B-V)=0.32_{-0.32}^{+0.61}$ and $A_V=0.9_{-0.9}^{+1.7}$ mag using the SMC extinction curve \citep{2003ApJ...594..279G}.
However, given the marginal significance of the H$\beta$ detection ($\sim2\sigma$) and the fact that the conservative upper limit derived from the emission-line map remains consistent with zero extinction under Case-B recombination ($F_{{\rm H}\beta}=0.81_{-0.06}^{+0.06}\times10^{-18}\,{\rm erg}\,{\rm s}\,{\rm cm}^{-2}$ assuming $n_e=10^4\,{\rm cm}^{-3}$ and $T_e=10^4\,{\rm K}$), we adopt the H$\beta$ flux inferred from H$\alpha$ assuming Case-B recombination as our fiducial value throughout the following analysis.

These measurements are broadly consistent with those obtained using the MIRI low-resolution spectrograph (LRS).
An updated reduction of the LRS spectrum of GHZ2 (following \citealt[][see Appendix \ref{appendix:app1}]{2026arXiv260202323A}) yields $F_{{\rm H}\alpha}=2.11_{-0.53}^{+0.67}\times10^{-18}\,{\rm erg}\,{\rm s}^{-1}\,{\rm cm}^{-2}$ and $F_{\rm [OIII]\lambda4959}=1.82_{-0.09}^{+0.08}\times10^{-18}\,{\rm erg}\,{\rm s}^{-1}\,{\rm cm}^{-2}$, consistent with the original measurements by \citet{2025NatAs...9..155Z} but with slightly better SNRs.
While the \ha\ fluxes agree well between MRS and LRS (within $\sim10\%$), the \oiiis\ flux measured with MRS is $\sim30\%$ higher than that measured with LRS. 
Since \ha\ and \oiiis\ are observed in different MRS channels, this discrepancy may arise from channel-dependent calibration uncertainties. 
However, as the origin of the discrepancy remains unclear and the \ha\ fluxes are consistent, we apply no correction factors when comparing the MRS and LRS measurements (see Section \ref{subsubsec:AGN_ha}).
The higher \oiiis\ flux results in an MRS-based gas-phase metallicity $\sim0.15\,{\rm dex}$ higher than the LRS-based estimate ($\log({\rm O/H})=7.40^{+0.52}_{-0.37}$), although the two remain consistent within $1\sigma$ uncertainties.
We note that the stratified ISM (see Section \ref{subsec:linewidth}) underestimates the metallicity relative to the one-zone assumption, as discussed in \citet{2026OJAp....960281C}.

%
%
%
%
%
%
\section{Results and Discussion}\label{sec:results}

\subsection{AGN activity from \ha\ line}\label{subsec:AGN_activity}

\subsubsection{Constraints on the \ha\ broad line}\label{subsubsec:AGN_ha}

To constrain the AGN activity in GHZ2, we search for a potential broad \ha\ component from the BLR.
As shown in Figure \ref{fig:spectra}, a narrow \ha\ line is robustly detected at $\sim13\sigma$. No clear broad component is detected.
In typical Type-1 AGN \citep{2001AJ....122..549V,2016A&A...585A..87S}, the broad component is expected to be equivalent to, or brighter than, the narrow line component.
Given that the narrow line has a FWHM of $\sim100\,{\rm km}\,{\rm s}^{-1}$ (see Table \ref{tab:tab1}), the MRS spectral resolution is sufficient to distinguish a broad component with ${\rm FWHM}\gtrsim300\,{\rm km}\,{\rm s}^{-1}$ from the narrow line.
The fact that no broad \ha\ component is detected could be used to constrain the presence of an unobscured AGN.

%
%
%
%
%
%
\begin{figure*}[htbp]
\begin{center}
\includegraphics[width=18cm,bb=0 0 1000 650, trim=0 1 0 0cm]{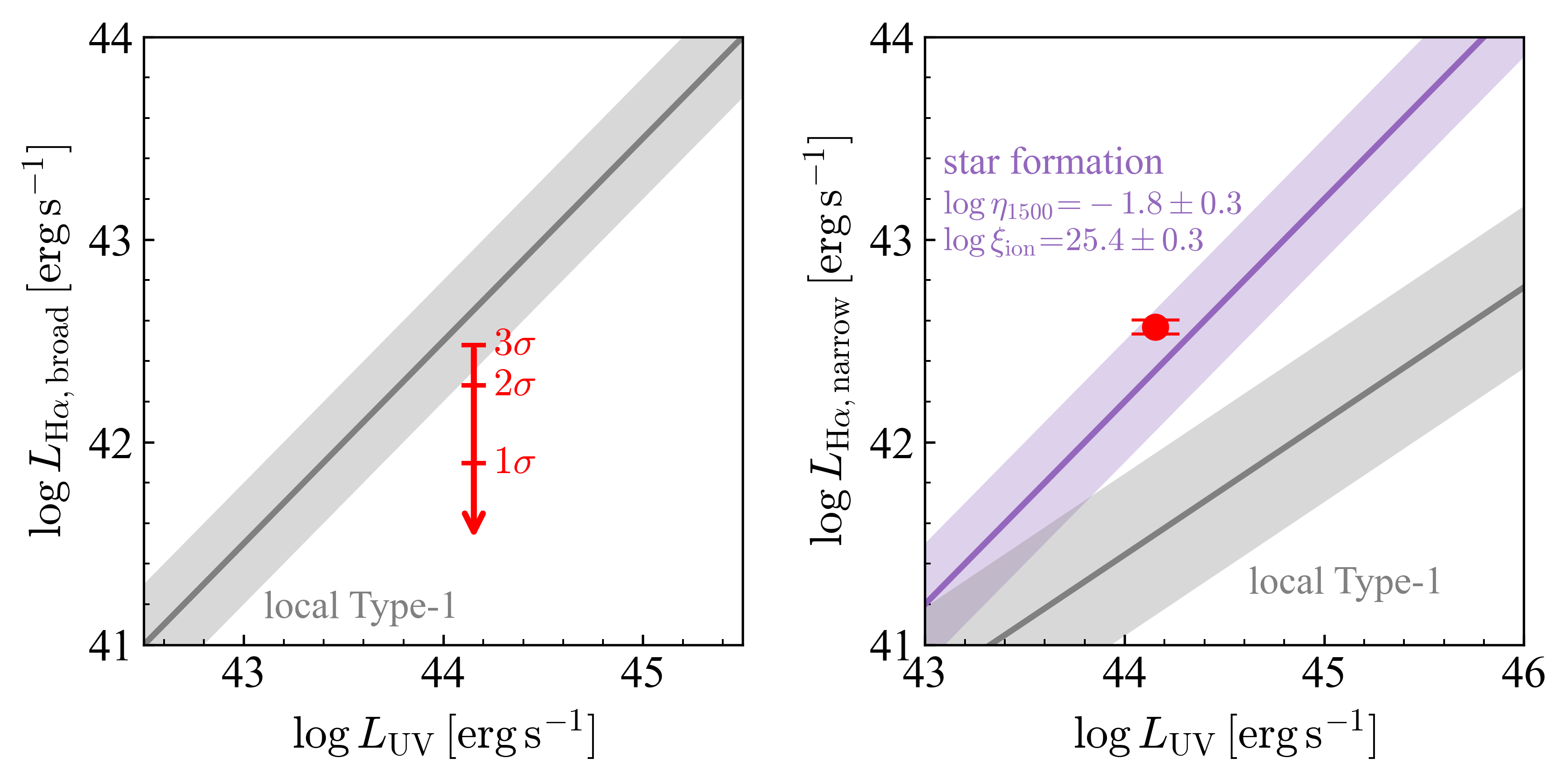}
\caption{
Comparison of the observed UV continuum luminosity of GHZ2 with the luminosities of broad (left) and narrow (right) H$\alpha$ emission. 
The red markers indicate our constraints on GHZ2, with the 3, 2, $1\sigma$  upper limits on the broad H$\alpha$ luminosity from the MRS and LRS spectra. 
The gray lines and shaded regions show the relations for local Type-1 AGNs, based on the broad H$\alpha$–UV relation of \citet{2012MNRAS.426.2703S} and the narrow-to-broad H$\alpha$ relation of \citet{2012MNRAS.423..600S}. 
The purple solid line and shaded regions in the right panel show the relation for star formation, assuming $\log\,\xi_{\rm ion}=25.4\pm0.3\,{\rm Hz}\,{\rm erg}^{-1}$ or $\log\,\eta_{1500}\equiv\log(L_{\rm H\alpha}/L_{\rm UV})=-1.8\pm0.3$ \citep{2017MNRAS.465.3637M,2023ApJ...952..133M}.
The observed broad \ha\ line, narrow \ha\ line, and UV luminosity are more consistent with the star formation than the Type-1 AGNs.}
\label{fig:NLfraction}
\end{center}
\end{figure*}

We first estimate the upper limit of the broad-line luminosity ($L_{\rm H\alpha,broad}$) from the comparison between the \ha\ flux derived from the MRS spectrum and that from the LRS spectrum.
Given the low spectral resolving power of the LRS mode ($R\sim100$), the LRS spectrum is expected to include contributions from both the narrow and broad \ha\ components. 
In contrast, the much higher resolving power of MIRI MRS ($R\sim3000$) allows the narrow component to be isolated, while a broad component, if present, may remain undetected due to its low signal-to-noise ratio per spectral channel. 
Therefore, the difference between the LRS and MRS flux measurements can be used to place upper limits on the broad \ha\ emission, accounting for their measurement uncertainties. While the nominal MRS ${\rm H}\alpha$ line flux is higher than that inferred from the LRS data ($F_{{\rm H}\alpha}=2.32_{-0.18}^{+0.17}\times10^{-18}\,{\rm erg}\,{\rm s}^{-1}\,{\rm cm}^{-2}$ vs $F_{{\rm H}\alpha}=2.11_{-0.53}^{+0.67}\times10^{-18}\,{\rm erg}\,{\rm s}^{-1}\,{\rm cm}^{-2}$),  taking into account the associated uncertainties, we derive 1, 2, and $3\sigma$ upper limits on the line flux difference of $<0.49$, $<1.19$ and $<1.89\times10^{-18}\,{\rm erg}\,{\rm s}^{-1}\,{\rm cm}^{-2}$.
These correspond to $\rm H\alpha$ broad-line luminosity upper limits of $\log L_{\rm H\alpha, broad}\,[{\rm erg}\,{\rm s}^{-1}]<41.90$, $42.28$, and $42.48$ (Figure \ref{fig:constraint}, left).

Next, we constrain $L_{\rm H\alpha, broad}$ and $M_{\rm BH}$ via a line injection simulation test using the narrow-line-subtracted MRS spectrum.
We inject artificial Gaussian emission lines with an amplitude range of $10^{-22}\sim10^{-18}\,{\rm erg}\,{\rm s}^{-1}\,{\rm cm}^{-2}\,\mathrm{\AA}^{-1}$ and a FWHM range of $300\sim2000\,{\rm km}\,{\rm s}^{-1}$ after taking into account the resolving power.
We then computed the expected integrated S/Ns of the broad component at each Gaussian profile as the square root of the sum of the squared S/N values over all spectral channels within the FWHM (${\rm S/N}_{\rm broad} = \left[\sum_{i \in {\rm FWHM}}(\sigma_{{\rm line},i})^2\right]^{1/2}$.
We computed the $M_{\rm BH}$ at the given ${\rm FWHM}_{\rm H\alpha, broad}$ and $L_{\rm H\alpha, broad}$ by adopting the following equation calibrated at $z\sim0$ \citep{2005ApJ...630..122G}:
\begin{equation}\label{eq:eq1}
\frac{M_{\rm BH}}{M_{\odot}}\!=\!2.0\times10^6
\left(\frac{L_{\rm H\alpha, broad}}{10^{42}\,{\rm erg}\,{\rm s}^{-1}}\right)^{0.55}\!\left(\frac{{\rm FWHM_{\rm H\alpha,broad}}}{10^3\,{\rm km}\,{\rm s}^{-1}}\right)^{2.06}
\end{equation}
where $L_{\rm H\alpha, broad}$ and ${\rm FWHM_{\rm H\alpha,broad}}$ are \ha\ broad line luminosity and FWHM, respectively.

The left panel of Figure \ref{fig:constraint} shows ${\rm FWHM}_{\rm H\alpha,broad}$-$L_{\rm H\alpha, broad}$ plane color coded by $M_{\rm BH}$ based on equation \ref{eq:eq1}.
The detectability of a broad \ha\ component depends not only on luminosity but also on its FWHM because the line flux is distributed over a larger number of spectral channels for broader profiles. 
Therefore, the MRS-based analysis does not provide a unique upper limit on $L_{\rm H\alpha, broad}$ independent of the assumed FWHM. 
The red curve in the left panel of Figure \ref{fig:constraint} shows the 1, 2, and $3\sigma$ upper limits as a function of FWHM derived from our injection tests.

Motivated by observations of QSOs at $z\sim6$ \citep{2020A&A...637A..84P,2021ApJ...914...36I}, we adopt a upper limit on the BH-to-dynamical mass ratio of $M_{\rm BH}/M_{\rm dyn}<0.1$. 
Given the dynamical mass estimated from the \ha\ emission line width ($M_{\rm dyn}=(1.0\pm0.4)\times10^8\,M_\odot$; see Section \ref{subsec:linewidth}), this corresponds to $\log(M_{\rm BH}/M_\odot)\lesssim7$. 
Remarkably, imposing this physically motivated constraint in our MRS-only analysis yields a $3\sigma$ upper limit of $\log L_{\rm H\alpha,broad},[{\rm erg}\,{\rm s}^{-1}]<42.47$, nearly identical to that independently inferred from the comparison of the LRS and MRS spectra ($<42.48$). 
The agreement between these two complementary approaches strengthens our constraint on the broad H$\alpha$ emission.
This $3\sigma$ upper limit corresponds to a broad-to-narrow line ratio of $L_{\rm broad}/L_{\rm narrow}<0.81$.
Assuming the broad H$\alpha$–UV scaling relation for local Type-1 AGN from \citet{2012MNRAS.426.2703S}, the upper limit on the broad H$\alpha$ luminosity implies that the AGN contributes less than $\sim70\%$, $\sim40\%$, and $\sim20\%$ of the observed UV continuum using the 3, 2, and $1\sigma$ upper limits, respectively (Figure \ref{fig:NLfraction}, left).

\subsubsection{Constraints on the Type-1 AGN contribution}\label{subsubsec:AGN_type1}
\begin{figure}[tb]
\begin{center}
\includegraphics[width=8.5cm,bb=0 0 1000 650, trim=0 1 0 0cm]{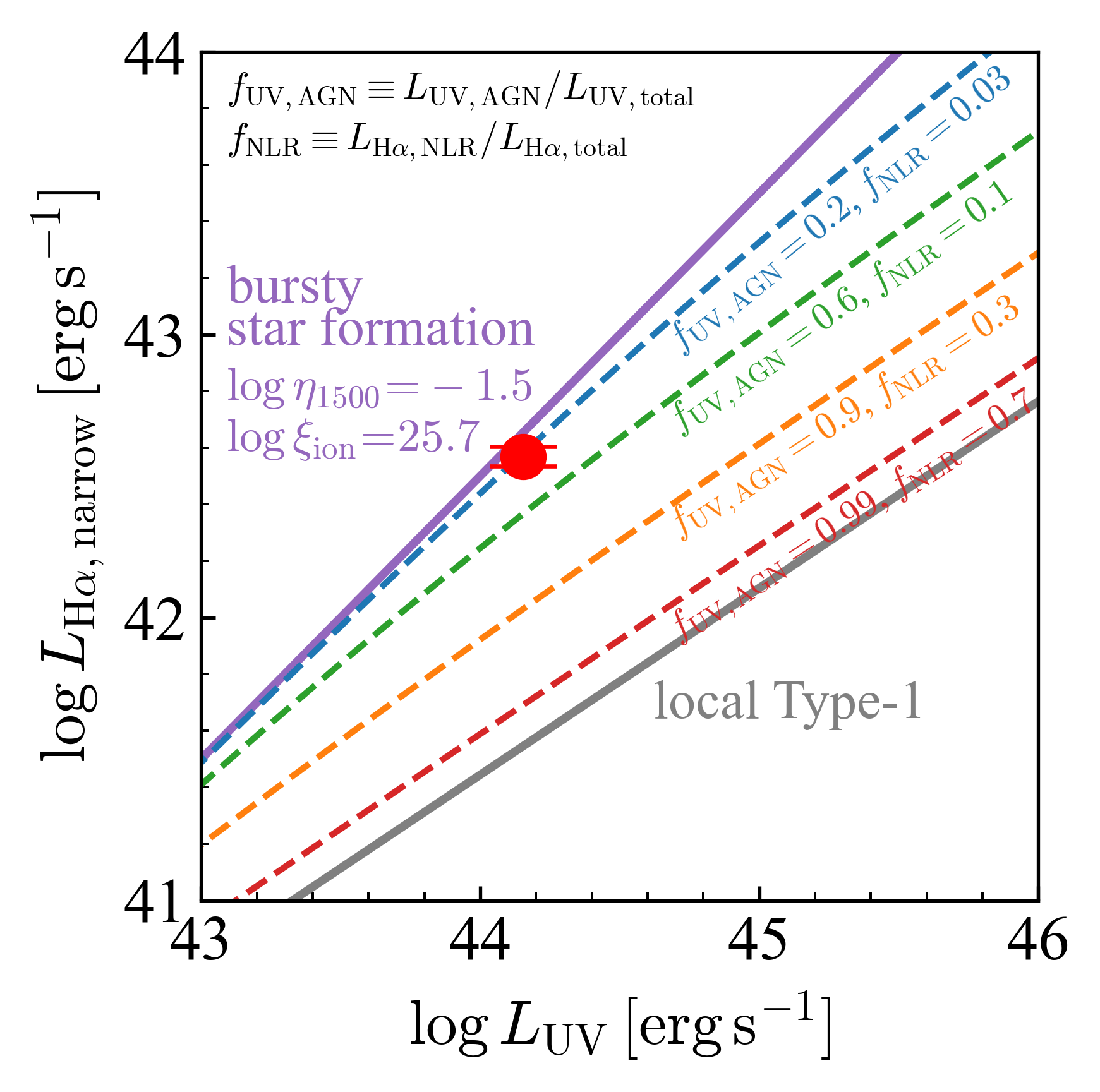}
\caption{The same figure as the right panel of Figure \ref{fig:NLfraction}, but combining the contributions from the NLR of AGN and star formation, assuming extreme star-forming conditions ($\log\eta_{1500}=-1.5$ or $\log\xi_{\rm ion}=25.7$). 
The colored dashed lines represent model $L_{\rm H\alpha, narrow}$-$L_{\rm UV}$ relationships for four example cases of the AGN contribution to the UV continuum ($f_{\rm UV,AGN}\equiv L_{\rm UV,AGN}/L_{\rm UV,total}$) of $f_{\rm UV,AGN}=0.2$, $0.6$, $0.9$, and $0.99$, corresponding to the fraction of narrow H$\alpha$ emission originating from the NLR ($f_{\rm NLR}\equiv L_{\rm narrow, NLR}/L_{\rm narrow, total}$) of $f_{\rm NLR}=0.03$, $0.1$, $0.3$, and $0.7$, respectively.
The large $f_{\rm UV, AGN}\gtrsim0.2$ or $f_{\rm NLR}\gtrsim0.03$ is not supported even in the case of the bursty star formation assumption.}
\label{fig:NLfraction2}
\end{center}
\end{figure}

We further investigate the possible AGN contribution by comparing the narrow H$\alpha$ line and UV continuum luminosities. 
As shown in the right panel of Figure \ref{fig:NLfraction}, GHZ2 lies well above the $L_{\rm H\alpha, narrow}$-$L_{\rm UV}$ relation expected for local Type-1 AGNs, derived from the narrow-to-broad H$\alpha$ relation of \citet{2012MNRAS.423..600S} and the broad H$\alpha$–UV continuum relation of \citet{2012MNRAS.426.2703S}. 
On the other hand, the inferred narrow $\rm H\alpha$ line luminosity is in good agreement with the $L_{\rm H\alpha, narrow}$-$L_{\rm UV}$ relation for normal star formation (ionizing photon production efficiency of $\log\,\xi_{\rm ion}=25.4\pm0.3\,{\rm Hz}\,{\rm erg}^{-1}$ or $\log\,\eta_{1500}\equiv\log(L_{\rm H\alpha}/L_{\rm UV})=-1.8\pm0.3$, \citealt{2017MNRAS.465.3637M,2023ApJ...952..133M}).
This suggests that the observed narrow H$\alpha$ emission is likely to be dominated by star formation, and cannot be significantly attributed to the AGN NLR.

A NLR-dominated origin for the narrow \ha\ emission is also disfavored by the line width and the AGN bolometric luminosities inferred from the narrow H$\beta$ line and the rest-frame UV continuum. 
The observed narrow \ha\ line ($\sim100\,{\rm km}\,{\rm s}^{-1}$) is narrower than the typical line widths of NLRs in local AGNs \citep[$\sim300$--$500\,{\rm km}\,{\rm s}^{-1}$,][]{2013MNRAS.430.2605Z}---although narrower NLR lines may be possible in high-redshift galaxies with shallower gravitational potentials \citep{2005ApJ...630..122G,2025A&A...700A..12M}.
Actually, if we assume that all the narrow \ha\ emission originates from the NLR, we estimate an AGN bolometric luminosity of $L_{\rm bol,H\beta}\simeq(40$–$120)\times10^{44}\,{\rm erg}\,{\rm s}^{-1}$, adopting ${\rm H}\alpha/{\rm H}\beta=2.85$ and the bolometric corrections of \citet{2019MNRAS.488.5185N}. 
Converting this luminosity to the expected UV continuum using the bolometric corrections from \citet{2019MNRAS.488.5185N}, we find that the predicted AGN UV luminosity exceeds the observed UV luminosity by a factor of $\sim8$–$20$. 
The resulting factor of $\sim8$–$20$ discrepancy disfavors an NLR-dominated origin of the narrow \ha\ emission under the assumption of a typical unobscured Type-1 AGN.

We then discuss the case that the narrow H$\alpha$ emission originates from both star formation and AGN activity.
The expected narrow H$\alpha$–UV luminosity relation depends on their relative contributions, as illustrated in Figure \ref{fig:NLfraction2}.
We define $f_{\rm UV,AGN}\equiv L_{\rm UV,AGN}/L_{\rm UV,total}$ as the AGN fraction of the observed UV continuum, and $f_{\rm NLR}\equiv L_{\rm narrow, NLR}/L_{\rm narrow, total}$ as the fraction of the observed narrow H$\alpha$ luminosity arising from the NLR.
Here we consider one of the most extreme cases, $\log\,\xi_{\rm ion}=25.7\,{\rm Hz}\,{\rm erg}^{-1}$ or $\log\,\eta_{\rm 1500}=-1.5$ (see model calculations in \citealt[][]{2023ApJ...952..133M}).
We find that the observed luminosities of GHZ2 can be reproduced with an AGN contribution of $f_{\rm UV,AGN}\sim0.2$ and $f_{\rm NLR}\simeq0.03$. 

Such a small NLR contribution is difficult to reconcile with the interpretation in the multi-zone ISM modeling ($f_{\rm NLR}\sim0.7$) presented in \citet[][]{2026OJAp....960281C}, where they performed multi-zone ISM photoionization modeling to reproduce the observed rest-frame UV, optical, and FIR emission lines and inferred that $\sim70\%$ of the narrow \ha\ emission originates from AGN-photoionized gas ($f_{\rm NLR}\sim0.7$) in their AGN+star formation model.  
Indeed, using the measured $L_{\rm H\alpha,narrow}$, the expected $L_{\rm UV,AGN}$ for $f_{\rm NLR}=0.7$ exceeds the observed UV luminosity by $\sim1.5\,{\rm dex}$ (Figure \ref{fig:NLfraction2}).
Since their multi-component star formation model also reproduces the observed emission lines without requiring a substantial AGN contribution, our constraints favor this scenario over their AGN+star formation model.

We examine whether more extreme assumptions about the host galaxy could accommodate a larger AGN contribution.
A higher $\xi_{\rm ion}$ or $\eta_{1500}$ in star formation would allow a larger AGN contribution, although such a ratio would require rather extreme conditions.
For example, $\log\eta_{1500}$ can reach $\simeq-1.4$ under an extremely bursty star formation history \citep{2023ApJ...952..133M} or $\log\eta_{1500}\simeq-1.5$ with dust attenuation such as $A_{V,\rm stellar}=0.5$\,mag \citep[see][]{2026ApJ..1000..159M} and $E(B-V)_{\rm stellar}/E(B-V)_{\rm nebular}=0.44$ \citep{2000ApJ...533..682C}. 
In these cases, the AGN contribution to the observed UV continuum increases to $f_{\rm UV, AGN}\sim0.3$–$0.4$, corresponding to $f_{\rm NLR}\simeq0.04$–$0.05$. 
We do not completely rule out these possibilities, but even with this higher H$\alpha$-to-UV ratio, the narrow H$\alpha$ emission remains predominantly powered by star formation, inconsistent with the AGN+star formation model in \citet{2026OJAp....960281C}.

We also assess the robustness of our constraints against uncertainties in the empirical scaling relations for Type-1 AGN (see also Appendix \ref{appendix:app2} for more discussion about the scaling relation).
As shown in Figure \ref{fig:NLfraction}, these relations have intrinsic scatters of $\sim0.4\,{\rm dex}$.
Even adopting the most conservative extreme of this uncertainty range, which maximizes the inferred AGN contribution, we obtain $f_{\rm UV,AGN}\lesssim0.25$ and $f_{\rm NLR}\lesssim0.1$.
Taken together, these conservative assessments of both the host-galaxy properties and the AGN scaling relations suggest that an unobscured AGN accretion disk is unlikely to dominate the observed rest-frame UV continuum in GHZ2.

\subsubsection{Constraints on the obscured AGN contribution}\label{subsubsec:AGN_type2}

The discussions in Section \ref{subsubsec:AGN_type1} are based on the Type-1 assumptions; if the BLR is obscured by dust tori, the constraint on $f_{\rm NLR}$ can be substantially relaxed \citep[e.g.,][]{2025ApJ...986..177B}. 
Such obscuration would also help accommodate the substantial NLR contribution in the high-ionization emission lines inferred by \citet{2025arXiv251103035C}, whose modeling does not explicitly account for the AGN continuum in their modeling.
For example, an extinction of $A_{\rm H\alpha,BLR}\simeq3.75$\,mag would allow $f_{\rm NLR}$ to be as high as 0.7. 
Assuming that the AGN accretion disk and BLR experience the same dust extinction, this would correspond to $A_{\rm V}\gtrsim4.5\,{\rm mag}$ and $A_{\rm UV}\gtrsim9\,{\rm mag}$ for the SMC \citep{2003ApJ...594..279G} or local AGN \citep{2007arXiv0711.1013G} extinction curves, suppressing the observed AGN UV emission by a factor of more than 4000. 
Thus, while we cannot robustly constrain the AGN contribution to the narrow H$\alpha$ emission in the presence of substantial obscuration, the observed UV continuum is unlikely to be dominated by the AGN.
This is supported by the blue UV slope of GHZ2 ($\beta_{\rm UV}\simeq-2.4$), which disfavors a dominant contribution from a dust-reddened AGN continuum. 


\subsubsection{Constraints on black hole mass and Eddington ratio}\label{subsubsec:AGN_comp}
For comparison with previous studies, we convert our constraints to the Eddington ratio ($\lambda_{\rm Edd}\equiv L_{\rm bol}/L_{\rm Edd}$), where the Eddington luminosity is given by $L_{\rm Edd}\,[{\rm erg}\,{\rm s}^{-1}]=1.25\times10^{38} M_{\rm BH}\,[M_{\odot}]$ \citep{1986rpa..book.....R}.
We calculate the luminosity at the rest-frame 5100\AA\ following \citet{2005ApJ...630..122G} calibration;
\begin{equation}\label{eq:eq3}
L_{5100}=10^{44}
\left(\frac{L_{\rm H\alpha, total}}{5.25\times10^{42}\,{\rm erg}\,{\rm s}^{-1}}\right)^{1/1.157}\,{\rm erg}\,{\rm s}^{-1}.
\end{equation}
Then the bolometric luminosity is computed by the bolometric correction in \citet{2006ApJS..166..470R}, $L_{\rm bol}=10.33\times L_{5100}$.
We note that the results do not change if we assume other representative bolometric correction factors, such as 9.26 from \citet{2011ApJS..194...45S} or $\sim12.5$ from \citet{2020MNRAS.495.3252S}.
Here we need to assume $f_{\rm NLR}$, as $L_{\rm H\alpha, total}$ includes both $L_{\rm H\alpha,broad}$ and $L_{\rm narrow, NLR}$.
We demonstrate the case with $f_{\rm NLR}=0.03$, where the AGN accretion disk makes the most significant contribution to the rest-frame UV continuum.

The right panel of Figure \ref{fig:constraint} shows the $M_{\rm BH}$--$\lambda_{\rm Edd}$--$L_{\rm H\alpha, broad}$ map with our $3\sigma$ upper limits.
Based on equation \ref{eq:eq3} ($L_{\rm bol}\propto L_{\rm broad}^{1/1.157}$), the equation of the Eddington luminosity ($L_{\rm Edd}\propto M_{\rm BH}$) and the definition of the Eddington ratio ($\lambda_{\rm Edd}\equiv L_{\rm bol}/L_{\rm Edd}$),  
the broad line luminosity is roughly proportional to the product of the Eddington ratio and BH mass, $L_{\rm broad}\propto(\lambda_{\rm Edd}\times M_{\rm BH})^{1.157}$.
Therefore, the upper limits on $L_{\rm H\alpha, broad}$ (Figure \ref{fig:constraint}, left) are converted to those on $\lambda_{\rm Edd}\times M_{\rm BH}$; which corresponds to $\log(\lambda_{\rm Edd}\times M_{\rm BH})\sim6.5$--6.7, depending on the $M_{\rm BH}$.
In our observation, an unobscured AGN with the broad-line properties inferred for GN-z11 by \citep{2024Natur.627...59M} would have been detected at $\sim6\sigma$.
The accretion disk model of \citet{2026MNRAS.547ag379F}, which assumes Eddington-limited accretion ($\lambda_{\rm Edd}=1$) in GHZ2, would also have been detectable.

%
%
%
%
%
%
\begin{figure}[tb]
\begin{center}
\includegraphics[width=8.5cm,bb=0 0 1000 650, trim=0 1 0 0cm]{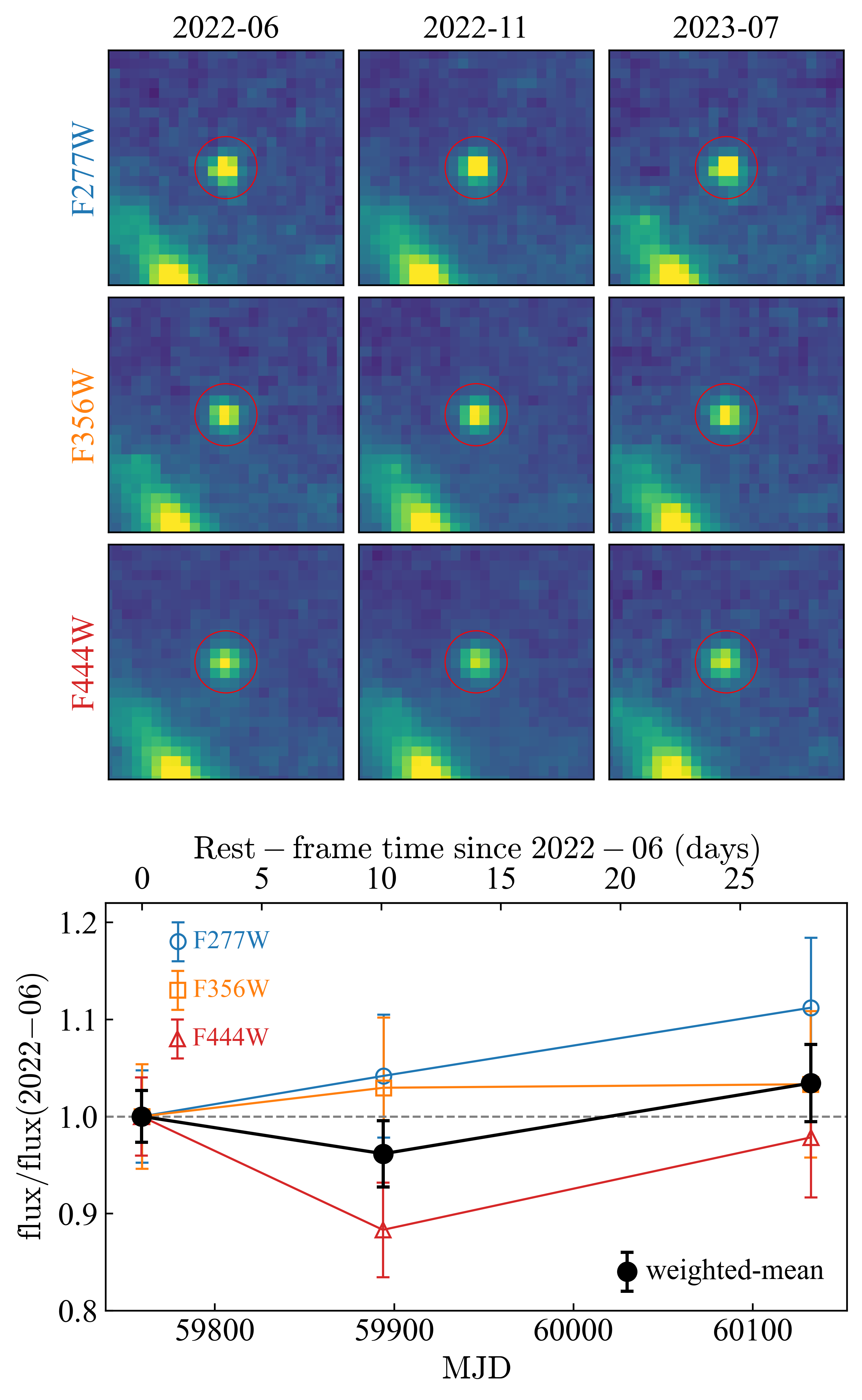}
\caption{Multi-epoch JWST/NIRCam imaging and rest-frame UV variability of GHZ2. (top cutout grid) $3''\times3''$ cutout images of GHZ2 in F277W, F356W, and F444W (from top to bottom) obtained in June 2022, November 2022, and July 2023 (from left to right). 
The red circles indicate the $0.2''$-radius apertures used for photometry.
(bottom) Flux ratios relative to the first epoch (June 2022) as a function of MJD. 
Blue circles, orange squares, and red triangles represent F277W, F356W, and F444W, respectively, while black filled circles show the inverse-variance-weighted mean of the three bands. 
The upper horizontal axis indicates the rest-frame time since the first epoch.
No significant variability is detected over the three epochs.}
\label{fig:TV}
\end{center}
\end{figure}

\subsection{Time variability}\label{subsubsec:AGN_time}

AGN variability is generally stochastic rather than periodic, with characteristic timescales of tens to hundreds of days in the rest frame \citep{2010ApJ...721.1014M,2014ApJ...784...92M}.
\citet{2026OJAp....960281C} identified possible variability in the O\,III$\lambda3133$ Bowen fluorescence line of GHZ2, while finding no significant variability in its rest-frame UV continuum. 
In this section, we revisit the rest-frame UV continuum variability of GHZ2 using multi-epoch JWST/NIRCam observations and extend the analysis to place constraints on the AGN contribution to the observed UV continuum ($f_{\rm UV,AGN}$). 

Figure \ref{fig:TV} shows the relative flux variations across the three NIRCam filters.
We adopt the multi-band damped random walk (DRW) framework of \citet{2025ApJ...995...24K}, assuming correlated variability across the three bands with no time lag.
The intrinsic AGN variability amplitude, $SF_{\infty}$, is estimated using the empirical relations in \citet{2010ApJ...721.1014M}, as adopted in recent time variability studies with JWST \citep{2025ApJ...995...24K,2025ApJ...983L..26T}.
We consider two representative black hole masses, $M_{\rm BH}=10^6\,M_{\odot}$ and $10^7\,M_{\odot}$, corresponding to rest-frame DRW timescales of 18.6 and 44.6 days, respectively. 
For the \citet{2025ApJ...995...24K} model, we adopt two sets of parameters, $(\log(M_{\rm BH}/M_{\odot}),\log\lambda_{\rm Edd})=(7,-0.25)$ and $(6,0.6)$, corresponding to the boundaries of the $3\sigma$ constraints from our MRS spectroscopy (Section \ref{subsubsec:AGN_ha}). 
For $\log(M_{\rm BH}/M_{\odot})=7.0$ and 6.0, these parameter sets yield intrinsic variability amplitudes of $SF_\infty\simeq0.19$--$0.24$ mag and 0.14--0.18 mag, respectively, across the three NIRCam filters, accounting for the wavelength dependence $SF_{\infty}\propto\lambda^{-0.479}$ \citep{2010ApJ...721.1014M}.
For a purely AGN-dominated UV continuum $f_{\rm UV, AGN}=1$, the models predict RMS flux variations of approximately 12–15\% over our longest rest-frame baseline of 28 days. 
However, no statistically significant variability is detected in our observations, motivating us to constrain the AGN contribution to the UV continuum using the DRW framework.
Note that lower Eddington ratios would generally predict larger intrinsic variability amplitudes under the \citet{2025ApJ...995...24K} model, yielding tighter constraints. 
For the \citet{2025ApJ...983L..26T} model, we instead estimate $SF_\infty$ from the AGN luminosity, which directly depends on the assumed AGN fraction $f_{\rm UV, AGN}$.

Assuming a non-variable stellar continuum, we model the observed variability as the intrinsic AGN variability diluted by $f_{\rm UV, AGN}$.
We assume a common $f_{\rm UV, AGN}$ across the three NIRCam filters, as they cover a relatively narrow rest-frame wavelength range of approximately 2100–3300\,\AA.
For each filter, we calculate the magnitude differences between the first epoch and the two subsequent epochs, yielding six measurements across the three filters. 
Following the multi-band DRW likelihood framework in \citet{2025ApJ...995...24K}, we construct a multivariate Gaussian likelihood using a covariance matrix that combines the DRW-predicted variability, scaled by $f_{\rm AGN}^2$, with the photometric uncertainties. 
This covariance accounts for both the temporal correlations between epochs and the correlations between filters arising from the assumed common AGN variability. 
We also account for the correlated uncertainties in the magnitude differences that share the same reference epoch. 
Adopting a uniform prior over $0\leq f_{\rm AGN}\leq1$, we derive posterior distributions for the AGN UV contribution.

The absence of significant variability places upper limits on the AGN contribution. Using the \citet{2025ApJ...995...24K} model, we obtain 84.1\% credible upper limits (corresponding to the upper $1\sigma$) of $f_{\rm AGN}<0.73$ for both black hole models. 
The \citet{2025ApJ...983L..26T} model yields tighter limits of $f_{\rm AGN}<0.63$ and $<0.55$ for $M_{\rm BH}=10^7\,M_{\odot}$ and $10^6\,M_{\odot}$, respectively.
Although these variability-based limits depend on the assumed AGN properties and variability model, these upper limits are consistent with the independent constraints derived from our MRS spectroscopy.
We note that \citet{2026OJAp....960281C} identified possible variability in the O\,{\sc iii}$\lambda3133$ fluorescence line, suggesting that nebular lines may be contributed by the AGN.

%
%
%
%
%
%
\begin{figure}[tb]
\begin{center}
\includegraphics[width=8.6cm,bb=0 0 1000 650, trim=0 1 0 0cm]{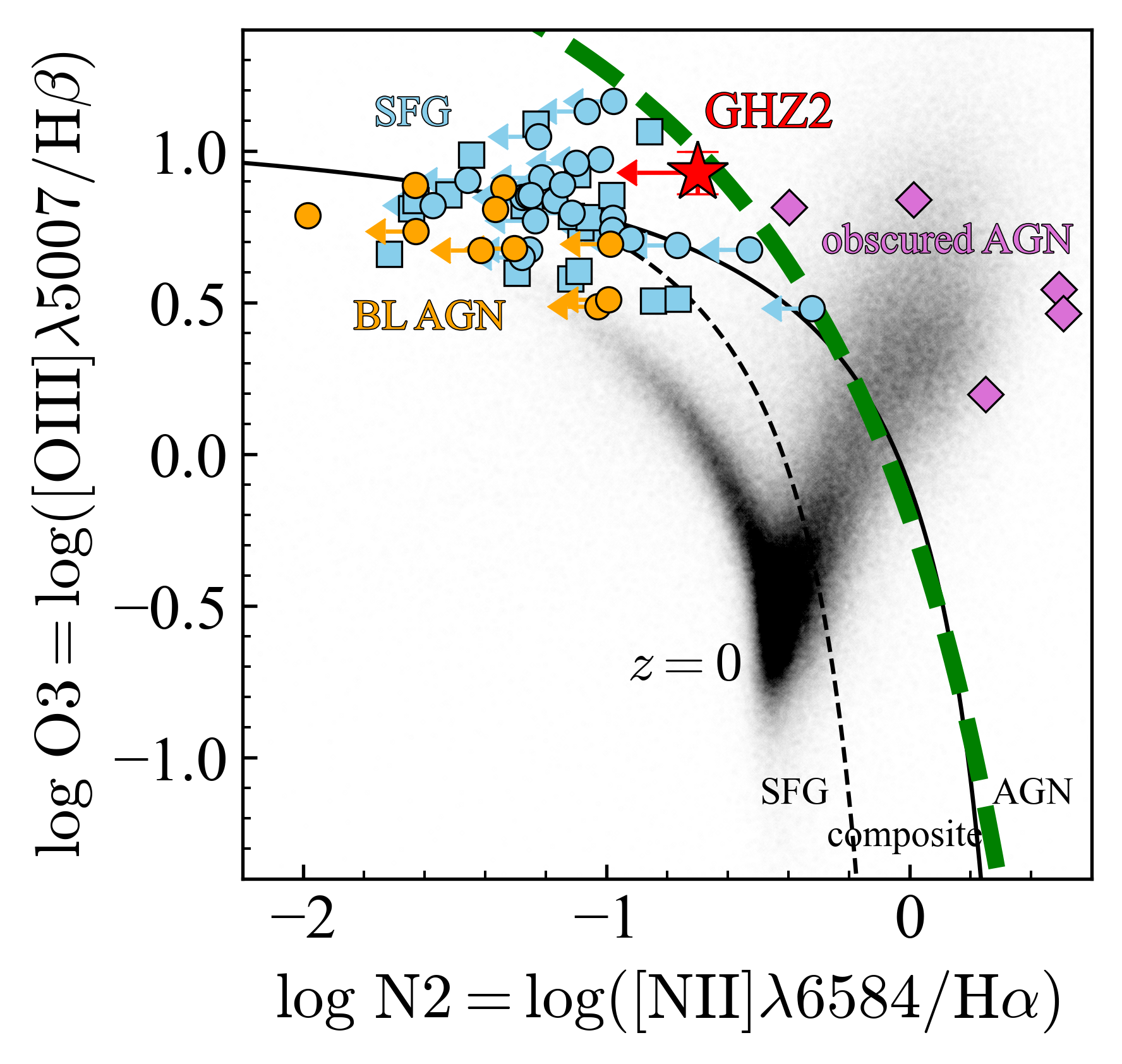}
\caption{N2 ([N\,{\sc ii}]$\lambda6584/{\rm H}\alpha$) vs. R3 ([O\,{\sc iii}]$\lambda5007/{\rm H}\beta$) diagram (a.k.a., the BPT diagram, \citealt{1981PASP...93....5B}). Our constraint for GHZ2 is shown in the red star, as well as those for the SFG \citep[blue,][]{2023ApJS..269...33N}, BL-identified AGN \citep[orange,][]{2023ApJ...959...39H}, and obscured AGN \citep[pink,][]{2025A&A...697A.175S} at $z\sim4-9$.
The local galaxies from SDSS DR16 are shown in black dots \citep{2020ApJS..249....3A}. 
Classification curves for the local SFG, AGN, and composite objects and for high-$z$ galaxies are shown in black \citep{2001ApJ...556..121K,2003MNRAS.346.1055K} and green curves \citep{2025A&A...697A.175S}, respectively.
Our constraints disfavor a metal-rich, dust-obscured AGN interpretation for GHZ2.}
\label{fig:bpt}
\end{center}
\end{figure}

\subsection{Line diagnostics}\label{subsubsec:AGN_bpt}

In Section \ref{subsec:AGN_activity}, we inferred the limited contribution of the AGN to the rest-frame UV continuum in AGN scenarios, and narrow lines may be dominated by the NLR only in the case of the Type-2 AGN.
In this section, we discuss the AGN possibility using line diagnostics.

In Figure \ref{fig:bpt}, we compare our results for GHZ2 with other observations and models in the N2 ([N\,{\sc ii}]$\lambda6584/{\rm H}\alpha$) and R3 ([O\,{\sc iii}]$\lambda5007/{\rm H}\beta$) diagram (the so-called N2-BPT diagram).
Since our constraints are consistent with the dust-free case-B recombination with $n_e=10^4\,{\rm cm}^{-3}$ and $T_e=10000\,{\rm K}$ (${\rm H}\alpha/{\rm H}\beta=2.85$, \citealt{2006agna.book.....O}), we adopt the R3 value based on the $F_{\rm H\beta}$ calculated from the $F_{\rm H\alpha}$.
We note that the \ha/\hb\ ratio does not change significantly under different nebular conditions, and the conclusion does not significantly change if we adopt actual measurements.
In addition to the SFG–AGN classification curves from \citet{2001ApJ...556..121K} and \citet{2003MNRAS.346.1055K}, we show the boundary proposed by \citet{2025A&A...697A.175S}, which is motivated by the models of \citet{2016MNRAS.462.1757G} and designed to conservatively identify AGNs at $z>3$.
The $2\sigma$ upper limit on N2 for GHZ2 is smaller than those of the obscured AGNs at $z=4-9$ and is also roughly comparable with the SFG regime \citep{2025A&A...697A.175S}, suggesting that GHZ2 is unlikely to be a metal-rich, obscured AGN.
We also compare the constrains for GHZ2 in S2 ([S\,{\sc ii}]$\lambda6733/{\rm H}\alpha$) and R3 diagram (the so-called S2-BPT diagram), and find a similar conclusion.
We note that this classification in BPT does not clearly deny the AGN possibility, as AGN models with low metallicity ($Z\lesssim0.5\,Z_{\odot}$) and high ionization ($\log U\gtrsim-3.0$) can also explain the observed ratio in GHZ2 \citep{2023A&A...679A..80C,2025A&A...697A.175S}.

Given the current observational constraints, it remains difficult to rule out an AGN contribution to the narrow emission lines. 
We also explore other diagnostic diagrams based on rest-frame optical emission lines, including the N2 and He2 (He\,{\sc ii}$\lambda4686/{\rm H}\beta$) diagram \citep{2012MNRAS.421.1043S,2025A&A...697A.175S} and O32 ([O\,{\sc iii}]$\lambda5007$/[O\,{\sc ii}]$\lambda3727$) and O3Hg ([O\,{\sc iii}]$\lambda4363$/H$\gamma$) diagram \citep{2024A&A...691A.345M}.
Assuming Case-B recombination ${\rm H}\alpha/{\rm H}\beta=2.85$ and ${\rm H}\gamma/{\rm H}\beta=0.47$ ($n_e=10^4\,{\rm cm}^{-3}$ and $T_e=10000\,{\rm K}$, \citealt{2006agna.book.....O}), we obtain upper limits of $\log$(He\,{\sc ii}$\lambda4686/{\rm H}\beta)<0.0$ and $\log$([O\,{\sc iii}]$\lambda4363$/H$\gamma)<0.56$.
However, these limits are not sufficiently stringent to distinguish between AGN and stellar photoionization.
Similarly, the R3 and Ne3O2 ([Ne\,{\sc iii}]$\lambda3869$/[O\,{\sc ii}]$\lambda3727$) diagram (the so-called OHNO diagram) does not provide a definitive classification, as GHZ2 remains consistent with both AGN and star-forming models \citep[see also,][]{2024ApJ...975..245C}.

\subsection{Insight into the starburst nature of  GHZ2}\label{subsec:sf}

In Section \ref{subsec:AGN_activity}, we mainly discuss the AGN possibility and infer that the rest-frame UV continuum in GHZ2 is not likely to be dominated by AGN activity.
While it remains unclear what the contribution of the obscured AGN is to the narrow lines, we discuss the origin of the bright UV emission in GHZ2 under the starburst scenario in which the observed nebular emission is predominantly powered by star formation.

Recent studies of GN-z11 at $z=10.6$ have suggested that its extreme properties may be associated with intense star formation in a highly compact environment. 
\citet{2025A&A...695A.250A} found that its high star formation rate surface densities ($\log\Sigma_{\rm SFR}/M_{\odot}\,{\rm yr}^{-1}\,{\rm kpc}^{-2}\sim3$) and stellar mass surface densities ($\log\Sigma_{\ast}/M_{\odot}\,{\rm pc}^{-2}\sim4.5$) are comparable to those of dense stellar clusters, suggesting a possible feedback-free starburst phase \citep{2023MNRAS.523.3201D,2024A&A...690A.108L}. 
More recently, \citet{2026arXiv260812699C} presented deep rest-frame UV spectroscopy, revealing stellar wind features consistent with a young population of VMSs ($>100\,M_\odot$). 
Their stellar population modeling suggests that the UV continuum is dominated by very young stellar populations containing VMSs, providing a possible explanation for the remarkable UV brightness of GN-z11.
The detection of highly ionized outflows does not necessarily contradict a feedback-free starburst scenario, as the presence of outflowing ionized gas does not imply efficient removal of the dense, gravitationally bound star-forming gas.
In addition, GN-z11 exhibits an unusually high N/O abundance \citep[$\log({\rm N/O})\gtrsim-0.5$,][]{2023ApJ...959..100I,2023MNRAS.523.3516C}, which has been linked to dense stellar cluster formation and the possible formation of proto-globular clusters \citep{2023A&A...673L...7C,2024ApJ...966...92S,2024A&A...681A..30M}.
In particular, chemical enrichment by supermassive stars (SMSs) formed in such environments has been proposed as a possible explanation for the nitrogen enhancement \citep{2018MNRAS.478.2461G,2023A&A...673L...7C,2026A&A...710A.239E}.

GHZ2 shares several properties with GN-z11. 
It shows high $\Sigma_{\rm SFR}$ and $\Sigma_{\ast}$ \citep[$\log\Sigma_{\rm SFR}/M_{\odot}\,{\rm yr}^{-1}\,{\rm kpc}^{-2}\sim3$ and $\log\Sigma_{\ast}/M_{\odot}\,{\rm pc}^{-2}\sim5$,][]{2024ApJ...975..245C}, elevated N/O \citep[$\log({\rm N/O})\sim-0.6$,][]{2024ApJ...972..143C}, and the elevated H$\alpha$-to-UV luminosity ratio indicating a recent enhancement of star formation ($\log L_{\rm H\alpha}/L_{\rm UV}>-1.6$, see Table \ref{tab:tab1} and also \citealt{2024ApJ...977L...9Z}). 
Together with its remarkably compact morphology and enhanced N/O abundance, these properties are consistent with a scenario in which GHZ2 is undergoing intense, feedback-free star formation accompanied by the formation of dense stellar clusters. 
For instance, the estimated free-fall time following \citet{2023MNRAS.523.3201D} assuming a gas density of $n\sim10^3\,{\rm cm}^{-3}$, or a gas mass of $M_{\rm gas}\gtrsim10^7\,M_\odot$ (reasonable estimation based on the ionized gas masses from \citealt{2026ApJ..1000..159M} or stellar mass from \citealt{2024ApJ...977L...9Z}) distributed within the effective radius of $r_e\simeq39$\,pc is $t_{\rm ff}\lesssim1$\,Myr.
This short free-fall time is consistent with the feedback-free starburst scenario.
A young stellar population containing VMSs could contribute substantially to its UV luminosity, as proposed for GN-z11, consistent with our constraints on the AGN contribution to the observed UV continuum. 
Furthermore, runaway stellar collisions may produce SMSs, whose CNO-processed ejecta could contribute to the observed nitrogen enrichment \citep{2018MNRAS.478.2461G,2023A&A...673L...7C,2026A&A...710A.239E}. 
The subsequent collapse of SMSs could also provide a pathway for the formation of massive black hole seeds \citep{2004Natur.428..724P,2013MNRAS.430.1018F}.

A star-formation-dominated scenario involving massive stars may thus provide a coherent explanation for the UV brightness, elevated H$\alpha$-to-UV luminosity ratio, compact morphology, and nitrogen enrichment of GHZ2, without requiring a substantial AGN contribution.
Nevertheless, this interpretation remains inconclusive, as the current observations do not exclude an obscured AGN, and neither the formation of SMSs nor the presence of a massive black hole seed can be directly established.

\subsection{Possible evidence of density stratification}\label{subsec:linewidth}

\begin{figure}[tb]
\begin{center}
\includegraphics[width=8.6cm,bb=0 0 1000 650, trim=0 1 0 0cm]{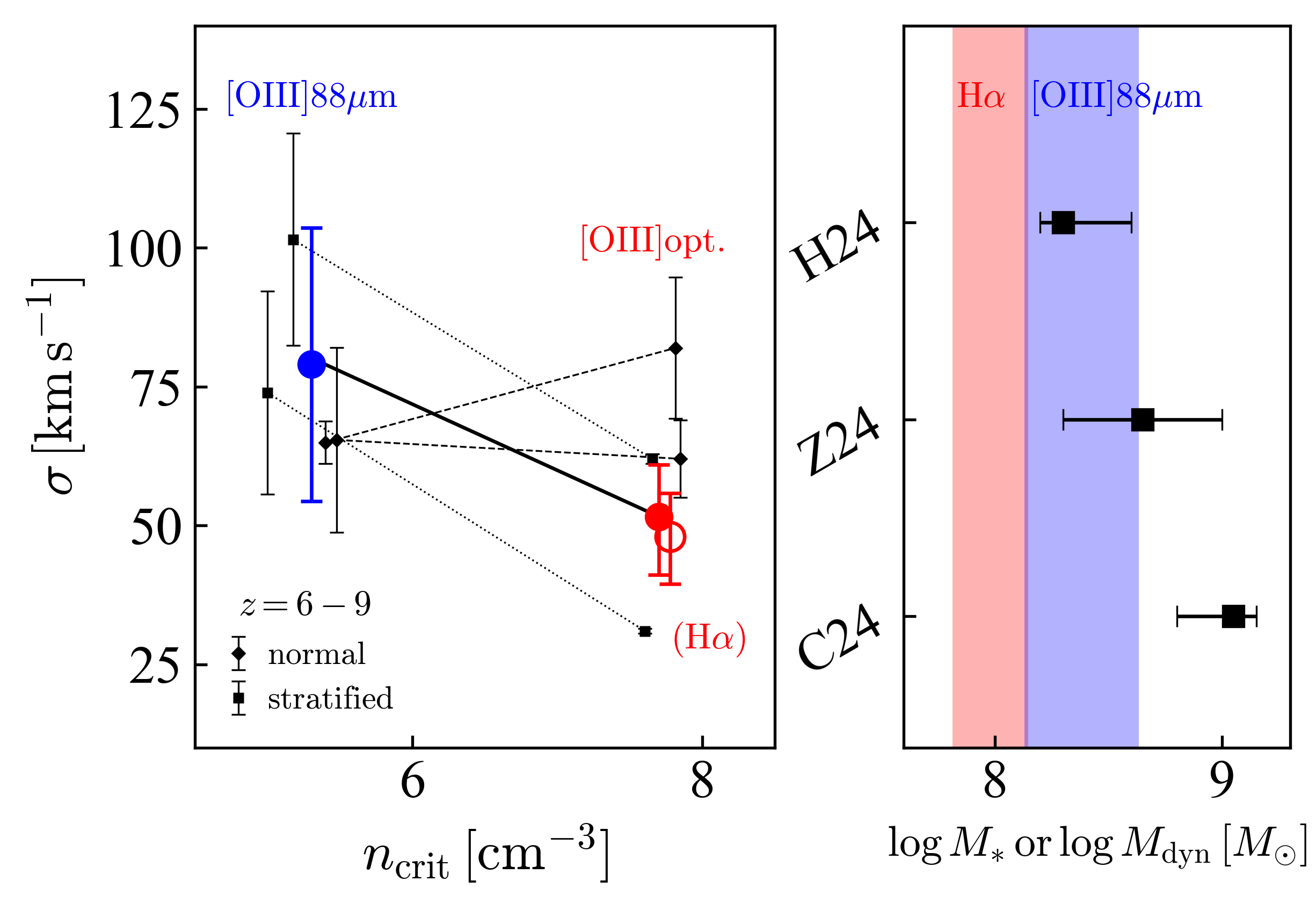}
\caption{[left] The velocity width ($\sigma_v$) comparison between rest-frame optical lines (\oiiis\ and \ha) and FIR line (\oiiifir). 
Our results for \oiiis\ and an \oiiifir\ measurement from \citealt{2024ApJ...977L...9Z} are shown in red and blue markers, respectively.
Although the \ha\ line is not assigned a critical density, its width is also shown in red open markers next to \oiiis\ based on the ISM modeling results \citep[][see text]{2026OJAp....960281C}.
Comparison samples at $z\sim6-9$ are shown in black markers, divided into systems without reported evidence for strong ISM stratification (SXDFNB1006-2 and MACS1149-JD1, \citealt{2018Natur.557..392H,2024MNRAS.533.2488M,2023ApJ...945...69R,2025MNRAS.544.4722R}) and complex/stratified ISM (COS-2987 and RXCJ2248-ID3, \citealt{2025ApJ...991L..38U,2025arXiv251114658C}).
[right] Comparison of dynamical masses derived from different emission lines (\ha\ or \oiiifir) with stellar masses from previous studies (\citealt{2024ApJ...972..143C}; C24, \citealt{2025NatAs...9..155Z}; Z25, \citealt{2025ApJ...980..138H}; H25).
The optical emission lines tend to have narrower $\sigma_v$ and to imply smaller dynamical masses than those estimated from the FIR line, implying these lines trace different regions within GHZ2.}
\label{fig:linewidth}
\end{center}
\end{figure}

Recent observations suggest that some of the high-$z$ galaxies may not have a simple, well-mixed ISM but rather a complex, stratified ISM \citep{2025ApJ...993..204H,2025ApJ...991L..38U}.
Figure \ref{fig:linewidth} shows the line width as a function of the critical density.
\oiiis\ shows narrower line width than \oiiifir\ in GHZ2 at $\sim1\sigma$ significance.
The narrower optical \oiii\ line is qualitatively consistent with the trend seen in systems previously interpreted as having multiphase or stratified ISM structures (e.g., COS-2987, \citealt{2025ApJ...991L..38U} and RXCJ2248-ID3, \citealt{2025arXiv251114658C}) rather than systems characterized by a single ISM structure (e.g., SXDFNB1006-2, \citealt{2023ApJ...945...69R,2025MNRAS.544.4722R} and MACS1149-JD1, \citealt{2018Natur.557..392H,2024MNRAS.533.2488M}) in [O\,{\sc iii}]-emitting gas.

Recently, \citet{2026OJAp....960281C} investigated the ISM conditions in GHZ2 using a multi-zone model of the nebular conditions.
They suggested (at least) a two-component ISM structure
in GHZ2, where the optical and FIR \oiii\ lines mainly come from high- and low-density regimes, respectively.
In their modeling, a similar (or higher) fraction of the \ha\ originates from high-density regimes.
This picture is supported by the line width comparison between \ha\ and \oiiis\, since \ha\ and \oiiis\ have line widths comparable to each other.

%
%
%
%
%
%

We compute the dynamical mass ($M_{\rm dyn}$) using equation (1) of \citet{2024ApJ...977L...9Z}, adopting $r_e=39\pm11,{\rm pc}$ from \citet{2023ApJ...951...72O}, consistent with the independent measurement by \citet[][$<80\,{\rm pc}$]{2024ApJ...975..245C}.
With the \oiiifir\ line width, we find $M_{\rm dyn}=(2.7\pm0.7)\times10^8\,M_{\odot}$, which is comparable with the stellar masses estimated in the previous studies \citep{2024ApJ...972..143C,2025NatAs...9..155Z,2025ApJ...980..138H}, specifically when we take potential large $r_e$ in \citet[][$r_e=105\pm9\,{\rm pc}$]{2022ApJ...938L..17Y} into account.
On the other hand, the \ha-based dynamical mass is $M_{\rm dyn}=(1.0\pm0.4)\times10^8\,M_{\odot}$, which is lower than the stellar masses, suggesting that \ha\ does not trace the global galactic ISM.
It does not change if we utilize the \oiiis\ line width.
From the constraints on the AGN activity and the comparison of the line widths, we suggest that GHZ2 possibly has a stratified ISM structure: a low-density, global galaxy structure traced by FIR \oiii\ lines, and a high-density component, plausibly associated with a compact star-forming region or a compact NLR powered by a metal-poor obscured AGN, traced by optical lines.
The adopted size may represent the galaxy-wide component traced by the FIR emission, while the high-density region may be substantially more compact. 
In this case, the dynamical mass inferred from the optical line widths would be smaller than our estimate. 
However, this possibility does not affect our main conclusions.

%
%
%
%
%
%
\section{Summary}\label{sec:summary}
In this paper, we have investigated the AGN activity and ISM conditions of one of the brightest galaxies at $z>10$, GHZ2, based on ultra-deep MIRI/MRS observations.
From the high spectral resolution observations covering rest-frame optical emission lines, we find the following;

\begin{itemize}

\item The narrow \ha\ line (${\rm FWHM}\sim110\,{\rm km}\,{\rm s}^{-1}$) is detected at $\sim13\sigma$ level.
From the lack of a clear detection of the \ha\ broad component, we obtain our $3\sigma$ upper limit of $L_{\rm H\alpha, broad}<10^{42.48}\,{\rm erg}\,{\rm s}^{-1}$ from the comparison of the \ha\ flux from our MRS spectrum and that from the updated LRS spectrum \citep{2025NatAs...9..155Z,2026arXiv260202323A}.
From the line-injection test, we find this upper limit corresponds to $\log (M_{\rm BH}/M_{\odot})\lesssim7.0$ or $M_{\rm BH}/M_{\rm dyn}\lesssim0.1$.
Conversely, assuming a reasonable upper limit of $M_{\rm BH}/M_{\rm dyn}<0.1$ yields $L_{\rm H\alpha, broad}<10^{42.47}\,{\rm erg}\,{\rm s}^{-1}$ in the MRS-based analysis, suggesting both approaches provide a consistent upper limit on $L_{\rm H\alpha, broad}$.
From the clear detection of the narrow \ha\ line, the broad-to-narrow line ratio should be $L_{\rm broad}/L_{\rm narrow}<0.81$.


\item The upper limit on $L_{\rm H\alpha, broad}$, the observed $L_{\rm H\alpha, narrow}$, and $L_{\rm UV}$ is more consistent with star formation ($\log\,\xi_{\rm ion}=25.4\pm0.3\,{\rm Hz}\,{\rm erg}^{-1}$ or $\log\,\eta_{1500}=-1.8\pm0.3$) rather than the AGN, suggesting that the narrow \ha\ line is likely to be dominated by the photoionization of the star formation.
This is also supported by the perspective of the narrow line width and the bolometric luminosity derived from \hb\ and UV.

\item We further investigated the possible AGN contribution by introducing $f_{\rm UV, AGN}$, the contribution of the AGN accretion disk to the observed UV continuum, and $f_{\rm NLR}$, the fraction of the narrow \ha\ luminosity arising from the NLR. 
If we assume the extreme case of $\log\eta_{1500}=-1.5$, we find that a small $f_{\rm UV, AGN}$ of $\sim0.2$ and  $f_{\rm NLR}$ of $\sim0.03$. 
This small $f_{\rm NLR}$ is inconsistent with the multi-zone ISM modeling presented in \citet[][]{2026OJAp....960281C}, where a substantial fraction of the \ha\ is contributed by the AGN photoionization in the AGN+star formation model.
This tension could be relaxed if the BLR is obscured; however, the required attenuation ($A_{V}>4.5$\,mag or $A_{\rm UV}>9$\,mag) makes the AGN contribution to the observed rest-frame UV continuum negligible.
No clear time variability in the rest-frame UV wavelength also supports these results.
These estimations suggest that the emission from an AGN accretion disk is unlikely to dominate the observed rest-frame UV continuum of GHZ2.

\item The constraints on the N2 vs O3 BPT diagram do not support that GHZ2 is a metal-rich, dust-obscured Type-2 AGN.
Other line diagnostics, such as the N2 vs He2, O32 vs O3Hg, and R3 vs Ne3O2 (OHNO) diagrams, do not provide a definitive classification of AGN and star formation regarding its narrow-line component.
While the current observations do not exclude a metal-poor obscured AGN, its compact morphology, elevated H$\alpha$-to-UV luminosity ratio, and enhanced N/O abundance may be consistent with a feedback-free starburst accompanied by dense stellar cluster formation.
Such an environment could favor the formation of VMSs and SMSs, potentially explaining its UV brightness and nitrogen enrichment, respectively.

\item The \oiiis\ line velocity width is comparable with that of \ha, and smaller than that of \oiiifir\ from ALMA observations at $\sim1\sigma$ significance.
Together with recent multi-zone modeling of the nebular emission in GHZ2, the smaller velocity widths in the rest-frame optical lines are in line with the trend of systems with the stratified ISM in which FIR \oiii\ lines trace a low-density global galaxy structure, while the rest-frame optical lines preferentially trace a high-density component, plausibly associated with a compact star-forming region or a compact NLR powered by a metal-poor obscured AGN.

\end{itemize}

Our study demonstrates the importance of MIRI observations covering longer than rest-frame optical wavelengths, in addition to the rest-frame UV wavelengths covered by NIRSpec.
These results highlight the unique role of MIRI/MRS in resolving rest-frame optical emission lines at $z>10$, providing direct constraints on both broad-line AGN activity and the kinematics of distinct ionized-gas phases.
In addition, a unique capability of MRS will enable us to reveal rest-frame NIR lines like the Paschen series, which would be crucial both in revealing possible obscured broad lines and helping to constrain the reddening \citep[e.g.,][]{2017MNRAS.467..540L}.
As demonstrated in \citet{2026A&A...706A..46C}, MIRI photometry, in addition to spectroscopy, enables us to constrain the underlying rest-frame optical continuum and could be critical to reveal key features of the Type-2 AGNs at $z>10$.
Deep rest-frame UV spectra will further sharpen the starburst scenario of GHZ2 (GO7201, PI: Castellano, see also \citealt{2026arXiv260812699C}).

\begin{acknowledgments}
The authors acknowledge the GLASS teams led by Tommaso Treu for developing their observing programs. 
The {\it JWST} data presented in this article were obtained from the Mikulski Archive for Space Telescopes (MAST) at the Space Telescope Science Institute. 
The specific observations analyzed can be found in the MAST \dataset[10.17909/wz7w-2208]{http://dx.doi.org/10.17909/wz7w-2208}.
Data analysis was in part carried out using the Multi-wavelength Data Analysis System operated by the Astronomy Data Center (ADC), National Astronomical Observatory of Japan.
IM and JAZ acknowledge funding from JWST-GO-07078.027.
J.A.-M. acknowledges support from grant PID2024-158856NA-I00 from the Spanish Ministry of Science and Innovation/State Agency of Research MCIN/AEI/10.13039/501100011033 and by “ERDF A way of making Europe”. 
J.A.-M. also acknowledges support from grant CSIC/BILATERALES2025/BIJSP25022.
MC acknowledges INAF GO Grant 2024 ``Revealing the nature of bright galaxies at cosmic dawn with deep JWST spectroscopy''.
PS acknowledges financial support from INAF RF2024 Large Grant ``UNDUST: UNveiling the Dawn of the Universe with JWST''.
\end{acknowledgments}

\appendix

\section{LRS spectrum of GHZ2}\label{appendix:app1}
\begin{figure}[tb]
\begin{center}
\includegraphics[width=8.6cm,bb=0 0 1000 650, trim=0 1 0 0cm]{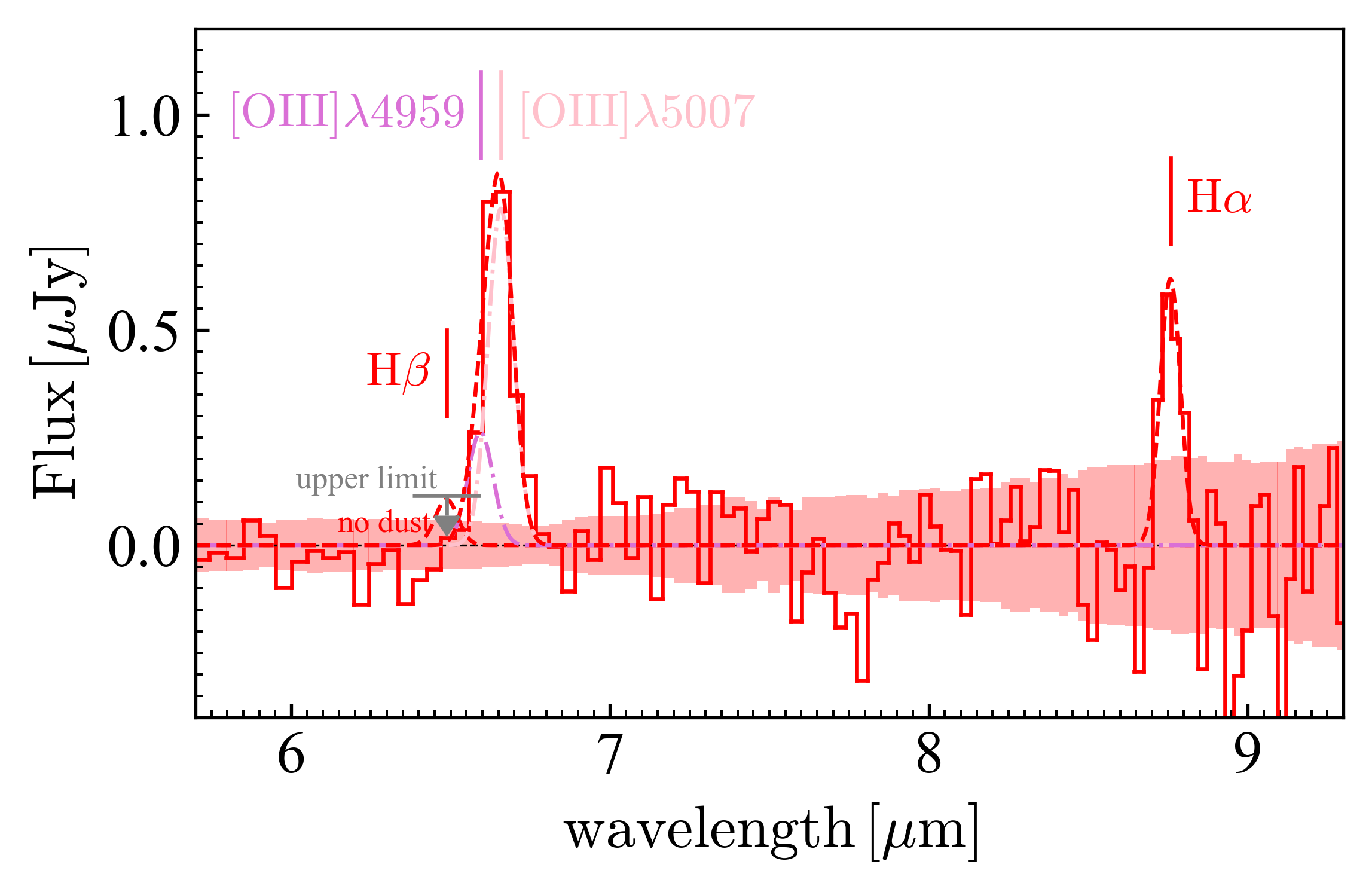}
\caption{The LRS spectrum of GHZ2, re-calibrated following the calibration process presented in \citet{2026arXiv260202323A}. 
The $1\sigma$ uncertainties and best-fit Gaussian functions for the \ha\ and \oiii\ doublet (unresolved) are shown in shaded regions and the dashed lines.
The expected \hb\ strength assuming ${\rm H\alpha}/{\rm H\beta}=2.85$ is also shown in the red dashed line, with the $2.5\sigma$ upper limit at the corresponding channels (gray bar).
Basic outcomes from the spectrum are comparable with the original measurements in \citet{2025NatAs...9..155Z}, while the noise level decreased by a factor of $\sim1.2$.}
\label{fig:spec_LRS}
\end{center}
\end{figure}

We utilize the LRS spectra of GHZ2 to compare \ha\ flux obtained from our MRS observations in Section \ref{subsubsec:AGN_ha}.
Here we re-calibrate the LRS spectra by adopting the same calibration and data reduction process used in \citet{2026arXiv260202323A}.
The main difference from the reduction of \citet{2025NatAs...9..155Z} lies in the background subtraction procedure, which employs a master background constructed from multiple exposures, followed by an exposure-by-exposure residual background correction. This approach yields an approximately $\sim20\%$ improvement in the S/N, although the contribution of each modification is difficult to quantify, particularly because \citet{2025NatAs...9..155Z} also performed an additional background subtraction.
Figure \ref{fig:spec_LRS} shows the resulting spectrum.
The measured \ha\ and \oiii\ fluxes are $F_{{\rm H}\alpha}=2.11_{-0.53}^{+0.67}\times10^{-18}\,{\rm erg}\,{\rm s}^{-1}\,{\rm cm}^{-2}$ and $F_{\rm [OIII]\lambda4959}=1.82_{-0.09}^{+0.08}\times10^{-18}\,{\rm erg}\,{\rm s}^{-1}\,{\rm cm}^{-2}$, respectively, consistent with the original measurements by \citet{2025NatAs...9..155Z}.

%
%
%
%
%
%

\section{The scaling relations}\label{appendix:app2}

In section \ref{subsubsec:AGN_type1}, we adopted the scaling relations from \citet{2012MNRAS.423..600S,2012MNRAS.426.2703S}, which are calibrated using low-redshift Type-1 AGNs.
Their applicability to faint AGNs at high redshift remains uncertain. 
For the broad H$\alpha$–UV continuum luminosity relation, observations of luminous quasars up to $z\sim6$ suggest no significant evolution from the local relations \citep{2015ApJ...806..109J}, although these quasars are substantially more luminous than the AGNs considered here. 

Fainter BLAGNs, including LBDs, provide a more relevant comparison in terms of luminosity. 
Recent spectroscopic surveys have identified a large population of BLAGNs at high redshifts \citep[e.g.,][]{2025ApJ...986..165T}.
However, the AGN contribution to their observed UV continuum remains uncertain \citep{2025ApJ...986..177B,2026A&A...713A.332B,2026A&A...714A.465S,2026MNRAS.546ag086J,2026ApJ..1004..185P}, preventing a robust calibration of the intrinsic AGN UV–broad H$\alpha$ relation for this population. 
Similarly, the narrow H$\alpha$ emission in high-redshift BLAGNs may include a substantial contribution from star formation in their host galaxies \citep[e.g.,][]{2024ApJ...963..129M,2025ApJ...986..177B}, making it difficult to isolate the NLR contribution.
We therefore adopt the local scaling relations while acknowledging the uncertainties associated with their extrapolation to faint AGNs at high redshift. 
We note that our upper limit of $L_{\rm H\alpha,broad}/L_{\rm H\alpha,narrow}<0.81$ does not exclude an LBD-like BLAGN, for which the broad H$\alpha$ component can be relatively weak. 
In contrast, our constraint therefore disfavors a typical LRD-like interpretation characterized by strong broad H$\alpha$ emission \citep[$L_{\rm H\alpha,broad}/L_{\rm H\alpha,narrow}\gtrsim1$,][]{2024ApJ...963..129M,2026MNRAS.551g1567D}.

\newpage 

\bibliographystyle{aasjournalv7}
\bibliography{main}

\begin{thebibliography}{}
\expandafter\ifx\csname natexlab\endcsname\relax\def\natexlab#1{#1}\fi
\providecommand{\url}[1]{\href{#1}{#1}}
\providecommand{\dodoi}[1]{doi:~\href{http://doi.org/#1}{\nolinkurl{#1}}}
\providecommand{\doeprint}[1]{\href{http://ascl.net/#1}{\nolinkurl{http://ascl.net/#1}}}
\providecommand{\doarXiv}[1]{\href{https://arxiv.org/abs/#1}{\nolinkurl{https://arxiv.org/abs/#1}}}

\bibitem[{R. {Ahumada} {et~al.}(2020){Ahumada}, {Allende Prieto}, {Almeida}, {Anders}, {Anderson}, {Andrews}, {Anguiano}, {Arcodia}, {Armengaud}, {Aubert}, {Avila}, {Avila-Reese}, {Badenes}, {Balland}, {Barger}, {Barrera-Ballesteros}, {Basu}, {Bautista}, {Beaton}, {Beers}, {Benavides}, {Bender}, {Bernardi}, {Bershady}, {Beutler}, {Bidin}, {Bird}, {Bizyaev}, {Blanc}, {Blanton}, {Boquien}, {Borissova}, {Bovy}, {Brandt}, {Brinkmann}, {Brownstein}, {Bundy}, {Bureau}, {Burgasser}, {Burtin}, {Cano-D{\'\i}az}, {Capasso}, {Cappellari}, {Carrera}, {Chabanier}, {Chaplin}, {Chapman}, {Cherinka}, {Chiappini}, {Doohyun Choi}, {Chojnowski}, {Chung}, {Clerc}, {Coffey}, {Comerford}, {Comparat}, {da Costa}, {Cousinou}, {Covey}, {Crane}, {Cunha}, {Ilha}, {Dai}, {Damsted}, {Darling}, {Davidson}, {Davies}, {Dawson}, {De}, {de la Macorra}, {De Lee}, {Queiroz}, {Deconto Machado}, {de la Torre}, {Dell'Agli}, {du Mas des Bourboux}, {Diamond-Stanic}, {Dillon}, {Donor}, {Drory}, {Duckworth}, {Dwelly}, {Ebelke}, {Eftekharzadeh}, {Davis
  Eigenbrot}, {Elsworth}, {Eracleous}, {Erfanianfar}, {Escoffier}, {Fan}, {Farr}, {Fern{\'a}ndez-Trincado}, {Feuillet}, {Finoguenov}, {Fofie}, {Fraser-McKelvie}, {Frinchaboy}, {Fromenteau}, {Fu}, {Galbany}, {Garcia}, {Garc{\'\i}a-Hern{\'a}ndez}, {Garma Oehmichen}, {Ge}, {Geimba Maia}, {Geisler}, {Gelfand}, {Goddy}, {Gonzalez-Perez}, {Grabowski}, {Green}, {Grier}, {Guo}, {Guy}, {Harding}, {Hasselquist}, {Hawken}, {Hayes}, {Hearty}, {Hekker}, {Hogg}, {Holtzman}, {Horta}, {Hou}, {Hsieh}, {Huber}, {Hunt}, {Ider Chitham}, {Imig}, {Jaber}, {Jimenez Angel}, {Johnson}, {Jones}, {J{\"o}nsson}, {Jullo}, {Kim}, {Kinemuchi}, {Kirkpatrick}, {Kite}, {Klaene}, {Kneib}, {Kollmeier}, {Kong}, {Kounkel}, {Krishnarao}, {Lacerna}, {Lan}, {Lane}, {Law}, {Le Goff}, {Leung}, {Lewis}, {Li}, {Lian}, {Lin}, {Long}, {Longa-Pe{\~n}a}, {Lundgren}, {Lyke}, {Mackereth}, {MacLeod}, {Majewski}, {Manchado}, {Maraston}, {Martini}, {Masseron}, {Masters}, {Mathur}, {McDermid}, {Merloni}, {Merrifield}, {M{\'e}sz{\'a}ros}, {Miglio}, {Minniti},
  {Minsley}, {Miyaji}, {Mohammad}, {Mosser}, {Mueller}, {Muna}, {Mu{\~n}oz-Guti{\'e}rrez}, {Myers}, {Nadathur}, {Nair}, {Nandra}, {Correa do Nascimento}, {Nevin}, {Newman}, {Nidever}, {Nitschelm}, {Noterdaeme}, {O'Connell}, {Olmstead}, {Oravetz}, {Oravetz}, {Osorio}, {Pace}, {Padilla}, {Palanque-Delabrouille}, \& {Palicio}}]{2020ApJS..249....3A}
{Ahumada}, R., {Allende Prieto}, C., {Almeida}, A., {et~al.} 2020, \bibinfo{title}{{The 16th Data Release of the Sloan Digital Sky Surveys: First Release from the APOGEE-2 Southern Survey and Full Release of eBOSS Spectra},} \apjs, 249, 3, \dodoi{10.3847/1538-4365/ab929e}

\bibitem[{J. {{\'A}lvarez-M{\'a}rquez} {et~al.}(2023){{\'A}lvarez-M{\'a}rquez}, {Crespo G{\'o}mez}, {Colina}, {Neeleman}, {Walter}, {Labiano}, {P{\'e}rez-Gonz{\'a}lez}, {Bik}, {Noorgaard-Nielsen}, {Ostlin}, {Wright}, {Alonso-Herrero}, {Azollini}, {Caputi}, {Eckart}, {Le F{\`e}vre}, {Garc{\'\i}a-Mar{\'\i}n}, {Greve}, {Hjorth}, {Ilbert}, {Kendrew}, {Pye}, {Tikkanen}, {Topinka}, {van der Werf}, {Ward}, {van Dishoeck}, {G{\"u}del}, {Henning}, {Lagage}, {Ray}, \& {Waelkens}}]{2023A&A...671A.105A}
{{\'A}lvarez-M{\'a}rquez}, J., {Crespo G{\'o}mez}, A., {Colina}, L., {et~al.} 2023, \bibinfo{title}{{MIRI/JWST observations reveal an extremely obscured starburst in the z = 6.9 system SPT0311-58},} \aap, 671, A105, \dodoi{10.1051/0004-6361/202245400}

\bibitem[{J. {{\'A}lvarez-M{\'a}rquez} {et~al.}(2024){{\'A}lvarez-M{\'a}rquez}, {Colina}, {Crespo G{\'o}mez}, {Rinaldi}, {Melinder}, {{\"O}stlin}, {Annunziatella}, {Labiano}, {Bik}, {Bosman}, {Greve}, {Wright}, {Alonso-Herrero}, {Boogaard}, {Azollini}, {Caputi}, {Costantin}, {Eckart}, {Garc{\'\i}a-Mar{\'\i}n}, {Gillman}, {Hjorth}, {Iani}, {Ilbert}, {Jermann}, {Langeroodi}, {Meyer}, {Pei{\ss}ker}, {P{\'e}rez-Gonz{\'a}lez}, {Pye}, {Tikkanen}, {Topinka}, {van der Werf}, {Walter}, {Henning}, \& {Ray}}]{2024A&A...686A..85A}
{{\'A}lvarez-M{\'a}rquez}, J., {Colina}, L., {Crespo G{\'o}mez}, A., {et~al.} 2024, \bibinfo{title}{{Spatially resolved H{\ensuremath{\alpha}} and ionizing photon production efficiency in the lensed galaxy MACS1149-JD1 at a redshift of 9.11},} \aap, 686, A85, \dodoi{10.1051/0004-6361/202347946}

\bibitem[{J. {{\'A}lvarez-M{\'a}rquez} {et~al.}(2025){{\'A}lvarez-M{\'a}rquez}, {Crespo G{\'o}mez}, {Colina}, {Langeroodi}, {Marques-Chaves}, {Prieto-Jim{\'e}nez}, {Bik}, {Alonso-Herrero}, {Boogaard}, {Costantin}, {Garc{\'\i}a-Mar{\'\i}n}, {Gillman}, {Hjorth}, {Iani}, {Jermann}, {Labiano}, {Melinder}, {Meyer}, {{\"O}stlin}, {P{\'e}rez-Gonz{\'a}lez}, {Rinaldi}, {Walter}, {van der Werf}, \& {Wright}}]{2025A&A...695A.250A}
{{\'A}lvarez-M{\'a}rquez}, J., {Crespo G{\'o}mez}, A., {Colina}, L., {et~al.} 2025, \bibinfo{title}{{Insight into the starburst nature of Galaxy GN-z11 with JWST MIRI spectroscopy},} \aap, 695, A250, \dodoi{10.1051/0004-6361/202451731}

\bibitem[{J. {{\'A}lvarez-M{\'a}rquez} {et~al.}(2026){{\'A}lvarez-M{\'a}rquez}, {Colina}, {Crespo-Gomez}, {Kendrew}, {Zavala}, {Marques-Chaves}, {Prieto-Jim{\'e}nez}, {Abdurro'uf}, {Blanco-Prieto}, {Boogaard}, \& et~al.}]{2026arXiv260202323A}
{{\'A}lvarez-M{\'a}rquez}, J., {Colina}, L., {Crespo-Gomez}, A., {et~al.} 2026, \bibinfo{title}{{PRISMS. UNCOVER-26185, a metal-poor SFG at z=10.05 with no evidence for a X-ray-luminous AGN},} arXiv e-prints, arXiv:2602.02323, \dodoi{10.48550/arXiv.2602.02323}

\bibitem[{R. {Antonucci}(1993){Antonucci}}]{1993ARA&A..31..473A}
{Antonucci}, R. 1993, \bibinfo{title}{{Unified models for active galactic nuclei and quasars.},} \araa, 31, 473, \dodoi{10.1146/annurev.aa.31.090193.002353}

\bibitem[{R.~R.~J. {Antonucci} \& J.~S. {Miller}(1985){Antonucci} \& {Miller}}]{1985ApJ...297..621A}
{Antonucci}, R.~R.~J., \& {Miller}, J.~S. 1985, \bibinfo{title}{{Spectropolarimetry and the nature of NGC 1068.},} \apj, 297, 621, \dodoi{10.1086/163559}

\bibitem[{I. {Argyriou} {et~al.}(2023){Argyriou}, {Glasse}, {Law}, {Labiano}, {{\'A}lvarez-M{\'a}rquez}, {Patapis}, {Kavanagh}, {Gasman}, {Mueller}, {Larson}, {Vandenbussche}, {Glauser}, {Royer}, {Dicken}, {Harkett}, {Sargent}, {Engesser}, {Jones}, {Kendrew}, {Noriega-Crespo}, {Brandl}, {Rieke}, {Wright}, {Lee}, \& {Wells}}]{2023A&A...675A.111A}
{Argyriou}, I., {Glasse}, A., {Law}, D.~R., {et~al.} 2023, \bibinfo{title}{{JWST MIRI flight performance: The Medium-Resolution Spectrometer},} \aap, 675, A111, \dodoi{10.1051/0004-6361/202346489}

\bibitem[{H. {Atek} {et~al.}(2023){Atek}, {Shuntov}, {Furtak}, {Richard}, {Kneib}, {Mahler}, {Zitrin}, {McCracken}, {Charlot}, {Chevallard}, \& {Chemerynska}}]{2023MNRAS.519.1201A}
{Atek}, H., {Shuntov}, M., {Furtak}, L.~J., {et~al.} 2023, \bibinfo{title}{{Revealing galaxy candidates out to z 16 with JWST observations of the lensing cluster SMACS0723},} \mnras, 519, 1201, \dodoi{10.1093/mnras/stac3144}

\bibitem[{J.~A. {Baldwin} {et~al.}(1981){Baldwin}, {Phillips}, \& {Terlevich}}]{1981PASP...93....5B}
{Baldwin}, J.~A., {Phillips}, M.~M., \& {Terlevich}, R. 1981, \bibinfo{title}{{Classification parameters for the emission-line spectra of extragalactic objects.},} \pasp, 93, 5, \dodoi{10.1086/130766}

\bibitem[{P. {Behroozi} {et~al.}(2020){Behroozi}, {Conroy}, {Wechsler}, {Hearin}, {Williams}, {Moster}, {Yung}, {Somerville}, {Gottl{\"o}ber}, {Yepes}, \& {Endsley}}]{2020MNRAS.499.5702B}
{Behroozi}, P., {Conroy}, C., {Wechsler}, R.~H., {et~al.} 2020, \bibinfo{title}{{The Universe at z > 10: predictions for JWST from the UNIVERSEMACHINE DR1},} \mnras, 499, 5702, \dodoi{10.1093/mnras/staa3164}

\bibitem[{P. {Bergamini} {et~al.}(2023){Bergamini}, {Acebron}, {Grillo}, {Rosati}, {Caminha}, {Mercurio}, {Vanzella}, {Mason}, {Treu}, {Angora}, {Brammer}, {Meneghetti}, {Nonino}, {Boyett}, {Brada{\v{c}}}, {Castellano}, {Fontana}, {Morishita}, {Paris}, {Prieto-Lyon}, {Roberts-Borsani}, {Roy}, {Santini}, {Vulcani}, {Wang}, \& {Yang}}]{2023ApJ...952...84B}
{Bergamini}, P., {Acebron}, A., {Grillo}, C., {et~al.} 2023, \bibinfo{title}{{The GLASS-JWST Early Release Science Program. III. Strong-lensing Model of Abell 2744 and Its Infalling Regions},} \apj, 952, 84, \dodoi{10.3847/1538-4357/acd643}

\bibitem[{R. {Bouwens} {et~al.}(2023){Bouwens}, {Illingworth}, {Oesch}, {Stefanon}, {Naidu}, {van Leeuwen}, \& {Magee}}]{2023MNRAS.523.1009B}
{Bouwens}, R., {Illingworth}, G., {Oesch}, P., {et~al.} 2023, \bibinfo{title}{{UV luminosity density results at z > 8 from the first JWST/NIRCam fields: limitations of early data sets and the need for spectroscopy},} \mnras, 523, 1009, \dodoi{10.1093/mnras/stad1014}

\bibitem[{R.~J. {Bouwens} {et~al.}(2007){Bouwens}, {Illingworth}, {Franx}, \& {Ford}}]{2007ApJ...670..928B}
{Bouwens}, R.~J., {Illingworth}, G.~D., {Franx}, M., \& {Ford}, H. 2007, \bibinfo{title}{{UV Luminosity Functions at z\raisebox{-0.5ex}\textasciitilde4, 5, and 6 from the Hubble Ultra Deep Field and Other Deep Hubble Space Telescope ACS Fields: Evolution and Star Formation History},} \apj, 670, 928, \dodoi{10.1086/521811}

\bibitem[{R.~J. {Bouwens} {et~al.}(2015){Bouwens}, {Illingworth}, {Oesch}, {Trenti}, {Labb{\'e}}, {Bradley}, {Carollo}, {van Dokkum}, {Gonzalez}, {Holwerda}, {Franx}, {Spitler}, {Smit}, \& {Magee}}]{2015ApJ...803...34B}
{Bouwens}, R.~J., {Illingworth}, G.~D., {Oesch}, P.~A., {et~al.} 2015, \bibinfo{title}{{UV Luminosity Functions at Redshifts z {\ensuremath{\sim}} 4 to z {\ensuremath{\sim}} 10: 10,000 Galaxies from HST Legacy Fields},} \apj, 803, 34, \dodoi{10.1088/0004-637X/803/1/34}

\bibitem[{M. {Brazzini} {et~al.}(2026){Brazzini}, {D'Eugenio}, {Maiolino}, {Lyu}, {DeCoursey}, {{\"U}bler}, {Ji}, {Juod{\v{z}}balis}, {Scholtz}, {Jones}, {Hainline}, {Dalla Bont{\`a}}, {P{\'e}rez-Gonz{\'a}lez}, {Geris}, {Harshan}, {Feruglio}, {Bischetti}, {Mazzolari}, {Rieke}, {Alberts}, {Trefoloni}, {Carniani}, {Parlanti}, {Marconi}, {Risaliti}, {Ramos Almeida}, {Rinaldi}, {Perna}, {Zamora}, {Lamperti}, {Venturi}, {Cresci}, {Bertola}, {Bunker}, \& {Ivey}}]{2026A&A...713A.332B}
{Brazzini}, M., {D'Eugenio}, F., {Maiolino}, R., {et~al.} 2026, \bibinfo{title}{{The little blue and red dot Rosetta stones: Non-Gaussian broad lines, hot dust, and X-ray weakness},} \aap, 713, A332, \dodoi{10.1051/0004-6361/202659249}

\bibitem[{M. {Brooks} {et~al.}(2025){Brooks}, {Simons}, {Trump}, {Taylor}, {Bagley}, {Backhaus}, {Davis}, {Buat}, {Cleri}, {de la Vega}, \& et~al.}]{2025ApJ...986..177B}
{Brooks}, M., {Simons}, R.~C., {Trump}, J.~R., {et~al.} 2025, \bibinfo{title}{{Here There Be (Dusty) Monsters: High-redshift Active Galactic Nuclei Are Dustier than Their Hosts},} \apj, 986, 177, \dodoi{10.3847/1538-4357/addac4}

\bibitem[{D. {Burgarella} {et~al.}(2026){Burgarella}, {Buat}, {Inoue}, {Takeuchi}, {Aurin}, {Bouret}, {Dayal}, {Dewachter}, {Dickinson}, {Kobayashi}, {Nikopoulos}, \& {Somerville}}]{2026arXiv260509829B}
{Burgarella}, D., {Buat}, V., {Inoue}, A.~K., {et~al.} 2026, \bibinfo{title}{{Stardust Galaxies at z>9: A Dust-Origin Transition Behind the Excess of UV-Bright Galaxies},} arXiv e-prints, arXiv:2605.09829, \dodoi{10.48550/arXiv.2605.09829}

\bibitem[{H. {Bushouse} {et~al.}(2025){Bushouse}, {Eisenhamer}, {Dencheva}, {Davies}, {Greenfield}, {Morrison}, {Hodge}, {Simon}, {Grumm}, {Droettboom}, {Slavich}, {Sosey}, {Pauly}, {Miller}, {Jedrzejewski}, {Hack}, {Davis}, {Crawford}, {Law}, {Gordon}, {Regan}, {Cara}, {MacDonald}, {Bradley}, {Shanahan}, {Jamieson}, {Teodoro}, {Williams}, {Pena-Guerrero}, {Graham}, {Molter}, {Brandt}, {Hayes}, {Cooper}, {Clarke}, \& {Filippazzo}}]{2025zndo..17515973B}
{Bushouse}, H., {Eisenhamer}, J., {Dencheva}, N., {et~al.} 2025, {JWST Calibration Pipeline}, 1.20.2 Zenodo, \dodoi{10.5281/zenodo.17515973}

\bibitem[{A. {Calabr{\`o}} {et~al.}(2023){Calabr{\`o}}, {Pentericci}, {Feltre}, {Arrabal Haro}, {Radovich}, {Seill{\'e}}, {Oliva}, {Daddi}, {Amor{\'\i}n}, {Bagley}, {Bisigello}, {Buat}, {Castellano}, {Cleri}, {Dickinson}, {Fern{\'a}ndez}, {Finkelstein}, {Giavalisco}, {Grazian}, {Hathi}, {Hirschmann}, {Juneau}, {Kartaltepe}, {Koekemoer}, {Lucas}, {Papovich}, {P{\'e}rez-Gonz{\'a}lez}, {Pirzkal}, {Santini}, {Trump}, {de la Vega}, {Wilkins}, {Yung}, {Cassata}, {Gobat}, {Mascia}, {Napolitano}, \& {Vulcani}}]{2023A&A...679A..80C}
{Calabr{\`o}}, A., {Pentericci}, L., {Feltre}, A., {et~al.} 2023, \bibinfo{title}{{Near-infrared emission line diagnostics for AGN from the local Universe to z {\ensuremath{\sim}} 3},} \aap, 679, A80, \dodoi{10.1051/0004-6361/202347190}

\bibitem[{A. {Calabr{\`o}} {et~al.}(2024){Calabr{\`o}}, {Castellano}, {Zavala}, {Pentericci}, {Arrabal Haro}, {Bakx}, {Burgarella}, {Casey}, {Dickinson}, {Finkelstein}, {Fontana}, {Llerena}, {Mascia}, {Merlin}, {Mitsuhashi}, {Napolitano}, {Paris}, {P{\'e}rez-Gonz{\'a}lez}, {Roberts-Borsani}, {Santini}, {Treu}, \& {Vanzella}}]{2024ApJ...975..245C}
{Calabr{\`o}}, A., {Castellano}, M., {Zavala}, J.~A., {et~al.} 2024, \bibinfo{title}{{Evidence of Extreme Ionization Conditions and Low Metallicity in GHZ2/GLASS-Z12 from a Combined Analysis of NIRSpec and MIRI Observations},} \apj, 975, 245, \dodoi{10.3847/1538-4357/ad7602}

\bibitem[{D. {Calzetti} {et~al.}(2000){Calzetti}, {Armus}, {Bohlin}, {Kinney}, {Koornneef}, \& {Storchi-Bergmann}}]{2000ApJ...533..682C}
{Calzetti}, D., {Armus}, L., {Bohlin}, R.~C., {et~al.} 2000, \bibinfo{title}{{The Dust Content and Opacity of Actively Star-forming Galaxies},} \apj, 533, 682, \dodoi{10.1086/308692}

\bibitem[{A.~J. {Cameron} {et~al.}(2023){Cameron}, {Katz}, {Rey}, \& {Saxena}}]{2023MNRAS.523.3516C}
{Cameron}, A.~J., {Katz}, H., {Rey}, M.~P., \& {Saxena}, A. 2023, \bibinfo{title}{{Nitrogen enhancements 440 Myr after the big bang: supersolar N/O, a tidal disruption event, or a dense stellar cluster in GN-z11?},} \mnras, 523, 3516, \dodoi{10.1093/mnras/stad1579}

\bibitem[{J.~A. {Cardelli} {et~al.}(1989){Cardelli}, {Clayton}, \& {Mathis}}]{1989ApJ...345..245C}
{Cardelli}, J.~A., {Clayton}, G.~C., \& {Mathis}, J.~S. 1989, \bibinfo{title}{{The Relationship between Infrared, Optical, and Ultraviolet Extinction},} \apj, 345, 245, \dodoi{10.1086/167900}

\bibitem[{S. {Carniani} {et~al.}(2024){Carniani}, {Hainline}, {D'Eugenio}, {Eisenstein}, {Jakobsen}, {Witstok}, {Johnson}, {Chevallard}, {Maiolino}, {Helton}, {Willott}, {Robertson}, {Alberts}, {Arribas}, {Baker}, {Bhatawdekar}, {Boyett}, {Bunker}, {Cameron}, {Cargile}, {Charlot}, {Curti}, {Curtis-Lake}, {Egami}, {Giardino}, {Isaak}, {Ji}, {Jones}, {Kumari}, {Maseda}, {Parlanti}, {P{\'e}rez-Gonz{\'a}lez}, {Rawle}, {Rieke}, {Rieke}, {Del Pino}, {Saxena}, {Scholtz}, {Smit}, {Sun}, {Tacchella}, {{\"U}bler}, {Venturi}, {Williams}, \& {Willmer}}]{2024Natur.633..318C}
{Carniani}, S., {Hainline}, K., {D'Eugenio}, F., {et~al.} 2024, \bibinfo{title}{{Spectroscopic confirmation of two luminous galaxies at a redshift of 14},} \nat, 633, 318, \dodoi{10.1038/s41586-024-07860-9}

\bibitem[{C.~M. {Casey} {et~al.}(2024){Casey}, {Akins}, {Shuntov}, {Ilbert}, {Paquereau}, {Franco}, {Hayward}, {Finkelstein}, {Boylan-Kolchin}, {Robertson}, {Allen}, {Brinch}, {Cooper}, {Ding}, {Drakos}, {Faisst}, {Fujimoto}, {Gillman}, {Harish}, {Hirschmann}, {Jin}, {Kartaltepe}, {Koekemoer}, {Kokorev}, {Liu}, {Long}, {Magdis}, {Maraston}, {Martin}, {McCracken}, {McKinney}, {Mobasher}, {Rhodes}, {Rich}, {Sanders}, {Silverman}, {Toft}, {Vijayan}, {Weaver}, {Wilkins}, {Yang}, \& {Zavala}}]{2024ApJ...965...98C}
{Casey}, C.~M., {Akins}, H.~B., {Shuntov}, M., {et~al.} 2024, \bibinfo{title}{{COSMOS-Web: Intrinsically Luminous z {\ensuremath{\gtrsim}} 10 Galaxy Candidates Test Early Stellar Mass Assembly},} \apj, 965, 98, \dodoi{10.3847/1538-4357/ad2075}

\bibitem[{M. {Castellano} {et~al.}(2022){Castellano}, {Fontana}, {Treu}, {Santini}, {Merlin}, {Leethochawalit}, {Trenti}, {Vanzella}, {Mestric}, {Bonchi}, {Belfiori}, {Nonino}, {Paris}, {Polenta}, {Roberts-Borsani}, {Boyett}, {Brada{\v{c}}}, {Calabr{\`o}}, {Glazebrook}, {Grillo}, {Mascia}, {Mason}, {Mercurio}, {Morishita}, {Nanayakkara}, {Pentericci}, {Rosati}, {Vulcani}, {Wang}, \& {Yang}}]{2022ApJ...938L..15C}
{Castellano}, M., {Fontana}, A., {Treu}, T., {et~al.} 2022, \bibinfo{title}{{Early Results from GLASS-JWST. III. Galaxy Candidates at z 9-15},} \apjl, 938, L15, \dodoi{10.3847/2041-8213/ac94d0}

\bibitem[{M. {Castellano} {et~al.}(2024){Castellano}, {Napolitano}, {Fontana}, {Roberts-Borsani}, {Treu}, {Vanzella}, {Zavala}, {Arrabal Haro}, {Calabr{\`o}}, {Llerena}, {Mascia}, {Merlin}, {Paris}, {Pentericci}, {Santini}, {Bakx}, {Bergamini}, {Cupani}, {Dickinson}, {Filippenko}, {Glazebrook}, {Grillo}, {Kelly}, {Malkan}, {Mason}, {Morishita}, {Nanayakkara}, {Rosati}, {Sani}, {Wang}, \& {Yoon}}]{2024ApJ...972..143C}
{Castellano}, M., {Napolitano}, L., {Fontana}, A., {et~al.} 2024, \bibinfo{title}{{JWST NIRSpec Spectroscopy of the Remarkable Bright Galaxy GHZ2/GLASS-z12 at Redshift 12.34},} \apj, 972, 143, \dodoi{10.3847/1538-4357/ad5f88}

\bibitem[{M. {Castellano} {et~al.}(2026){Castellano}, {Napolitano}, {Moreschini}, {Calabr{\`o}}, {Christensen}, {Llerena}, {Bakx}, {Belfiore}, {Bevacqua}, {Dickinson}, {Fontana}, {Gandolfi}, {Gasparetto}, {Marconi}, {Mascia}, {Merlin}, {Morishita}, {Nanayakkara}, {Paris}, {Pentericci}, {P{\'e}rez-D{\'\i}az}, {Roberts-Borsani}, {Ruiz}, {Santini}, {Treu}, {Vanzella}, {Vulcani}, {Wang}, {Yoon}, \& {Zavala}}]{2026OJAp....960281C}
{Castellano}, M., {Napolitano}, L., {Moreschini}, B., {et~al.} 2026, \bibinfo{title}{{Investigating ionising sources and the complex interstellar medium of GHZ2 at z = 12.3},} The Open Journal of Astrophysics, 9, 60281, \dodoi{10.33232/001c.160281}

\bibitem[{C. {Charbonnel} {et~al.}(2023){Charbonnel}, {Schaerer}, {Prantzos}, {Ram{\'\i}rez-Galeano}, {Fragos}, {Kuruvanthodi}, {Marques-Chaves}, \& {Gieles}}]{2023A&A...673L...7C}
{Charbonnel}, C., {Schaerer}, D., {Prantzos}, N., {et~al.} 2023, \bibinfo{title}{{N-enhancement in GN-z11: First evidence for supermassive stars nucleosynthesis in proto-globular clusters-like conditions at high redshift?},} \aap, 673, L7, \dodoi{10.1051/0004-6361/202346410}

\bibitem[{O.~A. {Chavez Ortiz} {et~al.}(2025){Chavez Ortiz}, {Finkelstein}, {Plat}, {Silcock}, {Lake}, {Gupta}, {Napolitano}, {Castellano}, {Bromm}, {Mitsuhashi}, {Charlot}, {Fontana}, {Zavala}, {Chevallard}, {Burgarella}, {Hirschmann}, {Bakx}, {Vidal-Garcia}, {Calabr{\`o}}, \& {Feltre}}]{2025arXiv251103035C}
{Chavez Ortiz}, O.~A., {Finkelstein}, S.~L., {Plat}, A., {et~al.} 2025, \bibinfo{title}{{Significant Evidence of an AGN Contribution in GHZ2 at z = 12.34},} arXiv e-prints, arXiv:2511.03035, \dodoi{10.48550/arXiv.2511.03035}

\bibitem[{Z. {Chen} {et~al.}(2026){Chen}, {Stark}, {Mason}, {Senchyna}, {Tang}, {Keerthi Vasan G.}, {Whitler}, {Plat}, \& {Gelli}}]{2026arXiv260812699C}
{Chen}, Z., {Stark}, D.~P., {Mason}, C.~A., {et~al.} 2026, \bibinfo{title}{{SPURS: Massive Stars, Dense Gas, and Ly$α$ Escape in GN-z11 at $z = 10.6$},} arXiv e-prints, arXiv:2608.12699, \dodoi{10.48550/arXiv.2608.12699}

\bibitem[{A. {Crespo G{\'o}mez} {et~al.}(2025){Crespo G{\'o}mez}, {Tamura}, {Colina}, {{\'A}lvarez-M{\'a}rquez}, {Hashimoto}, {Marques-Chaves}, {Nakazato}, {Blanco-Prieto}, {Sunaga}, {Costantin}, {Inoue}, {Hamada}, {Arribas}, {Ceverino}, {Hagimoto}, {Mawatari}, {Osone}, {Sugahara}, {Harikane}, {Lee}, {Taniguchi}, \& {Umehata}}]{2025arXiv251114658C}
{Crespo G{\'o}mez}, A., {Tamura}, Y., {Colina}, L., {et~al.} 2025, \bibinfo{title}{{RIOJA. Dusty outflows and density-complex ISM in the N-enhanced lensed galaxy RXCJ2248-ID at z=6.1},} arXiv e-prints, arXiv:2511.14658, \dodoi{10.48550/arXiv.2511.14658}

\bibitem[{A. {Crespo G{\'o}mez} {et~al.}(2026){Crespo G{\'o}mez}, {Colina}, {P{\'e}rez-Gonz{\'a}lez}, {{\'A}lvarez-M{\'a}rquez}, {Garc{\'\i}a-Mar{\'\i}n}, {Alonso-Herrero}, {Annunziatella}, {Bik}, {Bosman}, {Bunker}, {Labiano}, {Langeroodi}, {Rinaldi}, {{\"O}stlin}, {Boogaard}, {Gillman}, {Barro}, {Finkelstein}, \& {Leung}}]{2026A&A...706A..46C}
{Crespo G{\'o}mez}, A., {Colina}, L., {P{\'e}rez-Gonz{\'a}lez}, P.~G., {et~al.} 2026, \bibinfo{title}{{MIRI spectrophotometry of GN-z11: Detection and nature of an optical red continuum component},} \aap, 706, A46, \dodoi{10.1051/0004-6361/202556814}

\bibitem[{P. {Dayal} {et~al.}(2014){Dayal}, {Ferrara}, {Dunlop}, \& {Pacucci}}]{2014MNRAS.445.2545D}
{Dayal}, P., {Ferrara}, A., {Dunlop}, J.~S., \& {Pacucci}, F. 2014, \bibinfo{title}{{Essential physics of early galaxy formation},} \mnras, 445, 2545, \dodoi{10.1093/mnras/stu1848}

\bibitem[{A. {de Graaff} {et~al.}(2026){de Graaff}, {Hviding}, {Naidu}, {Greene}, {Miller}, {Leja}, {Matthee}, {Brammer}, {Katz}, {Bezanson}, {Boogaard}, {Bose}, {Chisholm}, {Cleri}, {Dayal}, {Feldmann}, {Fudamoto}, {Fujimoto}, {Furtak}, {Glazebrook}, {Gottumukkala}, {Heintz}, {Kokorev}, {Labbe}, {Maseda}, {McConachie}, {Nanayakkara}, {Nelson}, {Nowaczyk}, {Oesch}, {Rix}, {Setton}, {Torralba}, {Walter}, {Wang}, {Weibel}, \& {van der Wel}}]{2026MNRAS.551g1567D}
{de Graaff}, A., {Hviding}, R.~E., {Naidu}, R.~P., {et~al.} 2026, \bibinfo{title}{{Little red dots host black hole stars: a unified family of gas-reddened AGN revealed by JWST/NIRSpec spectroscopy},} \mnras, 551, stag1567, \dodoi{10.1093/mnras/stag1567}

\bibitem[{A. {Dekel} {et~al.}(2023){Dekel}, {Sarkar}, {Birnboim}, {Mandelker}, \& {Li}}]{2023MNRAS.523.3201D}
{Dekel}, A., {Sarkar}, K.~C., {Birnboim}, Y., {Mandelker}, N., \& {Li}, Z. 2023, \bibinfo{title}{{Efficient formation of massive galaxies at cosmic dawn by feedback-free starbursts},} \mnras, 523, 3201, \dodoi{10.1093/mnras/stad1557}

\bibitem[{C.~T. {Donnan} {et~al.}(2023){Donnan}, {McLeod}, {Dunlop}, {McLure}, {Carnall}, {Begley}, {Cullen}, {Hamadouche}, {Bowler}, {Magee}, {McCracken}, {Milvang-Jensen}, {Moneti}, \& {Targett}}]{2023MNRAS.518.6011D}
{Donnan}, C.~T., {McLeod}, D.~J., {Dunlop}, J.~S., {et~al.} 2023, \bibinfo{title}{{The evolution of the galaxy UV luminosity function at redshifts z ^^e2^^89^^83 8 - 15 from deep JWST and ground-based near-infrared imaging},} \mnras, 518, 6011, \dodoi{10.1093/mnras/stac3472}

\bibitem[{C.~T. {Donnan} {et~al.}(2026){Donnan}, {McLeod}, {McLure}, {Dunlop}, {Cullen}, {Dickinson}, {Arrabal Haro}, {Taylor}, {Bondestam}, {Liu}, {Arellano-C{\'o}rdova}, {Barrufet}, {Begley}, {Carnall}, {Golawska}, {Leung}, {Scholte}, \& {Stanton}}]{2026ApJ..1002..134D}
{Donnan}, C.~T., {McLeod}, D.~J., {McLure}, R.~J., {et~al.} 2026, \bibinfo{title}{{Spectroscopic Confirmation of a Large and Luminous Galaxy with Weak Emission Lines at z = 13.53},} \apj, 1002, 134, \dodoi{10.3847/1538-4357/ae5c05}

\bibitem[{S. {Ebihara} {et~al.}(2026){Ebihara}, {Fujii}, {Saitoh}, {Hirai}, {Umeda}, {Isobe}, \& {Nagele}}]{2026A&A...710A.239E}
{Ebihara}, S., {Fujii}, M., {Saitoh}, T., {et~al.} 2026, \bibinfo{title}{{Nitrogen enhancement of GN-z11 by metal pollution from supermassive stars},} \aap, 710, A239, \dodoi{10.1051/0004-6361/202558704}

\bibitem[{A.~C. {Fabian} {et~al.}(2026){Fabian}, {Jiang}, {Baker}, {Maiolino}, {Ji}, {Juod{\v{z}}balis}, \& {Scholtz}}]{2026MNRAS.547ag379F}
{Fabian}, A.~C., {Jiang}, J., {Baker}, W.~M., {et~al.} 2026, \bibinfo{title}{{The possible accretion discs of GN-z11 at redshift z = 10.6, MoM-z14 at z = 14.44, and other high-redshift objects},} \mnras, 547, stag379, \dodoi{10.1093/mnras/stag379}

\bibitem[{A. {Ferrara} {et~al.}(2025){Ferrara}, {Carniani}, {di Mascia}, {Bouwens}, {Oesch}, \& {Schouws}}]{2025A&A...694A.215F}
{Ferrara}, A., {Carniani}, S., {di Mascia}, F., {et~al.} 2025, \bibinfo{title}{{ALMA observations of super-early galaxies: Attenuation-free model predictions},} \aap, 694, A215, \dodoi{10.1051/0004-6361/202452368}

\bibitem[{A. {Ferrara} {et~al.}(2023){Ferrara}, {Pallottini}, \& {Dayal}}]{2023MNRAS.522.3986F}
{Ferrara}, A., {Pallottini}, A., \& {Dayal}, P. 2023, \bibinfo{title}{{On the stunning abundance of super-early, luminous galaxies revealed by JWST},} \mnras, 522, 3986, \dodoi{10.1093/mnras/stad1095}

\bibitem[{S.~L. {Finkelstein} {et~al.}(2015){Finkelstein}, {Ryan}, {Papovich}, {Dickinson}, {Song}, {Somerville}, {Ferguson}, {Salmon}, {Giavalisco}, {Koekemoer}, {Ashby}, {Behroozi}, {Castellano}, {Dunlop}, {Faber}, {Fazio}, {Fontana}, {Grogin}, {Hathi}, {Jaacks}, {Kocevski}, {Livermore}, {McLure}, {Merlin}, {Mobasher}, {Newman}, {Rafelski}, {Tilvi}, \& {Willner}}]{2015ApJ...810...71F}
{Finkelstein}, S.~L., {Ryan}, Jr., R.~E., {Papovich}, C., {et~al.} 2015, \bibinfo{title}{{The Evolution of the Galaxy Rest-frame Ultraviolet Luminosity Function over the First Two Billion Years},} \apj, 810, 71, \dodoi{10.1088/0004-637X/810/1/71}

\bibitem[{S.~L. {Finkelstein} {et~al.}(2022){Finkelstein}, {Bagley}, {Arrabal Haro}, {Dickinson}, {Ferguson}, {Kartaltepe}, {Papovich}, {Burgarella}, {Kocevski}, {Huertas-Company}, {Iyer}, {Koekemoer}, {Larson}, {P{\'e}rez-Gonz{\'a}lez}, {Rose}, {Tacchella}, {Wilkins}, {Chworowsky}, {Medrano}, {Morales}, {Somerville}, {Yung}, {Fontana}, {Giavalisco}, {Grazian}, {Grogin}, {Kewley}, {Kirkpatrick}, {Kurczynski}, {Lotz}, {Pentericci}, {Pirzkal}, {Ravindranath}, {Ryan}, {Trump}, {Yang}, {Almaini}, {Amor{\'\i}n}, {Annunziatella}, {Backhaus}, {Barro}, {Behroozi}, {Bell}, {Bhatawdekar}, {Bisigello}, {Bromm}, {Buat}, {Buitrago}, {Calabr{\`o}}, {Casey}, {Castellano}, {Ch{\'a}vez Ortiz}, {Ciesla}, {Cleri}, {Cohen}, {Cole}, {Cooke}, {Cooper}, {Cooray}, {Costantin}, {Cox}, {Croton}, {Daddi}, {Dav{\'e}}, {de La Vega}, {Dekel}, {Elbaz}, {Estrada-Carpenter}, {Faber}, {Fern{\'a}ndez}, {Finkelstein}, {Freundlich}, {Fujimoto}, {Garc{\'\i}a-Argum{\'a}nez}, {Gardner}, {Gawiser}, {G{\'o}mez-Guijarro}, {Guo}, {Hamblin}, {Hamilton},
  {Hathi}, {Holwerda}, {Hirschmann}, {Hutchison}, {Jaskot}, {Jha}, {Jogee}, {Juneau}, {Jung}, {Kassin}, {Le Bail}, {Leung}, {Lucas}, {Magnelli}, {Mantha}, {Matharu}, {McGrath}, {McIntosh}, {Merlin}, {Mobasher}, {Newman}, {Nicholls}, {Pandya}, {Rafelski}, {Ronayne}, {Santini}, {Seill{\'e}}, {Shah}, {Shen}, {Simons}, {Snyder}, {Stanway}, {Straughn}, {Teplitz}, {Vanderhoof}, {Vega-Ferrero}, {Wang}, {Weiner}, {Willmer}, {Wuyts}, {Zavala}, \& {Ceers Team}}]{2022ApJ...940L..55F}
{Finkelstein}, S.~L., {Bagley}, M.~B., {Arrabal Haro}, P., {et~al.} 2022, \bibinfo{title}{{A Long Time Ago in a Galaxy Far, Far Away: A Candidate z {\ensuremath{\sim}} 12 Galaxy in Early JWST CEERS Imaging},} \apjl, 940, L55, \dodoi{10.3847/2041-8213/ac966e}

\bibitem[{M. {Franco} {et~al.}(2024){Franco}, {Akins}, {Casey}, {Finkelstein}, {Shuntov}, {Chworowsky}, {Faisst}, {Fujimoto}, {Ilbert}, {Koekemoer}, {Liu}, {Lovell}, {Maraston}, {McCracken}, {McKinney}, {Robertson}, {Bagley}, {Champagne}, {Cooper}, {Ding}, {Drakos}, {Enia}, {Gillman}, {Gozaliasl}, {Harish}, {Hayward}, {Hirschmann}, {Jin}, {Kartaltepe}, {Kokorev}, {Laigle}, {Long}, {Magdis}, {Mahler}, {Martin}, {Massey}, {Mobasher}, {Paquereau}, {Renzini}, {Rhodes}, {Rich}, {Sheth}, {Silverman}, {Sparre}, {Talia}, {Trakhtenbrot}, {Valentino}, {Vijayan}, {Wilkins}, {Yang}, \& {Zavala}}]{2024ApJ...973...23F}
{Franco}, M., {Akins}, H.~B., {Casey}, C.~M., {et~al.} 2024, \bibinfo{title}{{Unveiling the Distant Universe: Characterizing z {\ensuremath{\geq}} 9 Galaxies in the First Epoch of COSMOS-Web},} \apj, 973, 23, \dodoi{10.3847/1538-4357/ad5e6a}

\bibitem[{M.~S. {Fujii} \& S. {Portegies Zwart}(2013){Fujii} \& {Portegies Zwart}}]{2013MNRAS.430.1018F}
{Fujii}, M.~S., \& {Portegies Zwart}, S. 2013, \bibinfo{title}{{The growth of massive stars via stellar collisions in ensemble star clusters},} \mnras, 430, 1018, \dodoi{10.1093/mnras/sts673}

\bibitem[{S. {Fujimoto} {et~al.}(2024){Fujimoto}, {Wang}, {Weaver}, {Kokorev}, {Atek}, {Bezanson}, {Labbe}, {Brammer}, {Greene}, {Chemerynska}, {Dayal}, {de Graaff}, {Furtak}, {Oesch}, {Setton}, {Price}, {Miller}, {Williams}, {Whitaker}, {Zitrin}, {Cutler}, {Leja}, {Pan}, {Coe}, {van Dokkum}, {Feldmann}, {Fudamoto}, {Goulding}, {Khullar}, {Marchesini}, {Maseda}, {Nanayakkara}, {Nelson}, {Smit}, {Stefanon}, \& {Weibel}}]{2024ApJ...977..250F}
{Fujimoto}, S., {Wang}, B., {Weaver}, J.~R., {et~al.} 2024, \bibinfo{title}{{UNCOVER: A NIRSpec Census of Lensed Galaxies at z = 8.50{\textendash}13.08 Probing a High-AGN Fraction and Ionized Bubbles in the Shadow},} \apj, 977, 250, \dodoi{10.3847/1538-4357/ad9027}

\bibitem[{ {Gaia Collaboration} {et~al.}(2023){Gaia Collaboration}, {Vallenari}, {Brown}, {Prusti}, {de Bruijne}, {Arenou}, {Babusiaux}, {Biermann}, {Creevey}, {Ducourant}, {Evans}, {Eyer}, {Guerra}, {Hutton}, {Jordi}, {Klioner}, {Lammers}, {Lindegren}, {Luri}, {Mignard}, {Panem}, {Pourbaix}, {Randich}, {Sartoretti}, {Soubiran}, {Tanga}, {Walton}, {Bailer-Jones}, {Bastian}, {Drimmel}, {Jansen}, {Katz}, {Lattanzi}, {van Leeuwen}, {Bakker}, {Cacciari}, {Casta{\~n}eda}, {De Angeli}, {Fabricius}, {Fouesneau}, {Fr{\'e}mat}, {Galluccio}, {Guerrier}, {Heiter}, {Masana}, {Messineo}, {Mowlavi}, {Nicolas}, {Nienartowicz}, {Pailler}, {Panuzzo}, {Riclet}, {Roux}, {Seabroke}, {Sordo}, {Th{\'e}venin}, {Gracia-Abril}, {Portell}, {Teyssier}, {Altmann}, {Andrae}, {Audard}, {Bellas-Velidis}, {Benson}, {Berthier}, {Blomme}, {Burgess}, {Busonero}, {Busso}, {C{\'a}novas}, {Carry}, {Cellino}, {Cheek}, {Clementini}, {Damerdji}, {Davidson}, {de Teodoro}, {Nu{\~n}ez Campos}, {Delchambre}, {Dell'Oro}, {Esquej},
  {Fern{\'a}ndez-Hern{\'a}ndez}, {Fraile}, {Garabato}, {Garc{\'\i}a-Lario}, {Gosset}, {Haigron}, {Halbwachs}, {Hambly}, {Harrison}, {Hern{\'a}ndez}, {Hestroffer}, {Hodgkin}, {Holl}, {Jan{\ss}en}, {Jevardat de Fombelle}, {Jordan}, {Krone-Martins}, {Lanzafame}, {L{\"o}ffler}, {Marchal}, {Marrese}, {Moitinho}, {Muinonen}, {Osborne}, {Pancino}, {Pauwels}, {Recio-Blanco}, {Reyl{\'e}}, {Riello}, {Rimoldini}, {Roegiers}, {Rybizki}, {Sarro}, {Siopis}, {Smith}, {Sozzetti}, {Utrilla}, {van Leeuwen}, {Abbas}, {{\'A}brah{\'a}m}, {Abreu Aramburu}, {Aerts}, {Aguado}, {Ajaj}, {Aldea-Montero}, {Altavilla}, {{\'A}lvarez}, {Alves}, {Anders}, {Anderson}, {Anglada Varela}, {Antoja}, {Baines}, {Baker}, {Balaguer-N{\'u}{\~n}ez}, {Balbinot}, {Balog}, {Barache}, {Barbato}, {Barros}, {Barstow}, {Bartolom{\'e}}, {Bassilana}, {Bauchet}, {Becciani}, {Bellazzini}, {Berihuete}, {Bernet}, {Bertone}, {Bianchi}, {Binnenfeld}, {Blanco-Cuaresma}, {Blazere}, {Boch}, {Bombrun}, {Bossini}, {Bouquillon}, {Bragaglia}, {Bramante}, {Breedt},
  {Bressan}, {Brouillet}, {Brugaletta}, {Bucciarelli}, {Burlacu}, {Butkevich}, {Buzzi}, {Caffau}, {Cancelliere}, {Cantat-Gaudin}, {Carballo}, {Carlucci}, {Carnerero}, {Carrasco}, {Casamiquela}, {Castellani}, {Castro-Ginard}, {Chaoul}, {Charlot}, {Chemin}, {Chiaramida}, {Chiavassa}, {Chornay}, {Comoretto}, {Contursi}, {Cooper}, {Cornez}, {Cowell}, {Crifo}, {Cropper}, {Crosta}, {Crowley}, {Dafonte}, {Dapergolas}, {David}, {David}, {de Laverny}, {De Luise}, \& {De March}}]{2023A&A...674A...1G}
{Gaia Collaboration}, {Vallenari}, A., {Brown}, A.~G.~A., {et~al.} 2023, \bibinfo{title}{{Gaia Data Release 3. Summary of the content and survey properties},} \aap, 674, A1, \dodoi{10.1051/0004-6361/202243940}

\bibitem[{J.~P. {Gardner} {et~al.}(2006){Gardner}, {Mather}, {Clampin}, {Doyon}, {Greenhouse}, {Hammel}, {Hutchings}, {Jakobsen}, {Lilly}, {Long}, {Lunine}, {McCaughrean}, {Mountain}, {Nella}, {Rieke}, {Rieke}, {Rix}, {Smith}, {Sonneborn}, {Stiavelli}, {Stockman}, {Windhorst}, \& {Wright}}]{2006SSRv..123..485G}
{Gardner}, J.~P., {Mather}, J.~C., {Clampin}, M., {et~al.} 2006, \bibinfo{title}{{The James Webb Space Telescope},} \ssr, 123, 485, \dodoi{10.1007/s11214-006-8315-7}

\bibitem[{J.~P. {Gardner} {et~al.}(2023){Gardner}, {Mather}, {Abbott}, {Abell}, {Abernathy}, {Abney}, {Abraham}, {Abraham}, {Abul-Huda}, {Acton}, {Adams}, {Adams}, {Adler}, {Adriaensen}, {Aguilar}, {Ahmed}, {Ahmed}, {Ahmed}, {Albat}, {Albert}, {Alberts}, {Aldridge}, {Allen}, {Allen}, {Altenburg}, {Altunc}, {Alvarez}, {{\'A}lvarez-M{\'a}rquez}, {Alves de Oliveira}, {Ambrose}, {Anandakrishnan}, {Andersen}, {Anderson}, {Anderson}, {Anderson}, {Anderson}, {Aprea}, {Archer}, {Arenberg}, {Argyriou}, {Arribas}, {Artigau}, {Arvai}, {Atcheson}, {Atkinson}, {Averbukh}, {Aymergen}, {Bacinski}, {Baggett}, {Bagnasco}, {Baker}, {Balzano}, {Banks}, {Baran}, {Barker}, {Barrett}, {Barringer}, {Barto}, {Bast}, {Baudoz}, {Baum}, {Beatty}, {Beaulieu}, {Bechtold}, {Beck}, {Beddard}, {Beichman}, {Bellagama}, {Bely}, {Berger}, {Bergeron}, {Bernier}, {Bertch}, {Beskow}, {Betz}, {Biagetti}, {Birkmann}, {Bjorklund}, {Blackwood}, {Blazek}, {Blossfeld}, {Bluth}, {Boccaletti}, {Boegner}, {Bohlin}, {Boia}, {B{\"o}ker}, {Bonaventura},
  {Bond}, {Bosley}, {Boucarut}, {Bouchet}, {Bouwman}, {Bower}, {Bowers}, {Bowers}, {Boyce}, {Boyer}, {Boyer}, {Boyer}, {Boyer}, {Bradley}, {Brady}, {Brandl}, {Brannen}, {Breda}, {Bremmer}, {Brennan}, {Bresnahan}, {Bright}, {Broiles}, {Bromenschenkel}, {Brooks}, {Brooks}, {Brown}, {Brown}, {Brown}, {Bruce}, {Bryson}, {Bujanda}, {Bullock}, {Bunker}, {Bureo}, {Burt}, {Bush}, {Bushouse}, {Bussman}, {Cabaud}, {Cale}, {Calhoon}, {Calvani}, {Canipe}, {Caputo}, {Cara}, {Carey}, {Case}, {Cesari}, {Cetorelli}, {Chance}, {Chandler}, {Chaney}, {Chapman}, {Charlot}, {Chayer}, {Cheezum}, {Chen}, {Chen}, {Cherinka}, {Chichester}, {Chilton}, {Chittiraibalan}, {Clampin}, {Clark}, {Clark}, {Clark}, {Claybrooks}, {Cleveland}, {Cohen}, {Cohen}, {Col{\'o}n}, {Coleman}, {Colina}, {Comber}, {Comeau}, {Comer}, {Conde Reis}, {Connolly}, {Conroy}, {Contos}, {Contreras}, {Cook}, {Cooper}, {Cooper}, {Correia}, {Correnti}, {Cossou}, {Costanza}, {Coulais}, {Cox}, {Coyle}, {Cracraft}, {Crew}, {Curtis}, {Cusveller}, {Da Costa Maciel},
  {Dailey}, {Daugeron}, {Davidson}, {Davies}, {Davis}, {Davis}, {Day}, {de Chambure}, {de Jong}, {De Marchi}, {Dean}, {Decker}, {Delisa}, {Dell}, \& {Dellagatta}}]{2023PASP..135f8001G}
{Gardner}, J.~P., {Mather}, J.~C., {Abbott}, R., {et~al.} 2023, \bibinfo{title}{{The James Webb Space Telescope Mission},} \pasp, 135, 068001, \dodoi{10.1088/1538-3873/acd1b5}

\bibitem[{C.~M. {Gaskell} \& A.~J. {Benker}(2007){Gaskell} \& {Benker}}]{2007arXiv0711.1013G}
{Gaskell}, C.~M., \& {Benker}, A.~J. 2007, \bibinfo{title}{{AGN Reddening and Ultraviolet Extinction Curves from Hubble Space Telescope Spectra},} arXiv e-prints, arXiv:0711.1013, \dodoi{10.48550/arXiv.0711.1013}

\bibitem[{V. {Gelli} {et~al.}(2024){Gelli}, {Mason}, \& {Hayward}}]{2024ApJ...975..192G}
{Gelli}, V., {Mason}, C., \& {Hayward}, C.~C. 2024, \bibinfo{title}{{The Impact of Mass-dependent Stochasticity at Cosmic Dawn},} \apj, 975, 192, \dodoi{10.3847/1538-4357/ad7b36}

\bibitem[{M. {Gieles} {et~al.}(2018){Gieles}, {Charbonnel}, {Krause}, {H{\'e}nault-Brunet}, {Agertz}, {Lamers}, {Bastian}, {Gualandris}, {Zocchi}, \& {Petts}}]{2018MNRAS.478.2461G}
{Gieles}, M., {Charbonnel}, C., {Krause}, M. G.~H., {et~al.} 2018, \bibinfo{title}{{Concurrent formation of supermassive stars and globular clusters: implications for early self-enrichment},} \mnras, 478, 2461, \dodoi{10.1093/mnras/sty1059}

\bibitem[{K.~D. {Gordon} {et~al.}(2003){Gordon}, {Clayton}, {Misselt}, {Landolt}, \& {Wolff}}]{2003ApJ...594..279G}
{Gordon}, K.~D., {Clayton}, G.~C., {Misselt}, K.~A., {Landolt}, A.~U., \& {Wolff}, M.~J. 2003, \bibinfo{title}{{A Quantitative Comparison of the Small Magellanic Cloud, Large Magellanic Cloud, and Milky Way Ultraviolet to Near-Infrared Extinction Curves},} \apj, 594, 279, \dodoi{10.1086/376774}

\bibitem[{J.~E. {Greene} \& L.~C. {Ho}(2005){Greene} \& {Ho}}]{2005ApJ...630..122G}
{Greene}, J.~E., \& {Ho}, L.~C. 2005, \bibinfo{title}{{Estimating Black Hole Masses in Active Galaxies Using the H{\ensuremath{\alpha}} Emission Line},} \apj, 630, 122, \dodoi{10.1086/431897}

\bibitem[{J. {Gutkin} {et~al.}(2016){Gutkin}, {Charlot}, \& {Bruzual}}]{2016MNRAS.462.1757G}
{Gutkin}, J., {Charlot}, S., \& {Bruzual}, G. 2016, \bibinfo{title}{{Modelling the nebular emission from primeval to present-day star-forming galaxies},} \mnras, 462, 1757, \dodoi{10.1093/mnras/stw1716}

\bibitem[{Y. {Harikane} {et~al.}(2024){Harikane}, {Nakajima}, {Ouchi}, {Umeda}, {Isobe}, {Ono}, {Xu}, \& {Zhang}}]{2024ApJ...960...56H}
{Harikane}, Y., {Nakajima}, K., {Ouchi}, M., {et~al.} 2024, \bibinfo{title}{{Pure Spectroscopic Constraints on UV Luminosity Functions and Cosmic Star Formation History from 25 Galaxies at z $_{spec}$ = 8.61-13.20 Confirmed with JWST/NIRSpec},} \apj, 960, 56, \dodoi{10.3847/1538-4357/ad0b7e}

\bibitem[{Y. {Harikane} {et~al.}(2022){Harikane}, {Ono}, {Ouchi}, {Liu}, {Sawicki}, {Shibuya}, {Behroozi}, {He}, {Shimasaku}, {Arnouts}, {Coupon}, {Fujimoto}, {Gwyn}, {Huang}, {Inoue}, {Kashikawa}, {Komiyama}, {Matsuoka}, \& {Willott}}]{2022ApJS..259...20H}
{Harikane}, Y., {Ono}, Y., {Ouchi}, M., {et~al.} 2022, \bibinfo{title}{{GOLDRUSH. IV. Luminosity Functions and Clustering Revealed with 4,000,000 Galaxies at z 2-7: Galaxy-AGN Transition, Star Formation Efficiency, and Implication for Evolution at z > 10},} \apjs, 259, 20, \dodoi{10.3847/1538-4365/ac3dfc}

\bibitem[{Y. {Harikane} {et~al.}(2023{\natexlab{a}}){Harikane}, {Ouchi}, {Oguri}, {Ono}, {Nakajima}, {Isobe}, {Umeda}, {Mawatari}, \& {Zhang}}]{2023ApJS..265....5H}
{Harikane}, Y., {Ouchi}, M., {Oguri}, M., {et~al.} 2023{\natexlab{a}}, \bibinfo{title}{{A Comprehensive Study of Galaxies at z 9-16 Found in the Early JWST Data: Ultraviolet Luminosity Functions and Cosmic Star Formation History at the Pre-reionization Epoch},} \apjs, 265, 5, \dodoi{10.3847/1538-4365/acaaa9}

\bibitem[{Y. {Harikane} {et~al.}(2023{\natexlab{b}}){Harikane}, {Zhang}, {Nakajima}, {Ouchi}, {Isobe}, {Ono}, {Hatano}, {Xu}, \& {Umeda}}]{2023ApJ...959...39H}
{Harikane}, Y., {Zhang}, Y., {Nakajima}, K., {et~al.} 2023{\natexlab{b}}, \bibinfo{title}{{A JWST/NIRSpec First Census of Broad-line AGNs at z = 4-7: Detection of 10 Faint AGNs with M $_{BH}$ {}10$^{6}$-{}10$^{8}$ M $_{^^e2^^98^^89}$ and Their Host Galaxy Properties},} \apj, 959, 39, \dodoi{10.3847/1538-4357/ad029e}

\bibitem[{Y. {Harikane} {et~al.}(2025{\natexlab{a}}){Harikane}, {Inoue}, {Ellis}, {Ouchi}, {Nakazato}, {Yoshida}, {Ono}, {Sun}, {Sato}, {Ferrami}, {Fujimoto}, {Kashikawa}, {McLeod}, {P{\'e}rez-Gonz{\'a}lez}, {Sawicki}, {Sugahara}, {Xu}, {Yamanaka}, {Carnall}, {Cullen}, {Dunlop}, {Egami}, {Grogin}, {Isobe}, {Koekemoer}, {Laporte}, {Lee}, {Magee}, {Matsuo}, {Matsuoka}, {Mawatari}, {Nakajima}, {Nakane}, {Tamura}, {Umeda}, \& {Yanagisawa}}]{2025ApJ...980..138H}
{Harikane}, Y., {Inoue}, A.~K., {Ellis}, R.~S., {et~al.} 2025{\natexlab{a}}, \bibinfo{title}{{JWST, ALMA, and Keck Spectroscopic Constraints on the UV Luminosity Functions at z {\ensuremath{\sim}} 7─14: Clumpiness and Compactness of the Brightest Galaxies in the Early Universe},} \apj, 980, 138, \dodoi{10.3847/1538-4357/ad9b2c}

\bibitem[{Y. {Harikane} {et~al.}(2025{\natexlab{b}}){Harikane}, {Sanders}, {Ellis}, {Jones}, {Ouchi}, {Laporte}, {Roberts-Borsani}, {Katz}, {Nakajima}, {Ono}, \& {Gupta}}]{2025ApJ...993..204H}
{Harikane}, Y., {Sanders}, R.~L., {Ellis}, R., {et~al.} 2025{\natexlab{b}}, \bibinfo{title}{{JWST and ALMA Joint Analysis with [O II] {\ensuremath{\lambda}}{\ensuremath{\lambda}}3726, 3729, [O III] {\ensuremath{\lambda}}4363, [O III] 88 {\ensuremath{\mu}}m, and [O III] 52 {\ensuremath{\mu}}m: Multizone Evolution of Electron Densities at z {\ensuremath{\sim}} 0─14 and its Impact on Metallicity Measurements},} \apj, 993, 204, \dodoi{10.3847/1538-4357/ae0e53}

\bibitem[{T. {Hashimoto} {et~al.}(2018){Hashimoto}, {Laporte}, {Mawatari}, {Ellis}, {Inoue}, {Zackrisson}, {Roberts-Borsani}, {Zheng}, {Tamura}, {Bauer}, {Fletcher}, {Harikane}, {Hatsukade}, {Hayatsu}, {Matsuda}, {Matsuo}, {Okamoto}, {Ouchi}, {Pell{\'o}}, {Rydberg}, {Shimizu}, {Taniguchi}, {Umehata}, \& {Yoshida}}]{2018Natur.557..392H}
{Hashimoto}, T., {Laporte}, N., {Mawatari}, K., {et~al.} 2018, \bibinfo{title}{{The onset of star formation 250 million years after the Big Bang},} \nat, 557, 392, \dodoi{10.1038/s41586-018-0117-z}

\bibitem[{R.~C. {Hickox} \& D.~M. {Alexander}(2018){Hickox} \& {Alexander}}]{2018ARA&A..56..625H}
{Hickox}, R.~C., \& {Alexander}, D.~M. 2018, \bibinfo{title}{{Obscured Active Galactic Nuclei},} \araa, 56, 625, \dodoi{10.1146/annurev-astro-081817-051803}

\bibitem[{A. {Hutter} {et~al.}(2025){Hutter}, {Cueto}, {Dayal}, {Gottl{\"o}ber}, {Trebitsch}, \& {Yepes}}]{2025A&A...694A.254H}
{Hutter}, A., {Cueto}, E.~R., {Dayal}, P., {et~al.} 2025, \bibinfo{title}{{ASTRAEUS: X. Indications of a top-heavy initial mass function in highly star-forming galaxies from JWST observations at z > 10},} \aap, 694, A254, \dodoi{10.1051/0004-6361/202452460}

\bibitem[{Y. {Isobe} {et~al.}(2023){Isobe}, {Ouchi}, {Tominaga}, {Watanabe}, {Nakajima}, {Umeda}, {Yajima}, {Harikane}, {Fukushima}, {Xu}, {Ono}, \& {Zhang}}]{2023ApJ...959..100I}
{Isobe}, Y., {Ouchi}, M., {Tominaga}, N., {et~al.} 2023, \bibinfo{title}{{JWST Identification of Extremely Low C/N Galaxies with [N/O] {\ensuremath{\gtrsim}} 0.5 at z 6-10 Evidencing the Early CNO-cycle Enrichment and a Connection with Globular Cluster Formation},} \apj, 959, 100, \dodoi{10.3847/1538-4357/ad09be}

\bibitem[{T. {Izumi} {et~al.}(2021){Izumi}, {Matsuoka}, {Fujimoto}, {Onoue}, {Strauss}, {Umehata}, {Imanishi}, {Kohno}, {Kawaguchi}, {Kawamuro}, {Baba}, {Nagao}, {Toba}, {Inayoshi}, {Silverman}, {Inoue}, {Ikarashi}, {Iwasawa}, {Kashikawa}, {Hashimoto}, {Nakanishi}, {Ueda}, {Schramm}, {Lee}, \& {Suh}}]{2021ApJ...914...36I}
{Izumi}, T., {Matsuoka}, Y., {Fujimoto}, S., {et~al.} 2021, \bibinfo{title}{{Subaru High-z Exploration of Low-luminosity Quasars (SHELLQs). XIII. Large-scale Feedback and Star Formation in a Low-luminosity Quasar at z = 7.07 on the Local Black Hole to Host Mass Relation},} \apj, 914, 36, \dodoi{10.3847/1538-4357/abf6dc}

\bibitem[{X. {Ji} {et~al.}(2024){Ji}, {{\"U}bler}, {Maiolino}, {D'Eugenio}, {Arribas}, {Bunker}, {Charlot}, {Perna}, {Rodr{\'\i}guez Del Pino}, {B{\"o}ker}, {Cresci}, {Curti}, {Kumari}, \& {Lamperti}}]{2024MNRAS.535..881J}
{Ji}, X., {{\"U}bler}, H., {Maiolino}, R., {et~al.} 2024, \bibinfo{title}{{GA-NIFS: an extremely nitrogen-loud and chemically stratified galaxy at z 5.55},} \mnras, 535, 881, \dodoi{10.1093/mnras/stae2375}

\bibitem[{H.~D. {Jun} {et~al.}(2015){Jun}, {Im}, {Lee}, {Ohyama}, {Woo}, {Fan}, {Goto}, {Kim}, {Kim}, {Kim}, {Lee}, {Nakagawa}, {Pearson}, \& {Serjeant}}]{2015ApJ...806..109J}
{Jun}, H.~D., {Im}, M., {Lee}, H.~M., {et~al.} 2015, \bibinfo{title}{{Rest-frame Optical Spectra and Black Hole Masses of 3 < z < 6 Quasars},} \apj, 806, 109, \dodoi{10.1088/0004-637X/806/1/109}

\bibitem[{I. {Juod{\v{z}}balis} {et~al.}(2026){Juod{\v{z}}balis}, {Maiolino}, {Baker}, {Lake}, {Scholtz}, {D'Eugenio}, {Trefoloni}, {Isobe}, {Tacchella}, {Bunker}, \& et~al.}]{2026MNRAS.546ag086J}
{Juod{\v{z}}balis}, I., {Maiolino}, R., {Baker}, W.~M., {et~al.} 2026, \bibinfo{title}{{JADES: comprehensive census of broad-line AGN from reionization to cosmic noon revealed by JWST},} \mnras, 546, stag086, \dodoi{10.1093/mnras/stag086}

\bibitem[{G. {Kauffmann} {et~al.}(2003){Kauffmann}, {Heckman}, {Tremonti}, {Brinchmann}, {Charlot}, {White}, {Ridgway}, {Brinkmann}, {Fukugita}, {Hall}, {Ivezi{\'c}}, {Richards}, \& {Schneider}}]{2003MNRAS.346.1055K}
{Kauffmann}, G., {Heckman}, T.~M., {Tremonti}, C., {et~al.} 2003, \bibinfo{title}{{The host galaxies of active galactic nuclei},} \mnras, 346, 1055, \dodoi{10.1111/j.1365-2966.2003.07154.x}

\bibitem[{L.~J. {Kewley} {et~al.}(2001){Kewley}, {Dopita}, {Sutherland}, {Heisler}, \& {Trevena}}]{2001ApJ...556..121K}
{Kewley}, L.~J., {Dopita}, M.~A., {Sutherland}, R.~S., {Heisler}, C.~A., \& {Trevena}, J. 2001, \bibinfo{title}{{Theoretical Modeling of Starburst Galaxies},} \apj, 556, 121, \dodoi{10.1086/321545}

\bibitem[{M. {Kokubo} \& Y. {Harikane}(2025){Kokubo} \& {Harikane}}]{2025ApJ...995...24K}
{Kokubo}, M., \& {Harikane}, Y. 2025, \bibinfo{title}{{Challenging the Active Galactic Nucleus Scenario for JWST/NIRSpec Little Red Dot and Non─Little Red Dot Broad H{\ensuremath{\alpha}} Emitters in Light of Nondetection of NIRCam Photometric Variability and X-Ray},} \apj, 995, 24, \dodoi{10.3847/1538-4357/ae119e}

\bibitem[{O.~E. {Kov{\'a}cs} {et~al.}(2024){Kov{\'a}cs}, {Bogd{\'a}n}, {Natarajan}, {Werner}, {Azadi}, {Volonteri}, {Tremblay}, {Chadayammuri}, {Forman}, {Jones}, \& et~al.}]{2024ApJ...965L..21K}
{Kov{\'a}cs}, O.~E., {Bogd{\'a}n}, {\'A}., {Natarajan}, P., {et~al.} 2024, \bibinfo{title}{{A Candidate Supermassive Black Hole in a Gravitationally Lensed Galaxy at Z {\ensuremath{\approx}} 10},} \apjl, 965, L21, \dodoi{10.3847/2041-8213/ad391f}

\bibitem[{I. {Labb{\'e}} {et~al.}(2023){Labb{\'e}}, {van Dokkum}, {Nelson}, {Bezanson}, {Suess}, {Leja}, {Brammer}, {Whitaker}, {Mathews}, {Stefanon}, \& {Wang}}]{2023Natur.616..266L}
{Labb{\'e}}, I., {van Dokkum}, P., {Nelson}, E., {et~al.} 2023, \bibinfo{title}{{A population of red candidate massive galaxies 600 Myr after the Big Bang},} \nat, 616, 266, \dodoi{10.1038/s41586-023-05786-2}

\bibitem[{A. {Labiano} {et~al.}(2021){Labiano}, {Argyriou}, {{\'A}lvarez-M{\'a}rquez}, {Glasse}, {Glauser}, {Patapis}, {Law}, {Brandl}, {Justtanont}, {Lahuis}, {Mart{\'\i}nez-Galarza}, {Mueller}, {Noriega-Crespo}, {Royer}, {Shaughnessy}, \& {Vandenbussche}}]{2021A&A...656A..57L}
{Labiano}, A., {Argyriou}, I., {{\'A}lvarez-M{\'a}rquez}, J., {et~al.} 2021, \bibinfo{title}{{Wavelength calibration and resolving power of the JWST MIRI Medium Resolution Spectrometer},} \aap, 656, A57, \dodoi{10.1051/0004-6361/202140614}

\bibitem[{I. {Lamperti} {et~al.}(2017){Lamperti}, {Koss}, {Trakhtenbrot}, {Schawinski}, {Ricci}, {Oh}, {Landt}, {Riffel}, {Rodr{\'\i}guez-Ardila}, {Gehrels}, {Harrison}, {Masetti}, {Mushotzky}, {Treister}, {Ueda}, \& {Veilleux}}]{2017MNRAS.467..540L}
{Lamperti}, I., {Koss}, M., {Trakhtenbrot}, B., {et~al.} 2017, \bibinfo{title}{{BAT AGN Spectroscopic Survey - IV: Near-Infrared Coronal Lines, Hidden Broad Lines, and Correlation with Hard X-ray Emission},} \mnras, 467, 540, \dodoi{10.1093/mnras/stx055}

\bibitem[{D.~R. {Law} {et~al.}(2023){Law}, {E. Morrison}, {Argyriou}, {Patapis}, {{\'A}lvarez-M{\'a}rquez}, {Labiano}, \& {Vandenbussche}}]{2023AJ....166...45L}
{Law}, D.~R., {E. Morrison}, J., {Argyriou}, I., {et~al.} 2023, \bibinfo{title}{{A 3D Drizzle Algorithm for JWST and Practical Application to the MIRI Medium Resolution Spectrometer},} \aj, 166, 45, \dodoi{10.3847/1538-3881/acdddc}

\bibitem[{Z. {Li} {et~al.}(2024){Li}, {Dekel}, {Sarkar}, {Aung}, {Giavalisco}, {Mandelker}, \& {Tacchella}}]{2024A&A...690A.108L}
{Li}, Z., {Dekel}, A., {Sarkar}, K.~C., {et~al.} 2024, \bibinfo{title}{{Feedback-free starbursts at cosmic dawn: Observable predictions for JWST},} \aap, 690, A108, \dodoi{10.1051/0004-6361/202348727}

\bibitem[{R. {Lin} {et~al.}(2026){Lin}, {Zavala}, {{\'A}lvarez-M{\'a}rquez}, {Colina}, {Castellano}, {Fontana}, {Santini}, {Napolitano}, {Kendrew}, {Crespo G{\'o}mez}, \& et~al.}]{2026arXiv261040633L}
{Lin}, R., {Zavala}, J., {{\'A}lvarez-M{\'a}rquez}, J., {et~al.} 2026, \bibinfo{title}{{PRISMS GHZ8: Evidence for a Young Burst and Potential Merger Activity at z=10.23},} arXiv e-prints, arXiv:2610.40633.
\newblock \doarXiv{2610.40633}

\bibitem[{C.~L. {MacLeod} {et~al.}(2010){MacLeod}, {Ivezi{\'c}}, {Kochanek}, {Koz{\l}owski}, {Kelly}, {Bullock}, {Kimball}, {Sesar}, {Westman}, {Brooks}, {Gibson}, {Becker}, \& {de Vries}}]{2010ApJ...721.1014M}
{MacLeod}, C.~L., {Ivezi{\'c}}, {\v{Z}}., {Kochanek}, C.~S., {et~al.} 2010, \bibinfo{title}{{Modeling the Time Variability of SDSS Stripe 82 Quasars as a Damped Random Walk},} \apj, 721, 1014, \dodoi{10.1088/0004-637X/721/2/1014}

\bibitem[{P. {Madau} {et~al.}(1996){Madau}, {Ferguson}, {Dickinson}, {Giavalisco}, {Steidel}, \& {Fruchter}}]{1996MNRAS.283.1388M}
{Madau}, P., {Ferguson}, H.~C., {Dickinson}, M.~E., {et~al.} 1996, \bibinfo{title}{{High-redshift galaxies in the Hubble Deep Field: colour selection and star formation history to z\raisebox{-0.5ex}\textasciitilde4},} \mnras, 283, 1388, \dodoi{10.1093/mnras/283.4.1388}

\bibitem[{R. {Maiolino} {et~al.}(2024){Maiolino}, {Scholtz}, {Witstok}, {Carniani}, {D'Eugenio}, {de Graaff}, {{\"U}bler}, {Tacchella}, {Curtis-Lake}, {Arribas}, {Bunker}, {Charlot}, {Chevallard}, {Curti}, {Looser}, {Maseda}, {Rawle}, {Rodr{\'\i}guez del Pino}, {Willott}, {Egami}, {Eisenstein}, {Hainline}, {Robertson}, {Williams}, {Willmer}, {Baker}, {Boyett}, {DeCoursey}, {Fabian}, {Helton}, {Ji}, {Jones}, {Kumari}, {Laporte}, {Nelson}, {Perna}, {Sandles}, {Shivaei}, \& {Sun}}]{2024Natur.627...59M}
{Maiolino}, R., {Scholtz}, J., {Witstok}, J., {et~al.} 2024, \bibinfo{title}{{A small and vigorous black hole in the early Universe},} \nat, 627, 59, \dodoi{10.1038/s41586-024-07052-5}

\bibitem[{C. {Marconcini} {et~al.}(2024){Marconcini}, {D'Eugenio}, {Maiolino}, {Arribas}, {Bunker}, {Carniani}, {Charlot}, {Perna}, {Rodr{\'\i}guez Del Pino}, {{\"U}bler}, {Willott}, {B{\"o}ker}, {Cresci}, {Curti}, {Jones}, {Lamperti}, {Parlanti}, \& {Venturi}}]{2024MNRAS.533.2488M}
{Marconcini}, C., {D'Eugenio}, F., {Maiolino}, R., {et~al.} 2024, \bibinfo{title}{{GA-NIFS: the interplay between merger, star formation, and chemical enrichment in MACS1149-JD1 at z = 9.11 with JWST/NIRSpec},} \mnras, 533, 2488, \dodoi{10.1093/mnras/stae1971}

\bibitem[{R. {Marques-Chaves} {et~al.}(2024){Marques-Chaves}, {Schaerer}, {Kuruvanthodi}, {Korber}, {Prantzos}, {Charbonnel}, {Weibel}, {Izotov}, {Messa}, {Brammer}, {Dessauges-Zavadsky}, \& {Oesch}}]{2024A&A...681A..30M}
{Marques-Chaves}, R., {Schaerer}, D., {Kuruvanthodi}, A., {et~al.} 2024, \bibinfo{title}{{Extreme N-emitters at high redshift: Possible signatures of supermassive stars and globular cluster or black hole formation in action},} \aap, 681, A30, \dodoi{10.1051/0004-6361/202347411}

\bibitem[{J. {Matthee} {et~al.}(2017){Matthee}, {Sobral}, {Best}, {Khostovan}, {Oteo}, {Bouwens}, \& {R{\"o}ttgering}}]{2017MNRAS.465.3637M}
{Matthee}, J., {Sobral}, D., {Best}, P., {et~al.} 2017, \bibinfo{title}{{The production and escape of Lyman-Continuum radiation from star-forming galaxies at z {\ensuremath{\sim}} 2 and their redshift evolution},} \mnras, 465, 3637, \dodoi{10.1093/mnras/stw2973}

\bibitem[{J. {Matthee} {et~al.}(2024){Matthee}, {Naidu}, {Brammer}, {Chisholm}, {Eilers}, {Goulding}, {Greene}, {Kashino}, {Labbe}, {Lilly}, {Mackenzie}, {Oesch}, {Weibel}, {Wuyts}, {Xiao}, {Bordoloi}, {Bouwens}, {van Dokkum}, {Illingworth}, {Kramarenko}, {Maseda}, {Mason}, {Meyer}, {Nelson}, {Reddy}, {Shivaei}, {Simcoe}, \& {Yue}}]{2024ApJ...963..129M}
{Matthee}, J., {Naidu}, R.~P., {Brammer}, G., {et~al.} 2024, \bibinfo{title}{{Little Red Dots: An Abundant Population of Faint Active Galactic Nuclei at z {\ensuremath{\sim}} 5 Revealed by the EIGER and FRESCO JWST Surveys},} \apj, 963, 129, \dodoi{10.3847/1538-4357/ad2345}

\bibitem[{G. {Mazzolari} {et~al.}(2024){Mazzolari}, {{\"U}bler}, {Maiolino}, {Ji}, {Nakajima}, {Feltre}, {Scholtz}, {D'Eugenio}, {Curti}, {Mignoli}, \& {Marconi}}]{2024A&A...691A.345M}
{Mazzolari}, G., {{\"U}bler}, H., {Maiolino}, R., {et~al.} 2024, \bibinfo{title}{{New AGN diagnostic diagrams based on the [OIII]{\ensuremath{\lambda}}4363 auroral line},} \aap, 691, A345, \dodoi{10.1051/0004-6361/202450407}

\bibitem[{G. {Mazzolari} {et~al.}(2025){Mazzolari}, {Scholtz}, {Maiolino}, {Gilli}, {Traina}, {L{\'o}pez}, {{\"U}bler}, {Trefoloni}, {D'Eugenio}, {Ji}, \& et~al.}]{2025A&A...700A..12M}
{Mazzolari}, G., {Scholtz}, J., {Maiolino}, R., {et~al.} 2025, \bibinfo{title}{{Narrow-line AGN selection in CEERS: Spectroscopic selection, physical properties, and X-ray and radio analysis},} \aap, 700, A12, \dodoi{10.1051/0004-6361/202451860}

\bibitem[{V. {Mehta} {et~al.}(2023){Mehta}, {Teplitz}, {Scarlata}, {Wang}, {Alavi}, {Colbert}, {Rafelski}, {Grogin}, {Koekemoer}, {Prichard}, {Windhorst}, {Barber}, {Conselice}, {Dai}, {Gardner}, {Gawiser}, {Guo}, {Hathi}, {Arrabal Haro}, {Hayes}, {Iyer}, {Jansen}, {Ji}, {Kurczynski}, {Kuschel}, {Lucas}, {Mantha}, {O'Connell}, {Ravindranath}, {Robertson}, {Rutkowski}, {Siana}, \& {Yung}}]{2023ApJ...952..133M}
{Mehta}, V., {Teplitz}, H.~I., {Scarlata}, C., {et~al.} 2023, \bibinfo{title}{{A Spatially Resolved Analysis of Star Formation Burstiness by Comparing UV and H{\ensuremath{\alpha}} in Galaxies at z {\ensuremath{\sim}} 1 with UVCANDELS},} \apj, 952, 133, \dodoi{10.3847/1538-4357/acd9cf}

\bibitem[{I. {Mitsuhashi} {et~al.}(2026{\natexlab{a}}){Mitsuhashi}, {Suess}, {Leja}, {Bezanson}, {Greene}, {Burnham}, {Khullar}, {Mintz}, {Nanayakkara}, {Glazebrook}, {Price}, {Setton}, {Wang}, {Weaver}, {Atek}, {Dayal}, {Feldmann}, {Fujimoto}, {Furtak}, {Lorenz}, {Porraz Barrera}, {Labbe}, {Brammer}, {Cutler}, {Pan}, {Whitaker}, \& {the UNCOVER/MegaScience team}}]{2026arXiv260116284M}
{Mitsuhashi}, I., {Suess}, K.~A., {Leja}, J., {et~al.} 2026{\natexlab{a}}, \bibinfo{title}{{UNCOVER/MegaScience Finds Uniform and Highly Bursty Star Formation at 3 < z < 9, consistent with the High-Redshift UV Luminosity Function},} arXiv e-prints, arXiv:2601.16284, \dodoi{10.48550/arXiv.2601.16284}

\bibitem[{I. {Mitsuhashi} {et~al.}(2026{\natexlab{b}}){Mitsuhashi}, {Zavala}, {Bakx}, {Inoue}, {Castellano}, {Calabr{\`o}}, {Casey}, {Franco}, {Hatsukade}, {Hathi}, {Ikeda}, {Koekemoer}, {Kartaltepe}, {Knudsen}, {Santini}, {Saito}, {Terlevich}, {Terlevich}, \& {Yung}}]{2026ApJ..1000..159M}
{Mitsuhashi}, I., {Zavala}, J.~A., {Bakx}, T. J.~L.~C., {et~al.} 2026{\natexlab{b}}, \bibinfo{title}{{Low Dust Mass and High Star Formation Efficiency at z > 12 from Deep ALMA Observations},} \apj, 1000, 159, \dodoi{10.3847/1538-4357/ae4511}

\bibitem[{E. {Morganson} {et~al.}(2014){Morganson}, {Burgett}, {Chambers}, {Green}, {Kaiser}, {Magnier}, {Marshall}, {Morgan}, {Price}, {Rix}, {Schlafly}, {Tonry}, \& {Walter}}]{2014ApJ...784...92M}
{Morganson}, E., {Burgett}, W.~S., {Chambers}, K.~C., {et~al.} 2014, \bibinfo{title}{{Measuring Quasar Variability with Pan-STARRS1 and SDSS},} \apj, 784, 92, \dodoi{10.1088/0004-637X/784/2/92}

\bibitem[{J.~B. {Mu{\~n}oz} {et~al.}(2026){Mu{\~n}oz}, {Chisholm}, {Sun}, {Samuel}, {Mirocha}, {Bregou}, {Venditti}, {Qezlou}, {Simmonds}, \& {Endsley}}]{2026MNRAS.547ag415M}
{Mu{\~n}oz}, J.~B., {Chisholm}, J., {Sun}, G., {et~al.} 2026, \bibinfo{title}{{Relatively fast and reasonably furious: evidence for increased burstiness in smaller haloes at cosmic dawn},} \mnras, 547, stag415, \dodoi{10.1093/mnras/stag415}

\bibitem[{R.~P. {Naidu} {et~al.}(2022){Naidu}, {Oesch}, {van Dokkum}, {Nelson}, {Suess}, {Brammer}, {Whitaker}, {Illingworth}, {Bouwens}, {Tacchella}, {Matthee}, {Allen}, {Bezanson}, {Conroy}, {Labbe}, {Leja}, {Leonova}, {Magee}, {Price}, {Setton}, {Strait}, {Stefanon}, {Toft}, {Weaver}, \& {Weibel}}]{2022ApJ...940L..14N}
{Naidu}, R.~P., {Oesch}, P.~A., {van Dokkum}, P., {et~al.} 2022, \bibinfo{title}{{Two Remarkably Luminous Galaxy Candidates at z {\ensuremath{\approx}} 10-12 Revealed by JWST},} \apjl, 940, L14, \dodoi{10.3847/2041-8213/ac9b22}

\bibitem[{R.~P. {Naidu} {et~al.}(2026){Naidu}, {Oesch}, {Brammer}, {Weibel}, {Li}, {Matthee}, {Chisolm}, {Pollock}, {Heintz}, {Johnson}, {Shen}, {Hviding}, {Leja}, {Tacchella}, {Ganguly}, {Witten}, {Atek}, {Belli}, {Bose}, {Bouwens}, {Dayal}, {Decarli}, {de Graaff}, {Fudamoto}, {Giovinazzo}, {Greene}, {Illingworth}, {Inoue}, {Kane}, {Labbe}, {Leonova}, {Marques-Chaves}, {Meyer}, {Nelson}, {Roberts-Borsani}, {Schaerer}, {Simcoe}, {Stefanon}, {Sugahara}, {Toft}, {van der Wel}, {van Dokkum}, {Walter}, {Watson}, {Weaver}, \& {Whitaker}}]{2026OJAp....956033N}
{Naidu}, R.~P., {Oesch}, P.~A., {Brammer}, G., {et~al.} 2026, \bibinfo{title}{{A Cosmic Miracle: A Remarkably Luminous Galaxy at zspec = 14.44 Confirmed with JWST},} The Open Journal of Astrophysics, 9, 56033, \dodoi{10.33232/001c.156033}

\bibitem[{K. {Nakajima} {et~al.}(2023){Nakajima}, {Ouchi}, {Isobe}, {Harikane}, {Zhang}, {Ono}, {Umeda}, \& {Oguri}}]{2023ApJS..269...33N}
{Nakajima}, K., {Ouchi}, M., {Isobe}, Y., {et~al.} 2023, \bibinfo{title}{{JWST Census for the Mass-Metallicity Star Formation Relations at z = 4-10 with Self-consistent Flux Calibration and Proper Metallicity Calibrators},} \apjs, 269, 33, \dodoi{10.3847/1538-4365/acd556}

\bibitem[{Y. {Nakazato} {et~al.}(2026){Nakazato}, {Inoue}, {Somerville}, {Toyouchi}, {Matsumoto}, \& {Ceverino}}]{2026arXiv261022766N}
{Nakazato}, Y., {Inoue}, A.~K., {Somerville}, R.~S., {et~al.} 2026, \bibinfo{title}{{Dust in Galaxies at $z=10-15$: Attenuation and Re-emission Predictions from the FirstLight Simulations},} arXiv e-prints, arXiv:2610.22766, \dodoi{10.48550/arXiv.2610.22766}

\bibitem[{L. {Napolitano} {et~al.}(2025{\natexlab{a}}){Napolitano}, {Castellano}, {Pentericci}, {Arrabal Haro}, {Fontana}, {Treu}, {Bergamini}, {Calabr{\`o}}, {Mascia}, {Morishita}, {Roberts-Borsani}, {Santini}, {Vanzella}, {Vulcani}, {Zakharova}, {Bakx}, {Dickinson}, {Grillo}, {Leethochawalit}, {Llerena}, {Merlin}, {Paris}, {Rojas-Ruiz}, {Rosati}, {Wang}, {Yoon}, \& {Zavala}}]{2025A&A...693A..50N}
{Napolitano}, L., {Castellano}, M., {Pentericci}, L., {et~al.} 2025{\natexlab{a}}, \bibinfo{title}{{Seven wonders of Cosmic Dawn: JWST confirms a high abundance of galaxies and AGN at z ^^e2^^89^^83 9{\textendash}11 in the GLASS field},} \aap, 693, A50, \dodoi{10.1051/0004-6361/202452090}

\bibitem[{L. {Napolitano} {et~al.}(2025{\natexlab{b}}){Napolitano}, {Castellano}, {Pentericci}, {Vignali}, {Gilli}, {Fontana}, {Santini}, {Treu}, {Calabr{\`o}}, {Llerena}, \& et~al.}]{2025ApJ...989...75N}
{Napolitano}, L., {Castellano}, M., {Pentericci}, L., {et~al.} 2025{\natexlab{b}}, \bibinfo{title}{{The Dual Nature of GHZ9: Coexisting Active Galactic Nuclei and Star Formation Activity in a Remote X-Ray Source at z = 10.145},} \apj, 989, 75, \dodoi{10.3847/1538-4357/ade706}

\bibitem[{D. {Narayanan} {et~al.}(2026){Narayanan}, {Torrey}, {Stark}, {Chisholm}, {Finkelstein}, {Garcia}, {Kelley-Derzon}, {Marinacci}, {Sales}, {Savitch}, {Vogelsberger}, \& {Zimmerman}}]{2026OJAp....959986N}
{Narayanan}, D., {Torrey}, P., {Stark}, D., {et~al.} 2026, \bibinfo{title}{{The Growth of Dust in Galaxies in the First Billion Years with Applications to Blue Monsters},} The Open Journal of Astrophysics, 9, 59986, \dodoi{10.33232/001c.159986}

\bibitem[{P. {Natarajan} {et~al.}(2024){Natarajan}, {Pacucci}, {Ricarte}, {Bogd{\'a}n}, {Goulding}, \& {Cappelluti}}]{2024ApJ...960L...1N}
{Natarajan}, P., {Pacucci}, F., {Ricarte}, A., {et~al.} 2024, \bibinfo{title}{{First Detection of an Overmassive Black Hole Galaxy UHZ1: Evidence for Heavy Black Hole Seed Formation from Direct Collapse},} \apjl, 960, L1, \dodoi{10.3847/2041-8213/ad0e76}

\bibitem[{H. {Netzer}(2015){Netzer}}]{2015ARA&A..53..365N}
{Netzer}, H. 2015, \bibinfo{title}{{Revisiting the Unified Model of Active Galactic Nuclei},} \araa, 53, 365, \dodoi{10.1146/annurev-astro-082214-122302}

\bibitem[{H. {Netzer}(2019){Netzer}}]{2019MNRAS.488.5185N}
{Netzer}, H. 2019, \bibinfo{title}{{Bolometric correction factors for active galactic nuclei},} \mnras, 488, 5185, \dodoi{10.1093/mnras/stz2016}

\bibitem[{J.~B. {Oke} \& J.~E. {Gunn}(1983){Oke} \& {Gunn}}]{1983ApJ...266..713O}
{Oke}, J.~B., \& {Gunn}, J.~E. 1983, \bibinfo{title}{{Secondary standard stars for absolute spectrophotometry.},} \apj, 266, 713, \dodoi{10.1086/160817}

\bibitem[{Y. {Ono} {et~al.}(2023){Ono}, {Harikane}, {Ouchi}, {Yajima}, {Abe}, {Isobe}, {Shibuya}, {Wise}, {Zhang}, {Nakajima}, \& {Umeda}}]{2023ApJ...951...72O}
{Ono}, Y., {Harikane}, Y., {Ouchi}, M., {et~al.} 2023, \bibinfo{title}{{Morphologies of Galaxies at z {\ensuremath{\gtrsim}} 9 Uncovered by JWST/NIRCam Imaging: Cosmic Size Evolution and an Identification of an Extremely Compact Bright Galaxy at z 12},} \apj, 951, 72, \dodoi{10.3847/1538-4357/acd44a}

\bibitem[{D.~E. {Osterbrock} \& G.~J. {Ferland}(2006){Osterbrock} \& {Ferland}}]{2006agna.book.....O}
{Osterbrock}, D.~E., \& {Ferland}, G.~J. 2006, {Astrophysics of gaseous nebulae and active galactic nuclei}

\bibitem[{Y. {Pang} {et~al.}(2026){Pang}, {Wang}, {Cheng}, {Wang}, {Zhou}, {Zhou}, {Wu}, \& {Glazebrook}}]{2026ApJ..1004..185P}
{Pang}, Y., {Wang}, X., {Cheng}, C., {et~al.} 2026, \bibinfo{title}{{The Structure and Evolution of LRDs: Insights from JWST NIRSpec Medium- and High-resolution Spectroscopy at z {\ensuremath{\sim}} 4},} \apj, 1004, 185, \dodoi{10.3847/1538-4357/ae6e3f}

\bibitem[{A. {Pensabene} {et~al.}(2020){Pensabene}, {Carniani}, {Perna}, {Cresci}, {Decarli}, {Maiolino}, \& {Marconi}}]{2020A&A...637A..84P}
{Pensabene}, A., {Carniani}, S., {Perna}, M., {et~al.} 2020, \bibinfo{title}{{The ALMA view of the high-redshift relation between supermassive black holes and their host galaxies},} \aap, 637, A84, \dodoi{10.1051/0004-6361/201936634}

\bibitem[{P.~G. {P{\'e}rez-Gonz{\'a}lez} {et~al.}(2023){P{\'e}rez-Gonz{\'a}lez}, {Costantin}, {Langeroodi}, {Rinaldi}, {Annunziatella}, {Ilbert}, {Colina}, {N{\o}rgaard-Nielsen}, {Greve}, {{\"O}stlin}, \& et~al.}]{2023ApJ...951L...1P}
{P{\'e}rez-Gonz{\'a}lez}, P.~G., {Costantin}, L., {Langeroodi}, D., {et~al.} 2023, \bibinfo{title}{{Life beyond 30: Probing the -20 < M $_{UV}$ < -17 Luminosity Function at 8 < z < 13 with the NIRCam Parallel Field of the MIRI Deep Survey},} \apjl, 951, L1, \dodoi{10.3847/2041-8213/acd9d0}

\bibitem[{P.~G. {P{\'e}rez-Gonz{\'a}lez} {et~al.}(2025){P{\'e}rez-Gonz{\'a}lez}, {{\"O}stlin}, {Costantin}, {Melinder}, {Finkelstein}, {Somerville}, {Annunziatella}, {{\'A}lvarez-M{\'a}rquez}, {Colina}, {Dekel}, \& et~al.}]{2025ApJ...991..179P}
{P{\'e}rez-Gonz{\'a}lez}, P.~G., {{\"O}stlin}, G., {Costantin}, L., {et~al.} 2025, \bibinfo{title}{{The Rise of the Galactic Empire: Ultraviolet Luminosity Functions at z {\ensuremath{\sim}} 17 and z {\ensuremath{\sim}} 25 Estimated with the MIDIS+NGDEEP Ultra-deep JWST/NIRCam Data Set},} \apj, 991, 179, \dodoi{10.3847/1538-4357/adf8c9}

\bibitem[{P.~G. {P{\'e}rez-Gonz{\'a}lez} {et~al.}(2026){P{\'e}rez-Gonz{\'a}lez}, {Barro}, {Carniani}, {D'Eugenio}, {Rieke}, {Tripodi}, {Bunker}, {Ji}, {Marques-Chaves}, {Schaerer}, \& et~al.}]{2026arXiv260220247P}
{P{\'e}rez-Gonz{\'a}lez}, P.~G., {Barro}, G., {Carniani}, S., {et~al.} 2026, \bibinfo{title}{{Little Red Dots: One Photometric Tag Concealing Diverse Spectroscopic Flavors of Massive Star Formation and Black Hole Activity},} arXiv e-prints, arXiv:2602.20247, \dodoi{10.48550/arXiv.2602.20247}

\bibitem[{S.~F. {Portegies Zwart} {et~al.}(2004){Portegies Zwart}, {Baumgardt}, {Hut}, {Makino}, \& {McMillan}}]{2004Natur.428..724P}
{Portegies Zwart}, S.~F., {Baumgardt}, H., {Hut}, P., {Makino}, J., \& {McMillan}, S. L.~W. 2004, \bibinfo{title}{{Formation of massive black holes through runaway collisions in dense young star clusters},} \nat, 428, 724, \dodoi{10.1038/nature02448}

\bibitem[{Y.~W. {Ren} {et~al.}(2023){Ren}, {Fudamoto}, {Inoue}, {Sugahara}, {Tokuoka}, {Tamura}, {Matsuo}, {Kohno}, {Umehata}, {Hashimoto}, {Bouwens}, {Smit}, {Kashikawa}, {Okamoto}, {Shibuya}, \& {Shimizu}}]{2023ApJ...945...69R}
{Ren}, Y.~W., {Fudamoto}, Y., {Inoue}, A.~K., {et~al.} 2023, \bibinfo{title}{{Updated Measurements of [O III] 88 {\ensuremath{\mu}}m, [C II] 158 {\ensuremath{\mu}}m, and Dust Continuum Emission from a z = 7.2 Galaxy},} \apj, 945, 69, \dodoi{10.3847/1538-4357/acb8ab}

\bibitem[{Y.~W. {Ren} {et~al.}(2025){Ren}, {Inoue}, {{\'A}lvarez-M{\'a}rquez}, {Hashimoto}, {Colina}, {Sugahara}, {Costantin}, {Mawatari}, {Fudamoto}, {Arribas}, {G{\'o}mez}, {Ceverino}, {Nakazato}, {Hagimoto}, {Usui}, {Marques-Chaves}, {Matsuo}, {Hashigaya}, {Osone}, {Blanco-Prieto}, {Tamura}, {Yoshida}, {Bakx}, \& {Pereira-Santaella}}]{2025MNRAS.544.4722R}
{Ren}, Y.~W., {Inoue}, A.~K., {{\'A}lvarez-M{\'a}rquez}, J., {et~al.} 2025, \bibinfo{title}{{RIOJA. Young starburst and ionized gas outflows in a z = 7.212 galaxy uncovered by JWST NIRCam and NIRSpec observations},} \mnras, 544, 4722, \dodoi{10.1093/mnras/staf1886}

\bibitem[{G.~T. {Richards} {et~al.}(2006){Richards}, {Lacy}, {Storrie-Lombardi}, {Hall}, {Gallagher}, {Hines}, {Fan}, {Papovich}, {Vanden Berk}, {Trammell}, {Schneider}, {Vestergaard}, {York}, {Jester}, {Anderson}, {Budav{\'a}ri}, \& {Szalay}}]{2006ApJS..166..470R}
{Richards}, G.~T., {Lacy}, M., {Storrie-Lombardi}, L.~J., {et~al.} 2006, \bibinfo{title}{{Spectral Energy Distributions and Multiwavelength Selection of Type 1 Quasars},} \apjs, 166, 470, \dodoi{10.1086/506525}

\bibitem[{G.~B. {Rybicki} \& A.~P. {Lightman}(1986){Rybicki} \& {Lightman}}]{1986rpa..book.....R}
{Rybicki}, G.~B., \& {Lightman}, A.~P. 1986, {Radiative Processes in Astrophysics}

\bibitem[{R.~L. {Sanders} {et~al.}(2026){Sanders}, {Shapley}, {Topping}, {Reddy}, {Berg}, {Khostovan}, {Bouwens}, {Brammer}, {Carnall}, {Cullen}, {Dav{\'e}}, {Dunlop}, {Ellis}, {F{\"o}rster Schreiber}, {Furlanetto}, {Glazebrook}, {Illingworth}, {Jones}, {Kriek}, {McLeod}, {McLure}, {Narayanan}, {Oesch}, {Pahl}, {Pettini}, {Schaerer}, {Stark}, {Steidel}, {Tang}, {Clarke}, {Donnan}, \& {Kehoe}}]{2026ApJ..1003..228S}
{Sanders}, R.~L., {Shapley}, A.~E., {Topping}, M.~W., {et~al.} 2026, \bibinfo{title}{{The AURORA Survey: High-redshift Empirical Metallicity Calibrations from Electron Temperature Measurements at z = 2─10},} \apj, 1003, 228, \dodoi{10.3847/1538-4357/ae66e2}

\bibitem[{J. {Scholtz} {et~al.}(2025){Scholtz}, {Maiolino}, {D'Eugenio}, {Curtis-Lake}, {Carniani}, {Charlot}, {Curti}, {Silcock}, {Arribas}, {Baker}, {Bhatawdekar}, {Boyett}, {Bunker}, {Chevallard}, {Circosta}, {Eisenstein}, {Hainline}, {Hausen}, {Ji}, {Ji}, {Johnson}, {Kumari}, {Looser}, {Lyu}, {Maseda}, {Parlanti}, {Perna}, {Rieke}, {Robertson}, {Del Pino}, {Sun}, {Tacchella}, {{\"U}bler}, {Venturi}, {Williams}, {Willmer}, {Willott}, \& {Witstok}}]{2025A&A...697A.175S}
{Scholtz}, J., {Maiolino}, R., {D'Eugenio}, F., {et~al.} 2025, \bibinfo{title}{{JADES: A large population of obscured, narrow-line active galactic nuclei at high redshift},} \aap, 697, A175, \dodoi{10.1051/0004-6361/202348804}

\bibitem[{J. {Selsing} {et~al.}(2016){Selsing}, {Fynbo}, {Christensen}, \& {Krogager}}]{2016A&A...585A..87S}
{Selsing}, J., {Fynbo}, J.~P.~U., {Christensen}, L., \& {Krogager}, J.-K. 2016, \bibinfo{title}{{An X-Shooter composite of bright 1 < z < 2 quasars from UV to infrared},} \aap, 585, A87, \dodoi{10.1051/0004-6361/201527096}

\bibitem[{P. {Senchyna} {et~al.}(2024){Senchyna}, {Plat}, {Stark}, {Rudie}, {Berg}, {Charlot}, {James}, \& {Mingozzi}}]{2024ApJ...966...92S}
{Senchyna}, P., {Plat}, A., {Stark}, D.~P., {et~al.} 2024, \bibinfo{title}{{GN-z11 in Context: Possible Signatures of Globular Cluster Precursors at Redshift 10},} \apj, 966, 92, \dodoi{10.3847/1538-4357/ad235e}

\bibitem[{X. {Shen} {et~al.}(2020){Shen}, {Hopkins}, {Faucher-Gigu{\`e}re}, {Alexander}, {Richards}, {Ross}, \& {Hickox}}]{2020MNRAS.495.3252S}
{Shen}, X., {Hopkins}, P.~F., {Faucher-Gigu{\`e}re}, C.-A., {et~al.} 2020, \bibinfo{title}{{The bolometric quasar luminosity function at z = 0-7},} \mnras, 495, 3252, \dodoi{10.1093/mnras/staa1381}

\bibitem[{Y. {Shen} {et~al.}(2011){Shen}, {Richards}, {Strauss}, {Hall}, {Schneider}, {Snedden}, {Bizyaev}, {Brewington}, {Malanushenko}, {Malanushenko}, \& et~al.}]{2011ApJS..194...45S}
{Shen}, Y., {Richards}, G.~T., {Strauss}, M.~A., {et~al.} 2011, \bibinfo{title}{{A Catalog of Quasar Properties from Sloan Digital Sky Survey Data Release 7},} \apjs, 194, 45, \dodoi{10.1088/0067-0049/194/2/45}

\bibitem[{M. {Shirazi} \& J. {Brinchmann}(2012){Shirazi} \& {Brinchmann}}]{2012MNRAS.421.1043S}
{Shirazi}, M., \& {Brinchmann}, J. 2012, \bibinfo{title}{{Strongly star forming galaxies in the local Universe with nebular He II{\ensuremath{\lambda}}4686 emission},} \mnras, 421, 1043, \dodoi{10.1111/j.1365-2966.2012.20439.x}

\bibitem[{A. {Sneppen} {et~al.}(2026){Sneppen}, {Watson}, {Matthews}, \& {Nikopoulos}}]{2026A&A...714A.465S}
{Sneppen}, A., {Watson}, D., {Matthews}, J.~H., \& {Nikopoulos}, G. 2026, \bibinfo{title}{{The nature of `little blue dots'},} \aap, 714, A465, \dodoi{10.1051/0004-6361/202661427}

\bibitem[{R.~S. {Somerville} {et~al.}(2025){Somerville}, {Yung}, {Lancaster}, {Menon}, {Sommovigo}, \& {Finkelstein}}]{2025MNRAS.544.3774S}
{Somerville}, R.~S., {Yung}, L.~Y.~A., {Lancaster}, L., {et~al.} 2025, \bibinfo{title}{{Density-modulated star formation efficiency: implications for the observed abundance of ultraviolet luminous galaxies at z > 10},} \mnras, 544, 3774, \dodoi{10.1093/mnras/staf1824}

\bibitem[{C.~C. {Steidel} {et~al.}(1999){Steidel}, {Adelberger}, {Giavalisco}, {Dickinson}, \& {Pettini}}]{1999ApJ...519....1S}
{Steidel}, C.~C., {Adelberger}, K.~L., {Giavalisco}, M., {Dickinson}, M., \& {Pettini}, M. 1999, \bibinfo{title}{{Lyman-Break Galaxies at z>\raisebox{-0.5ex}\textasciitilde4 and the Evolution of the Ultraviolet Luminosity Density at High Redshift},} \apj, 519, 1, \dodoi{10.1086/307363}

\bibitem[{J. {Stern} \& A. {Laor}(2012{\natexlab{a}}){Stern} \& {Laor}}]{2012MNRAS.426.2703S}
{Stern}, J., \& {Laor}, A. 2012{\natexlab{a}}, \bibinfo{title}{{Type 1 AGN at low z - II. The relative strength of narrow lines and the nature of intermediate type AGN},} \mnras, 426, 2703, \dodoi{10.1111/j.1365-2966.2012.21772.x}

\bibitem[{J. {Stern} \& A. {Laor}(2012{\natexlab{b}}){Stern} \& {Laor}}]{2012MNRAS.423..600S}
{Stern}, J., \& {Laor}, A. 2012{\natexlab{b}}, \bibinfo{title}{{Type 1 AGN at low z- I. Emission properties},} \mnras, 423, 600, \dodoi{10.1111/j.1365-2966.2012.20901.x}

\bibitem[{P.~J. {Storey} \& C.~J. {Zeippen}(2000){Storey} \& {Zeippen}}]{2000MNRAS.312..813S}
{Storey}, P.~J., \& {Zeippen}, C.~J. 2000, \bibinfo{title}{{Theoretical values for the [OIII] 5007/4959 line-intensity ratio and homologous cases},} \mnras, 312, 813, \dodoi{10.1046/j.1365-8711.2000.03184.x}

\bibitem[{K.~A. {Suess} {et~al.}(2024){Suess}, {Weaver}, {Price}, {Pan}, {Wang}, {Bezanson}, {Brammer}, {Cutler}, {Labb{\'e}}, {Leja}, {Williams}, {Whitaker}, {Atek}, {Dayal}, {de Graaff}, {Feldmann}, {Franx}, {Fudamoto}, {Fujimoto}, {Furtak}, {Goulding}, {Greene}, {Khullar}, {Kokorev}, {Kriek}, {Lorenz}, {Marchesini}, {Maseda}, {Matthee}, {Miller}, {Mitsuhashi}, {Mowla}, {Muzzin}, {Naidu}, {Nanayakkara}, {Nelson}, {Oesch}, {Setton}, {Shipley}, {Smit}, {Spilker}, {van Dokkum}, \& {Zitrin}}]{2024ApJ...976..101S}
{Suess}, K.~A., {Weaver}, J.~R., {Price}, S.~H., {et~al.} 2024, \bibinfo{title}{{Medium Bands, Mega Science: A JWST/NIRCam Medium-band Imaging Survey of A2744},} \apj, 976, 101, \dodoi{10.3847/1538-4357/ad75fe}

\bibitem[{G. {Sun} {et~al.}(2023){Sun}, {Faucher-Gigu{\`e}re}, {Hayward}, {Shen}, {Wetzel}, \& {Cochrane}}]{2023ApJ...955L..35S}
{Sun}, G., {Faucher-Gigu{\`e}re}, C.-A., {Hayward}, C.~C., {et~al.} 2023, \bibinfo{title}{{Bursty Star Formation Naturally Explains the Abundance of Bright Galaxies at Cosmic Dawn},} \apjl, 955, L35, \dodoi{10.3847/2041-8213/acf85a}

\bibitem[{S. {Tacchella} {et~al.}(2023){Tacchella}, {Eisenstein}, {Hainline}, {Johnson}, {Baker}, {Helton}, {Robertson}, {Suess}, {Chen}, {Nelson}, {Pusk{\'a}s}, {Sun}, {Alberts}, {Egami}, {Hausen}, {Rieke}, {Rieke}, {Shivaei}, {Williams}, {Willmer}, {Bunker}, {Cameron}, {Carniani}, {Charlot}, {Curti}, {Curtis-Lake}, {Looser}, {Maiolino}, {Maseda}, {Rawle}, {Rix}, {Smit}, {{\"U}bler}, {Willott}, {Witstok}, {Baum}, {Bhatawdekar}, {Boyett}, {Danhaive}, {de Graaff}, {Endsley}, {Ji}, {Lyu}, {Sandles}, {Saxena}, {Scholtz}, {Topping}, \& {Whitler}}]{2023ApJ...952...74T}
{Tacchella}, S., {Eisenstein}, D.~J., {Hainline}, K., {et~al.} 2023, \bibinfo{title}{{JADES Imaging of GN-z11: Revealing the Morphology and Environment of a Luminous Galaxy 430 Myr after the Big Bang},} \apj, 952, 74, \dodoi{10.3847/1538-4357/acdbc6}

\bibitem[{T.~S. {Tanaka} {et~al.}(2025){Tanaka}, {Akins}, {Harikane}, {Silverman}, {Casey}, {Inayoshi}, {Schindler}, {Shimasaku}, {Kocevski}, {Onoue}, \& et~al.}]{2025ApJ...995...21T}
{Tanaka}, T.~S., {Akins}, H.~B., {Harikane}, Y., {et~al.} 2025, \bibinfo{title}{{Discovery of a Little Red Dot Candidate at z {\ensuremath{\gtrsim}} 10 in COSMOS-web Based on MIRI-NIRCam Selection},} \apj, 995, 21, \dodoi{10.3847/1538-4357/ae145f}

\bibitem[{T.~S. {Tanaka} {et~al.}(2026){Tanaka}, {Akins}, {Silverman}, {Casey}, {Treister}, {Aravena}, {Harikane}, {Trakhtenbrot}, {Inayoshi}, {Shimasaku}, \& et~al.}]{2026arXiv261100195T}
{Tanaka}, T.~S., {Akins}, H.~B., {Silverman}, J.~D., {et~al.} 2026, \bibinfo{title}{{EMBER: A Little Red Dot Candidate at $z_{\rm spec}=10.36$ in the Seed Black Hole Era},} arXiv e-prints, arXiv:2611.00195, \dodoi{10.48550/arXiv.2611.00195}

\bibitem[{A.~J. {Taylor} {et~al.}(2025){Taylor}, {Finkelstein}, {Kocevski}, {Jeon}, {Bromm}, {Amor{\'\i}n}, {Arrabal Haro}, {Backhaus}, {Bagley}, {Banados}, \& et~al.}]{2025ApJ...986..165T}
{Taylor}, A.~J., {Finkelstein}, S.~L., {Kocevski}, D.~D., {et~al.} 2025, \bibinfo{title}{{Broad-line AGNs at 3.5 < z < 6: The Black Hole Mass Function and a Connection with Little Red Dots},} \apj, 986, 165, \dodoi{10.3847/1538-4357/add15b}

\bibitem[{W.~L. {Tee} {et~al.}(2025){Tee}, {Fan}, {Wang}, \& {Yang}}]{2025ApJ...983L..26T}
{Tee}, W.~L., {Fan}, X., {Wang}, F., \& {Yang}, J. 2025, \bibinfo{title}{{Lack of Rest-frame Ultraviolet Variability in Little Red Dots Based on HST and JWST Observations},} \apjl, 983, L26, \dodoi{10.3847/2041-8213/adc5e3}

\bibitem[{T. {Treu} {et~al.}(2022){Treu}, {Roberts-Borsani}, {Bradac}, {Brammer}, {Fontana}, {Henry}, {Mason}, {Morishita}, {Pentericci}, {Wang}, {Acebron}, {Bagley}, {Bergamini}, {Belfiori}, {Bonchi}, {Boyett}, {Boutsia}, {Calabr{\'o}}, {Caminha}, {Castellano}, {Dressler}, {Glazebrook}, {Grillo}, {Jacobs}, {Jones}, {Kelly}, {Leethochawalit}, {Malkan}, {Marchesini}, {Mascia}, {Mercurio}, {Merlin}, {Nanayakkara}, {Nonino}, {Paris}, {Poggianti}, {Rosati}, {Santini}, {Scarlata}, {Shipley}, {Strait}, {Trenti}, {Tubthong}, {Vanzella}, {Vulcani}, \& {Yang}}]{2022ApJ...935..110T}
{Treu}, T., {Roberts-Borsani}, G., {Bradac}, M., {et~al.} 2022, \bibinfo{title}{{The GLASS-JWST Early Release Science Program. I. Survey Design and Release Plans},} \apj, 935, 110, \dodoi{10.3847/1538-4357/ac8158}

\bibitem[{M. {Usui} {et~al.}(2025){Usui}, {Mawatari}, {{\'A}lvarez-M{\'a}rquez}, {Hashimoto}, {Sugahara}, {Marques-Chaves}, {Inoue}, {Colina}, {Arribas}, {Blanco-Prieto}, {Nakazato}, {Yoshida}, {Bakx}, {Ceverino}, {Costantin}, {Crespo G{\'o}mez}, {Hagimoto}, {Matsuo}, {Osone}, {Ren}, {Fudamoto}, {Hashigaya}, {Pereira-Santaella}, \& {Tamura}}]{2025ApJ...991L..38U}
{Usui}, M., {Mawatari}, K., {{\'A}lvarez-M{\'a}rquez}, J., {et~al.} 2025, \bibinfo{title}{{RIOJA. JWST and ALMA Unveil the Inhomogeneous and Complex Interstellar Medium Structure in a Star-forming Galaxy at z = 6.81},} \apjl, 991, L38, \dodoi{10.3847/2041-8213/ae0574}

\bibitem[{D.~E. {Vanden Berk} {et~al.}(2001){Vanden Berk}, {Richards}, {Bauer}, {Strauss}, {Schneider}, {Heckman}, {York}, {Hall}, {Fan}, {Knapp}, {Anderson}, {Annis}, {Bahcall}, {Bernardi}, {Briggs}, {Brinkmann}, {Brunner}, {Burles}, {Carey}, {Castander}, {Connolly}, {Crocker}, {Csabai}, {Doi}, {Finkbeiner}, {Friedman}, {Frieman}, {Fukugita}, {Gunn}, {Hennessy}, {Ivezi{\'c}}, {Kent}, {Kunszt}, {Lamb}, {Leger}, {Long}, {Loveday}, {Lupton}, {Meiksin}, {Merelli}, {Munn}, {Newberg}, {Newcomb}, {Nichol}, {Owen}, {Pier}, {Pope}, {Rockosi}, {Schlegel}, {Siegmund}, {Smee}, {Snir}, {Stoughton}, {Stubbs}, {SubbaRao}, {Szalay}, {Szokoly}, {Tremonti}, {Uomoto}, {Waddell}, {Yanny}, \& {Zheng}}]{2001AJ....122..549V}
{Vanden Berk}, D.~E., {Richards}, G.~T., {Bauer}, A., {et~al.} 2001, \bibinfo{title}{{Composite Quasar Spectra from the Sloan Digital Sky Survey},} \aj, 122, 549, \dodoi{10.1086/321167}

\bibitem[{A. {Vidal-Garc{\'\i}a} {et~al.}(2024){Vidal-Garc{\'\i}a}, {Plat}, {Curtis-Lake}, {Feltre}, {Hirschmann}, {Chevallard}, \& {Charlot}}]{2024MNRAS.527.7217V}
{Vidal-Garc{\'\i}a}, A., {Plat}, A., {Curtis-Lake}, E., {et~al.} 2024, \bibinfo{title}{{BEAGLE-AGN I: simultaneous constraints on the properties of gas in star-forming and AGN narrow-line regions in galaxies},} \mnras, 527, 7217, \dodoi{10.1093/mnras/stad3252}

\bibitem[{B. {Wang} {et~al.}(2023){Wang}, {Fujimoto}, {Labb{\'e}}, {Furtak}, {Miller}, {Setton}, {Zitrin}, {Atek}, {Bezanson}, {Brammer}, {Leja}, {Oesch}, {Price}, {Chemerynska}, {Cutler}, {Dayal}, {van Dokkum}, {Goulding}, {Greene}, {Fudamoto}, {Khullar}, {Kokorev}, {Marchesini}, {Pan}, {Weaver}, {Whitaker}, \& {Williams}}]{2023ApJ...957L..34W}
{Wang}, B., {Fujimoto}, S., {Labb{\'e}}, I., {et~al.} 2023, \bibinfo{title}{{UNCOVER: Illuminating the Early Universe-JWST/NIRSpec Confirmation of z > 12 Galaxies},} \apjl, 957, L34, \dodoi{10.3847/2041-8213/acfe07}

\bibitem[{M. {Wells} {et~al.}(2015){Wells}, {Pel}, {Glasse}, {Wright}, {Aitink-Kroes}, {Azzollini}, {Beard}, {Brandl}, {Gallie}, {Geers}, {Glauser}, {Hastings}, {Henning}, {Jager}, {Justtanont}, {Kruizinga}, {Lahuis}, {Lee}, {Martinez-Delgado}, {Mart{\'\i}nez-Galarza}, {Meijers}, {Morrison}, {M{\"u}ller}, {Nakos}, {O'Sullivan}, {Oudenhuysen}, {Parr-Burman}, {Pauwels}, {Rohloff}, {Schmalzl}, {Sykes}, {Thelen}, {van Dishoeck}, {Vandenbussche}, {Venema}, {Visser}, {Waters}, \& {Wright}}]{2015PASP..127..646W}
{Wells}, M., {Pel}, J.-W., {Glasse}, A., {et~al.} 2015, \bibinfo{title}{{The Mid-Infrared Instrument for the James Webb Space Telescope, VI: The Medium Resolution Spectrometer},} \pasp, 127, 646, \dodoi{10.1086/682281}

\bibitem[{L. {Yang} {et~al.}(2022){Yang}, {Morishita}, {Leethochawalit}, {Castellano}, {Calabr{\`o}}, {Treu}, {Bonchi}, {Fontana}, {Mason}, {Merlin}, {Paris}, {Trenti}, {Roberts-Borsani}, {Bradac}, {Vanzella}, {Vulcani}, {Marchesini}, {Ding}, {Nanayakkara}, {Birrer}, {Glazebrook}, {Jones}, {Boyett}, {Santini}, {Strait}, \& {Wang}}]{2022ApJ...938L..17Y}
{Yang}, L., {Morishita}, T., {Leethochawalit}, N., {et~al.} 2022, \bibinfo{title}{{Early Results from GLASS-JWST. V: The First Rest-frame Optical Size-Luminosity Relation of Galaxies at z > 7},} \apjl, 938, L17, \dodoi{10.3847/2041-8213/ac8803}

\bibitem[{L.~Y.~A. {Yung} {et~al.}(2024){Yung}, {Somerville}, {Finkelstein}, {Wilkins}, \& {Gardner}}]{2024MNRAS.527.5929Y}
{Yung}, L.~Y.~A., {Somerville}, R.~S., {Finkelstein}, S.~L., {Wilkins}, S.~M., \& {Gardner}, J.~P. 2024, \bibinfo{title}{{Are the ultra-high-redshift galaxies at z > 10 surprising in the context of standard galaxy formation models?},} \mnras, 527, 5929, \dodoi{10.1093/mnras/stad3484}

\bibitem[{L.~Y.~A. {Yung} {et~al.}(2025){Yung}, {Somerville}, \& {Iyer}}]{2025MNRAS.543.3802Y}
{Yung}, L.~Y.~A., {Somerville}, R.~S., \& {Iyer}, K.~G. 2025, \bibinfo{title}{{{\ensuremath{\Lambda}}CDM is still not broken: empirical constraints on the star formation efficiency at z {\ensuremath{\sim}}12─30},} \mnras, 543, 3802, \dodoi{10.1093/mnras/staf1699}

\bibitem[{J.~A. {Zavala} {et~al.}(2024){Zavala}, {Bakx}, {Mitsuhashi}, {Castellano}, {Calabro}, {Akins}, {Buat}, {Casey}, {Fernandez-Arenas}, {Franco}, {Fontana}, {Hatsukade}, {Ho}, {Ikeda}, {Kartaltepe}, {Koekemoer}, {McKinney}, {Napolitano}, {P{\'e}rez-Gonz{\'a}lez}, {Santini}, {Serjeant}, {Terlevich}, {Terlevich}, \& {Yung}}]{2024ApJ...977L...9Z}
{Zavala}, J.~A., {Bakx}, T., {Mitsuhashi}, I., {et~al.} 2024, \bibinfo{title}{{ALMA Detection of [O III] 88 {\ensuremath{\mu}}m at z = 12.33: Exploring the Nature and Evolution of GHZ2 as a Massive Compact Stellar System},} \apjl, 977, L9, \dodoi{10.3847/2041-8213/ad8f38}

\bibitem[{J.~A. {Zavala} {et~al.}(2025){Zavala}, {Castellano}, {Akins}, {Bakx}, {Burgarella}, {Casey}, {Ch{\'a}vez Ortiz}, {Dickinson}, {Finkelstein}, {Mitsuhashi}, {Nakajima}, {P{\'e}rez-Gonz{\'a}lez}, {Arrabal Haro}, {Bergamini}, {Buat}, {Backhaus}, {Calabr{\`o}}, {Cleri}, {Fern{\'a}ndez-Arenas}, {Fontana}, {Franco}, {Grillo}, {Giavalisco}, {Grogin}, {Hathi}, {Hirschmann}, {Ikeda}, {Jung}, {Kartaltepe}, {Koekemoer}, {Larson}, {McKinney}, {Papovich}, {Rosati}, {Saito}, {Santini}, {Terlevich}, {Terlevich}, {Treu}, \& {Yung}}]{2025NatAs...9..155Z}
{Zavala}, J.~A., {Castellano}, M., {Akins}, H.~B., {et~al.} 2025, \bibinfo{title}{{A luminous and young galaxy at z = 12.33 revealed by a JWST/MIRI detection of H{\ensuremath{\alpha}} and [O III]},} Nature Astronomy, 9, 155, \dodoi{10.1038/s41550-024-02397-3}

\bibitem[{Z.~T. {Zhang} {et~al.}(2013){Zhang}, {Liang}, \& {Hammer}}]{2013MNRAS.430.2605Z}
{Zhang}, Z.~T., {Liang}, Y.~C., \& {Hammer}, F. 2013, \bibinfo{title}{{Modelling the narrow-line regions of active galaxies in the Sloan Digital Sky Survey - I. Sample selection and physical conditions},} \mnras, 430, 2605, \dodoi{10.1093/mnras/sts713}

\bibitem[{F. {Zou} {et~al.}(2026){Zou}, {Gallo}, {Zuo}, {Hodges-Kluck}, {Nguyen}, {Roberts-Borsani}, {Madau}, {Pacucci}, {Seth}, {Treu}, \& et~al.}]{2026ApJ..1010..164Z}
{Zou}, F., {Gallo}, E., {Zuo}, Z., {et~al.} 2026, \bibinfo{title}{{Revisiting the Claim for a Direct-collapse Black Hole in UHZ1 at z = 10.05},} \apj, 1010, 164, \dodoi{10.3847/1538-4357/aea0cc}

\end{thebibliography}

\end{document}